\documentclass[a4paper,man,natbib, 11pt]{article}

\usepackage[english]{babel}
\usepackage{amsthm,amsmath,amsfonts,amssymb}
\usepackage{graphicx}
\usepackage{natbib}
\usepackage[table]{xcolor}
\RequirePackage[colorlinks,citecolor=blue,urlcolor=blue, linkcolor = blue ]{hyperref}
\usepackage[colorinlistoftodos]{todonotes}
\usepackage{bm}
\usepackage[bottom=0.8in,top=0.8in]{geometry}
\usepackage{setspace}
\usepackage{kotex}
\usepackage{comment}
\usepackage{booktabs}
\usepackage{tikz}
\usepackage{subcaption}
\usepackage{wrapfig}
\usepackage{multirow}
\usepackage{authblk}
\newcommand{\affiliation}[2][]{\affil[#1]{#2}}
\theoremstyle{plain}
\newtheorem{theorem}{Theorem}

\newtheorem{assumption}{Assumption}
\newtheorem{lemma}{Lemma}
\newtheorem{corollary}{Corollary}
\newcommand{\bigCI}{\mathrel{\text{\scalebox{1.07}{$\perp\mkern-10mu\perp$}}}}

\definecolor{dodgerblue}{RGB}{30,144,255}
\definecolor{deeppink}{RGB}{255,20,147}
\definecolor{gold}{RGB}{218,165,32}
\definecolor{forestgreen}{RGB}{34,139,34}
\definecolor{darkorange}{RGB}{255,140,0}

\DeclareRobustCommand{\legenditem}[3]{%
\tikz[baseline=-0.5ex]{%
  \draw[color=#1, line width=1.5pt, #2] (0,0) -- (0.8,0);%
  \node[color=#1] at (0.4,0) {#3};%
}%
}

\DeclareMathAlphabet{\pazocal}{OMS}{zplm}{m}{n}
\title{Causal inference with positive-unlabeled treatments}
\author[1]{Youjin Lee}
\author[2,3]{Young-Geun Choi%
\thanks{Corresponding author: \texttt{ygchoi@skku.edu}.}}

\affiliation[1]{Department of Biostatistics, Brown University, Providence, RI, USA}
\affiliation[2]{Department of Mathematics Education,
Sungkyunkwan University, Seoul, South Korea}
\affiliation[3]{Department of Applied Artificial Intelligence,
Sungkyunkwan University, Seoul, South Korea}
\date{}

\begin{document}
\maketitle
\sloppy
\allowdisplaybreaks
\setstretch{1.2}

\begin{abstract}
In many observational studies, treatment status is often incompletely ascertained, such that the observed treatment variable captures only a subset of treated units, while the remaining sample consists of a mixture of untreated units and treated units whose treatment is not observed.  
This structure corresponds to what the machine learning
literature refers to as positive--unlabeled (PU) data, consisting of labeled positive cases and an unlabeled group containing a mixture of positive and negative cases. 
While PU learning methods aim to distinguish positive cases (e.g., treated units) from negative cases (e.g., controls), methods for estimating causal effects under PU-structured treatments remain underdeveloped. In this work, we establish identification conditions for the average treatment effect under PU-structured treatments and propose doubly robust and semiparametrically efficient estimators. Our results provide asymptotically valid inference when parametric models are used for PU learning and both PU learning and causal effect estimation are performed using the same dataset. Through simulation studies, we evaluate the finite-sample performance of the proposed estimators and investigate 
how PU learning algorithms developed under different labeling assumptions affect causal effect estimation. We illustrate the proposed methods using data from the Future of Families \& Child Wellbeing Study to examine the effect of smoking during pregnancy on low birth weight. \\

\end{abstract}

\section{Introduction}

\subsection{Incompletely ascertained treatments and positive--unlabeled data structures}

In many modern observational studies, treatment status is often incompletely observed. Data sources such as electronic health records, administrative claims, business or marketing databases, and ecological presence-only records frequently fail to capture all instances of treatment receipt (e.g., medication use, exposure to advertisements, or species presences)~\citep{hempenius2021drug, hubbard2021characterizing, ward2009presence}. This is possibly due to incomplete linkage across systems, unrecorded prescriptions, or nonstandardized documentation. Moreover, survey-based observational studies are well known to suffer from systematic underreporting, particularly for behaviors or treatments that are stigmatized, socially undesirable, or imperfectly recalled, such as smoking during pregnancy~\citep{tourangeau2007sensitive}. In such settings, the observed treatment group often represents only a subset of truly treated units (e.g., confirmed medication users, users who clicked links, or confirmed species occurrences), leaving the remainder of the sample as an unknown mixture of untreated units and treated units whose treatment status was not ascertained. Consequently, conventional causal inference methods that assume complete treatment ascertainment may produce biased estimates of causal effects~\citep{young2018measurement, harton2022informative, hubbard2021characterizing}.

This particular setting of incompletely ascertained treatments differs from standard missing-data settings in terms of the source and structure of missingness. In conventional missing-data problems, missingness may occur in both treatment groups. In contrast, in this setting, a subset of treated units is definitively identified, whereas no units are definitively classified as controls. 
The resulting structure corresponds to what the machine learning literature refers to as a \textit{positive--unlabeled (PU)} setting, comprising labeled positive cases (e.g., confirmed treated units) and an unlabeled set containing both positive and negative cases (e.g., true controls and unascertained treated units)~\citep{bekker2020learning}. Such data are the focus of \textit{PU learning}, a classification task 
to recover latent group membership (i.e., positive or negative) or estimate the probability of being positive given observed covariates~\citep{elkan2008learning, bekker2020learning}.  
However, these methods do not directly address the problem of causal effect estimation under PU-structured treatments, which is the focus of the present work.

\subsection{Causal inference with missing treatment information}

Causal inference with partially observed treatment has often been framed as a measurement error or missing-data problem~\citep{imai2010causal, kennedy2020efficient, williamson2012doubly, shi2025causal}. Missing treatment information poses a fundamental challenge because causal inference relies on comparing potential outcomes under different treatment statuses. Without complete treatment ascertainment for each unit, the realized potential outcome cannot be determined. Typically, strong assumptions must be imposed on the missingness mechanism to recover treatment status for all units. As a result, researchers often focus on identifying and estimating local causal effects for subpopulations~\citep{calvi2022late}. However, such local effects can be difficult to interpret in practice, as they often condition on latent subpopulations defined only through counterfactuals.

For average treatment effect (ATE) estimation under missing treatments, \cite{kennedy2020efficient} proposes an efficient estimator when treatment is missing at random and may be correlated with post-treatment outcomes. However, their approach requires that treatment status be observed for both
treated and control groups. More recently, \cite{zhou2024causal} considers a setting in which both an error-prone surrogate and a proxy for the treatment variable are available. While \cite{kennedy2020efficient} directly uses identification assumptions on the missingness mechanism to address missing treatment in nuisance functions (e.g., a propensity score), \cite{zhou2024causal} allow nuisance functions to remain dependent on the partially observed treatment and use a semiparametric Expectation-Maximization (EM) algorithm to address the latent treatment variable in each nuisance function. 

Specific to the PU-structured treatment setting, there have been a few recent attempts to leverage PU learning algorithms in ATE estimation. 
For example, \cite{kato2025puate} propose robust and efficient estimators for the ATE under certain identification assumptions, given a treatment propensity learned from PU learning algorithms. 
\cite{tsoumas2025positive} instead aim to estimate the ATE by first predicting control units via PU learning algorithms, treating the predicted controls as true controls and only the labeled treated units as true treated observations in the subsequent causal effect estimation.
While sharing the broad structure with our work (i.e., causal inference with a PU-structured treatment), \cite{tsoumas2025positive} rely on stringent assumptions about the labeling mechanism 
and do not explicitly address variability induced by estimated nuisance functions or imputed treatment values. \cite{kato2025puate} also impose strong identification assumptions and further require a separate dataset for training a PU learning algorithm, distinct from the study population used for causal effect estimation and inference.

\subsection{Contributions}

Missing data in causal inference have long been addressed by imposing additional assumptions on the missingness mechanism or by leveraging auxiliary information. 
In this work, we develop a causal inference framework for the PU-structured treatment setting that integrates 
outputs from PU learning algorithms while requiring weaker causal assumptions than existing approaches. Our framework also incorporates uncertainty from PU learning into ATE inference when both use the same dataset.
Specifically, we make the following
contributions: 
\begin{enumerate}
\item We establish identification conditions and propose  estimators of the ATE under PU-structured treatments in the two sampling designs commonly considered in the PU learning literature.
\item We establish the robustness and asymptotic normality of the proposed estimators 
under various strategies for estimating the treatment propensity and demonstrate the advantages of these estimators over existing approaches.
\item We examine how different labeling assumptions and PU learning algorithms can be used to estimate treatment propensity, and discuss the practical challenges that arise in each approach.
\end{enumerate}

\section{Preliminaries}
\label{sec:setting}

We first introduce the notation and causal estimands for the PU-structured treatment setting, and review the PU learning, including its setup and assumptions. 

\subsection{Causal target estimands}\label{subsec:notation}

Let $A \in \{0,1\}$ denote a PU-structured treatment variable, which may be unobserved (unlabeled). Let $S = 1$ indicate a labeled treated unit (i.e., a positive-labeled observation), and $S = 0$ otherwise. 
If $S = 1$, then $A = 1$; if $S = 0$, then $A$ is unobserved. Let $\mathbf{X} \in \mathbb{R}^{d}$ denote a vector of observed covariates with support $\Omega_{\mathbf{X}}$.
Let $Y$ denote the outcome of interest, which is assumed to be observed for all units regardless of $S$. The resulting data structure is summarized in Table~\ref{tab:datastructure}.
We use the potential outcomes framework to define our target estimands~\citep{rubin1974estimating}. Let $Y^{a}$ denote the potential outcome under treatment status $a \in \{0,1\}$.

\begin{table}[!ht]
\centering
\caption{Data structure for PU-structured treatment settings 
  ({\color{gray!50}$\blacksquare$}: unobserved; \checkmark: observed).}
\label{tab:datastructure}
\renewcommand{\arraystretch}{1.1}
\begin{tabular}{lcccc}
\toprule
 & $S$ & $A$ & $\mathbf{X}$ & $Y$ \\
\midrule
{ $\begin{array}{l}\text{Labeled positives} \end{array}$ }
  & 1 & 1                     & \checkmark & \checkmark \\
\midrule
\multirow{2}{*}{ $\begin{array}{l}\text{Unlabeled} \end{array}$ }
  & 0 & \cellcolor{gray!25} 1 & \checkmark & \checkmark \\
  & 0 & \cellcolor{gray!25} 0 & \checkmark & \checkmark \\
\bottomrule
\end{tabular}
\end{table}

In the PU learning literature, two sampling designs are commonly considered \citep{ward2009presence, bekker2020learning}.
In the \textit{one-sample} (or \textit{single-training-set}) setting, 
a single sample is drawn from one common population, with each unit either labeled ($S = 1$) or unlabeled ($S = 0$). In the \textit{two-sample} (or \textit{case-control}) setting, 
the labeled and unlabeled units are sampled separately: one drawn only from positives, and the other from another population containing both positives and negatives with their labels unknown. Here, the labeled group is often viewed as an auxiliary sample that supplements the unlabeled data. In our context, the one-sample setting corresponds to the case in which labeled treated units and unlabeled units are sampled together from the same underlying population. The two-sample setting, in contrast, corresponds to the case where a sample containing only treated units is available (e.g., a registry of medication users or a validation study) alongside another dataset in which no treatment information is observed.

In the one-sample setting, our target estimand is the ATE, $\tau := \mathbb{E}(Y^{1} - Y^{0})$,
which averages the causal effect over the entire population (both labeled and unlabeled units).
In the two-sample setting, the unlabeled population often serves as the natural target of inference,
and the estimand of interest is the average treatment effect on the unlabeled population, $\tau^{{\rm UL}} := \mathbb{E}(Y^{1} - Y^{0} \mid S = 0)$.
In the main manuscript, we focus on the identification and estimation of the ATE 
for the one-sample setting, and defer that of $\tau^{{\rm UL}}$ 
for the two-sample setting to Supplementary Section~\ref{sec:two-sample}.

\subsection{Setup and assumptions for PU learning}
\label{subsec:PUlearning}

With a PU-structured variable $A$, PU learning algorithms aim to recover information about $A$ from covariates $\mathbf{X}$. 
Some algorithms estimate the probability that a unit is  positive given its covariates, i.e., $\Pr(A = 1 \mid \mathbf{X})$ \citep{elkan2008learning, bekker2018selected, liu2025positive}, while others directly target a decision boundary between positives and negatives (e.g., treated and control units) \citep{liu2003building, mordelet2014bagging}. We focus on algorithms that output an estimate of $\Pr(A = 1 \mid \mathbf{X})$, which can be utilized in our causal estimation.
Because $A$ is partially observed, all such algorithms require an assumption on the \textit{labeling mechanism}, namely, the data-generating process for $S$ given $A$ and $\mathbf{X}$.

In characterizing the labeling mechanism, we can leverage the probability $\Pr(S = 1 \mid \mathbf{X})$, which is identifiable from the observed data without further assumptions. We refer to $\pi_{S}(\mathbf{X}) := \Pr(S = 1 \mid \mathbf{X})$ as the \textit{labeling propensity}, to distinguish it from the \textit{treatment propensity}, $\pi_{A}(\mathbf{X}) := \Pr(A = 1 \mid \mathbf{X})$. 
Because $S = 1$ implies $A = 1$, the two propensities always satisfy 
\begin{eqnarray} \label{eq:factorization}
\pi_{S}(\mathbf{X}) \;=\; \pi_{A}(\mathbf{X}) \cdot 
e(\mathbf{X}),
\end{eqnarray}
where $e(\mathbf{X}) := \Pr(S = 1 \mid A = 1, \mathbf{X})$ formalizes the labeling mechanism. Hence, the identification of $\pi_{A}(\mathbf{X})$ from $\pi_{S}(\mathbf{X})$ depends entirely on assumptions about the labeling mechanism $e(\mathbf{X})$.

Two types of assumptions on $e(\mathbf{X})$ are commonly considered in the PU learning literature. First, the \textit{selected completely at random} (SCAR) assumption imposes that $e(\mathbf{X})$ is constant in $\mathbf{X}$, that is, $e(\mathbf{X}) = c \in (0,1]$,
which yields $\pi_{A}(\mathbf{X}) = \pi_{S}(\mathbf{X})/c$. The limiting case of $c = 1$ corresponds to the setting in which every positive case (e.g., treated unit) is labeled or observed. 
The complementary case to SCAR, in which $e(\mathbf{X})$ is an arbitrary function of $\mathbf{X}$, is referred to as \textit{selected at random} (SAR). Strictly speaking, SAR is not an identifying restriction but rather the absence of one. While $\pi_{S}(\mathbf{X})$ in \eqref{eq:factorization} is observed-data-identifiable, the two probabilities $\pi_{A}(\mathbf{X})$ and $e(\mathbf{X})$, both involving the partially observed $A$, are not separately identifiable. 
Therefore, SAR-based PU learning algorithms must impose additional assumptions on the joint distribution of $(\mathbf{X}, S, A)$, most commonly parametric specifications for both $e(\mathbf{X})$ and $\pi_{A}(\mathbf{X})$ \citep{bekker2018selected, furmanczyk2023double} or for conditional density ratios of $\mathbf{X}$ stratified by $(S, A)$~\citep{liu2025positive, sang2025model}.

While the terms SCAR and SAR are reminiscent of the missing-completely-at-random (MCAR) and missing-at-random (MAR) conditions from the missing-data literature,  the correspondence is not exact. Under the PU constraints, i.e., $\Pr(S = 1 \mid A = 0) = 0$ and $\Pr(S=1 \mid A = 1) > 0$, both SCAR and SAR fall under missing-not-at-random (MNAR), as the missingness of $A$ depends on its own value.

\section{Methods}

\subsection{Assumptions}

We consider $n$ independent and identically distributed (i.i.d.) units, indexed by $i = 1, \dots, n$. 
For each unit $i$, we observe $O_i = (Y_i, S_i, \mathbf{X}_i)$, while $A_i$ is partially observed with $A_i = 1$ whenever $S_i = 1$ and $A_i$ unknown when $S_i = 0$.
To identify the ATE, we impose the following assumptions.

\begin{assumption}[Consistency] \label{as:consistency}
For each unit $i$, $Y_{i} = A_{i}Y^{1}_{i} + (1-A_{i})Y^{0}_{i}$.
\end{assumption}

\begin{assumption}[Stable Unit Treatment Value Assumption (SUTVA)] \label{as:SUTVA}
There is no interference between units and there are no multiple versions of the treatment. 
\end{assumption}

\begin{assumption}[Treatment ignorability] \label{as:ignorability}
$A \bigCI (Y^{1}, Y^{0}) \mid \mathbf{X}$.
\end{assumption}

\begin{assumption}[Strict positivity] \label{as:positivity} There exists $\epsilon >0$ such that $\epsilon < \Pr(A = 1 \mid \mathbf{x}) < 1-\epsilon$ and  $\epsilon < \Pr(S = 1 \mid \mathbf{x}) < 1-\epsilon$ for all $\mathbf{x} \in \Omega_{\mathbf{X}}$.
\end{assumption}

\begin{assumption}[Positive-unlabeled treatment] \label{as:PU}
$\Pr(A = 1 \mid S = 1, \mathbf{x}) = 1$ for all $\mathbf{x} \in \Omega_{\mathbf{X}}$. 
\end{assumption}

\noindent  Assumptions~\ref{as:consistency}--\ref{as:ignorability} are standard causal identification assumptions in the literature.
In Assumption~\ref{as:positivity}, we require that each unit has a non-negligible probability of receiving either treatment level and of 
being either labeled or unlabeled.
Assumption~\ref{as:PU} formalizes the PU-structured treatment setting, in which all labeled observations correspond to treated units.
The following assumption plays a central role in identification.
\begin{assumption}[Sampling independence] \label{as:key}
$S \bigCI Y \mid A = 1, \mathbf{X}$. 
\end{assumption}
\noindent Assumption~\ref{as:key} states that labeling is ignorable among treated units given the same value of $\mathbf{X}$. It implies $\mathbb{E}(Y \mid  A = 1, S = 1, \mathbf{X}) = \mathbb{E}(Y \mid A = 1, \mathbf{X})$, so the average outcome of the labeled treated group coincides with that of the entire treated population. This assumption holds when labeling does not have a direct effect on the outcome and there is no unmeasured confounding between labeling and the outcome. Without Assumption 6, the ATE can be partially identified; sharp bounds are provided in Supplementary Section \ref{sec:ATEbound}.

In the causal inference literature, when the outcome $Y$ is conditionally independent of the missingness indicator given the treatment $A$ and observed covariates $\mathbf{X}$, $Y$ may be viewed as a so-called \textit{shadow variable}~\citep{miao2015identification, miao2016varieties}. If, in addition, $Y$ is associated with the partially observed variable $A$, several identification and estimation strategies are available under the MNAR mechanism. Some of these approaches may extend naturally to settings with partially ascertained treatment variables. However, the odds-ratio-based identification strategy of~\cite{miao2015identification} does not apply here, as the corresponding odds ratio becomes degenerate in the PU-structured treatment setting. Alternative parametric or semiparametric approaches, including mixture-model-based methods, typically require structural conditions on, or an explicit specification of, the conditional distribution $\Pr(A = 1\mid \mathbf{X}, Y)$~\citep{wang2014instrumental, zhao2015semiparametric}. Such specifications are generally incompatible with causal effect estimation, in which the outcome is typically modeled as a function of the treatment rather than vice versa.

In~\cite{kato2025puate}, the labeling ignorability assumption of $S \bigCI (Y^{1}, Y^{0}) \mid \mathbf{X}$ is imposed in addition to treatment ignorability (Assumption~\ref{as:ignorability}), 
both of which together imply Assumption~\ref{as:key}. 
Both \cite{kato2025puate} and \cite{tsoumas2025positive} further assume $S \bigCI \mathbf{X} \mid A =1$, corresponding to the SCAR assumption. 
In contrast, our approach allows for dependence between $S$ and $\mathbf{X}$ even after conditioning on $A = 1$. 
In \cite{kennedy2020efficient}, conditional independence between the treatment $A$ and the missingness indicator given the covariates and the outcome is assumed.
In our PU-structured setting, this conditional independence assumption is incompatible with the PU constraint of $\Pr(A = 1 \mid S = 1) = 1$ implied by Assumption~\ref{as:PU}. 

\subsection{Identification}

The following lemma identifies the ATE as a function of $\pi_{A}(\mathbf{X})$ and the conditional expectations that depend only on observed data. 
\begin{lemma} \label{lemma:lemma1}  Under Assumptions~\ref{as:consistency}--\ref{as:key}, $\tau$ can be written as 
\begin{eqnarray} \label{eq:lemma}
\tau &=& \mathbb{E}\left(  \frac{1}{1-\pi_{A}(\mathbf{X})} \left\{ \mathbb{E}(Y \mid S = 1, \mathbf{X}) - \mathbb{E}(Y \mid \mathbf{X}) \right\} \right).
\end{eqnarray}
\end{lemma}
\noindent 
The representation in \eqref{eq:lemma} clearly separates observed-data-identifiable nuisance functions 
from those that involve the 
partially observed treatment $A$. 
In particular, the outcome regressions $\mathbb{E}(Y \mid \mathbf{X})$ and $\mathbb{E}(Y \mid S = 1, \mathbf{X})$ are identifiable directly from the observed data $O = (Y, S, \mathbf{X})$ without reference to 
$A$, whereas the treatment propensity $\pi_{A}(\mathbf{X})$ alone requires further assumptions for identification, as discussed in Section \ref{subsec:PUlearning}.
This contrasts with the identification strategy of~\cite{zhou2024causal}, developed for settings with a missing treatment variable $A$, in which all nuisance functions depend on $A$ and must therefore be jointly estimated and updated using numerical methods (e.g., via an EM algorithm).

We remark that the representation in~\eqref{eq:lemma} does not involve $\mathbb{E}(Y \mid S = 0, \mathbf{X})$, i.e., the conditional outcome expectation for the unlabeled population. This may appear counterintuitive, as the potential outcome under control, i.e., $Y^{0}$, is identifiable only from the unlabeled population, which includes both treated and control units. 
For the average potential outcome under treatment, our identification strategy exploits the fact that $\mathbb{E}(Y \mid \mathbf{X})$ is a mixture of $\mathbb{E}(Y \mid  A = 1, \mathbf{X})$ and $\mathbb{E}(Y \mid A = 0, \mathbf{X})$, while $\mathbb{E}(Y \mid S = 1, \mathbf{X})$ alone recovers $\mathbb{E}(Y \mid A = 1, \mathbf{X})$ under Assumption~\ref{as:key}. For the average potential outcome under control, by appropriately weighting $\mathbb{E}(Y \mid \mathbf{X})$ and $\mathbb{E}(Y \mid S = 1, \mathbf{X})$ and taking their difference, we isolate $\mathbb{E}(Y \mid A = 0, \mathbf{X})$ without directly identifying it through $\mathbb{E}(Y \mid S = 0, \mathbf{X})$. 
This feature distinguishes our approach from the estimator proposed by~\cite{kato2025puate}, which assumes $Y^{1}, Y^{0} \bigCI S \mid  \mathbf{X}$ and thereby uses $\mathbb{E}(Y  \mid  S = 0, A = 0, \mathbf{X}) = \mathbb{E}(Y^{0} \mid \mathbf{X})$. Compared with theirs, our identification strategy separates $\pi_{A}(\mathbf{X})$ from the nuisance functions identifiable from the observed data and requires fewer nuisance functions, both of which enhance robustness. 
We discuss this distinction in Supplementary Section~\ref{sec:kato}.

\subsection{Proposed estimator}

Motivated by the identification result in Lemma~\ref{lemma:lemma1}, we propose an augmented inverse probability weighting (AIPW)-type estimator of the ATE. 
The following lemma introduces the efficient influence function for the estimand and provides the basis for constructing an estimator with desirable asymptotic properties~\citep{bickel1993efficient, tsiatis2006semiparametric}. 
Notably, we target the efficient influence function for the observed data $O = (Y, S, \mathbf{X})$ under the assumption that $\pi_{A}(\mathbf{X})$ is known, so that the influence function does not involve the partially observed treatment $A$. We denote 
$\mu_{1}(\mathbf{X}) := \mathbb{E}(Y \mid S = 1, \mathbf{X})$.

\begin{lemma} \label{theorem:if} 
Suppose that $\pi_{A}(\mathbf{X})$ is known. Under Assumptions~\ref{as:consistency}--\ref{as:key}, based on the observed data $O = (Y, S, \mathbf{X})$, the efficient influence function for $\tau$ is given by
\begin{eqnarray} \label{eq:if}
\psi(O) = \frac{1}{1-\pi_{A}(\mathbf{X})} \left( \frac{S(Y - \mu_{1}(\mathbf{X}))}{\pi_{S}(\mathbf{X}) }  + \mu_{1}(\mathbf{X}) - Y \right)  - \tau.
\end{eqnarray}
\end{lemma}
\noindent 
Unlike the standard efficient influence function for a causal estimand, $\psi(O)$ contains the factor $(1-\pi_A(\mathbf{X}))^{-1}$, which reflects the additional uncertainty induced by the partially observed $A$.
Based on the representation in \eqref{eq:if}, we construct the following estimator of $\tau$: 

\begin{eqnarray} \label{eq:ATE_AIPW}
\widehat{\tau}_{{\rm AIPW}} &=& \frac{1}{n} \sum\limits_{i=1}^{n} \left[ \frac{1}{1-\widehat{\pi}_{A}(\mathbf{X}_{i})} \left\{ \frac{S_{i}(Y_{i} - \widehat{\mu}_{1}(\mathbf{X}_{i}))}{\widehat{\pi}_{S}(\mathbf{X}_{i})} + \widehat{\mu}_{1}(\mathbf{X}_{i}) - Y_{i}  \right\} \right],
\end{eqnarray}

\noindent where $\widehat{\pi}_{A}(\mathbf{X})$, $\widehat{\pi}_{S}(\mathbf{X})$, and $\widehat{\mu}_{1}(\mathbf{X})$ denote estimators of their corresponding true functions.

\subsection{Asymptotic properties of the estimator}

We examine the asymptotic properties of the proposed estimator, $\widehat{\tau}_{{\rm AIPW}}$. 
The following theorem establishes its robustness when the treatment propensity is consistently estimated.

\begin{theorem} \label{theorem:robust}
Under Assumptions~\ref{as:consistency}--\ref{as:key}, the estimator $\widehat{\tau}_{{\rm AIPW}}$ is consistent for $\tau$ if $\widehat{\pi}_{A}(\mathbf{X})$ is consistent \textit{and} at least one of $\widehat{\mu}_{1}(\mathbf{X})$ and $\widehat{\pi}_{S}(\mathbf{X})$ is consistent. 
\end{theorem}

\noindent 
Unlike standard doubly robust estimators, which require consistency of at least one of the treatment propensity and outcome regression,
the double robustness property here is confined to the pair $(\widehat{\pi}_{S}(\mathbf{X}), \widehat{\mu}_{1}(\mathbf{X}))$ and additionally requires consistency of the treatment propensity.

The following theorem establishes asymptotic normality of the proposed estimator and shows sufficient conditions for achieving the semiparametric efficiency bound.

\begin{theorem} \label{theorem:asymptotic}
Under Assumptions~\ref{as:consistency}--\ref{as:key} and the regularity conditions given in Supplementary Section~\ref{sec:proof}, suppose that the following rate conditions hold: (R1) $||\widehat{\pi}_{A}(\mathbf{X}) - \pi_{A}(\mathbf{X})||_{2} = o_{p}(n^{-1/2})$, and (R2) $|| \widehat{\pi}_{S} (\mathbf{X}) - \pi_{S} (\mathbf{X}) ||_{2} \cdot || \widehat{\mu}_{1} (\mathbf{X}) - \mu_{1} (\mathbf{X}) ||_{2} = o_{p}(n^{-1/2})$,
where $\|f\|_2^2 := \mathbb{E}\{f(\mathbf{X})^2\}$. Then 
\begin{eqnarray*}
\sqrt{n}(\widehat{\tau}_{{\rm AIPW}} - \tau)  \overset{d}{\longrightarrow} N (0, V^{{\rm eff}}), 
\end{eqnarray*}
where $V^{{\rm eff}} := \mathbb{E}\{\psi(O_{i})^2\}$ is the semiparametric efficiency bound for $\tau$. 
\end{theorem}

Condition (R2) implies that slower convergence may be allowed for $\widehat{\pi}_S(\mathbf{X})$ and $\widehat{\mu}_1(\mathbf{X})$; for example, rates of $o_p(n^{-1/4})$ rates for both components suffice. In contrast, Condition (R1) requires an $o_{p}(n^{-1/2})$ rate for $\widehat{\pi}_{A}(\mathbf{X})$, which can be restrictive. In Section~\ref{subsec:augment}, we establish the asymptotic properties of the estimator under a parametric model for $\pi_{A}(\mathbf{X})$, which relaxes this convergence-rate requirement, and examine how estimating the model parameters affects the asymptotic variance of $\widehat{\tau}_{\rm AIPW}$. 

A consistent estimator of $V^{\rm eff}$ can be obtained from the empirical variance of the estimated influence function. Sample splitting or cross-fitting may be used to control overfitting from estimating the nuisance functions and evaluating the influence function on the same observations~\citep{zheng2010asymptotic, chernozhukov2018double}.

\subsection{Treatment propensity estimation with PU-structured treatments} 

\label{subsec:pu-estimation}

The requirement of consistent estimation of $\pi_{A}(\mathbf{X})$ is challenging under the PU-structured treatment setting, where $\pi_{A}(\mathbf{X})$ is typically learned separately from other nuisance functions identifiable from the observed data. Under the SCAR assumption, however, if either the labeling rate, $c = \Pr(S=1 \mid A=1)$, or the marginal prevalence, $\pi := \Pr(A=1)$, is known, we may bypass learning $\pi_A(\mathbf{X})$ separately. 
When the labeling rate $c$ is known, we may set $\widehat{\pi}_{A}(\mathbf{X}) = \widehat{\pi}_{S}(\mathbf{X})/c$ by \eqref{eq:factorization}, so consistency of $\widehat{\pi}_{A}(\mathbf{X})$ is guaranteed whenever $\widehat{\pi}_{S}(\mathbf{X})$ is consistent.
Alternatively, when the marginal prevalence $\pi$ is known, the constant $c = \Pr(S=1)/\pi$ can be estimated consistently from the empirical proportion of the labeled positive units, again yielding $\widehat{\pi}_{A}(\mathbf{X})$ at the rate of $\widehat{\pi}_{S}(\mathbf{X})$. When neither $c$ nor $\pi$ is known but a plausible range is available (e.g., $\pi \in [0.05, 0.08]$), evaluating the estimator across the corresponding values of $\widehat{\pi}_{A}(\mathbf{X})$ can provide a sensitivity analysis for the resulting causal effect estimates.

For SAR-based PU algorithms that assume parametric models for the likelihood constructed from $(S, A, \mathbf{X})$, the maximizer of the underlying parametric likelihood is $\sqrt{n}$-consistent and asymptotically normal~\citep{liu2025positive, sang2025model}, which in turn yields a $\sqrt{n}$-consistent $\widehat{\pi}_{A}(\mathbf{X})$.
However, because these methods rely on numerical optimization (e.g., the EM algorithm) and require structural identification conditions, the resulting estimator of $\pi_{A}(\mathbf{X})$ can be sensitive to local maxima, initialization, and violations of identification conditions.

Under either labeling assumption, Condition (R1), which is required to achieve semiparametric efficiency, is not guaranteed. The next subsection discusses the asymptotic distribution of the estimator when the treatment propensity is estimated using a parametric model.

\subsection{Asymptotic properties with a parametrically estimated treatment propensity}
\label{subsec:augment}

We examine the asymptotic properties of the estimator $\widehat{\tau}_{\rm AIPW}$ under a regular parametric model for $\pi_{A}(\mathbf{X})$ indexed by $\theta \in \mathbb{R}^{r}$ ($r < \infty$) with its true value of $\theta_{0}$, i.e., $\pi_A(\mathbf{X};\theta_0)=\pi_A(\mathbf{X})$. We set $\widehat\pi_A(\mathbf{X})=\pi_A(\mathbf{X};\widehat\theta)$. Suppose that there is a measurable function $\xi_\theta$ of observed data $O_{i}$ that satisfies
\begin{equation}\label{eq:theta-al}
\begin{aligned}
\sqrt{n}(\widehat\theta-\theta_0)
&=\frac{1}{\sqrt{n}}\sum_{i=1}^n\xi_\theta(O_i)+o_p(1),\\
&\quad \mathbb{E}\{\xi_\theta(O)\}=0, \qquad 0 < \mathbb{E}\{ \| \xi_{\theta}(O) \|^2 \} < \infty.
\end{aligned}
\end{equation}
In the $\sqrt{n}$-asymptotic linear representation above, $\xi_{\theta}(O)$ is the influence function of the estimator $\widehat{\theta}$. 
For likelihood-based PU learning procedures, representation~\eqref{eq:theta-al} can hold under appropriate identification and regularity conditions \citep{bekker2018selected,liu2025positive}.
Under the SAR mechanism, $\pi_{A}(\mathbf{X})$ and $e(\mathbf{X})$ are often estimated jointly using parametric model, say $\pi_{A}(\mathbf{X}; \theta)$ and $e(\mathbf{X}; \gamma)$, where $\theta$ and $\gamma$ are finite-dimensional. Then, $\xi_{\theta}$ denotes the $\theta$-component of the influence function for the joint estimator, for example, $(\widehat{\theta}^{\top}, \widehat{\gamma}^{\top})^{\top}$. Define
\begin{equation}\label{eq:B-def}
B:=\mathbb{E}\left[
\left.
\frac{\partial}{\partial\theta}
\{1-\pi_A(\mathbf X;\theta)\}^{-1}
\right|_{\theta=\theta_0}
\{\mu_1(\mathbf X)-\mu(\mathbf X)\}
\right].
\end{equation}

\begin{theorem} \label{theorem:asymptotic-parametric}
Suppose that Assumptions~\ref{as:consistency}--\ref{as:key} hold. Under the regularity conditions given in Supplementary Section~\ref{sec:proof}, assume that $\widehat{\theta}$ satisfies~\eqref{eq:theta-al}. Suppose that (R2) in Theorem \ref{theorem:asymptotic} holds.
Then
\begin{equation}\label{eq:parametric-al}
\sqrt{n}(\widehat\tau_{{\rm AIPW}}-\tau)
=\frac{1}{\sqrt{n}}\sum_{i=1}^n
\{\psi(O_i)+B^\top\xi_\theta(O_i)\}+o_p(1).
\end{equation}
Hence,
\begin{equation*}
\sqrt{n}(\widehat\tau_{{\rm AIPW}}-\tau)
\overset{d}{\longrightarrow}N(0,V^{\rm par}),
\qquad
V^{\rm par}:=\mathbb E\left[
\{\psi(O)+B^\top\xi_\theta(O)\}^2
\right],
\end{equation*}
where, writing $\Sigma_\theta=\mathbb{E}\{\xi_\theta(O)\xi_\theta(O)^\top\}$,
\begin{equation}\label{eq:Vparametric}
V^{\rm par}
=V^{\rm eff}
+2B^\top\mathbb E\{\xi_\theta(O)\psi(O)\}
+B^\top\Sigma_\theta B.
\end{equation}
\end{theorem}

Compared with Theorem~\ref{theorem:asymptotic}, the convergence-rate requirement for $\widehat{\pi}_{A}(\mathbf{X})$ in Theorem~\ref{theorem:asymptotic-parametric} is relaxed by positing a parametric model whose parameter estimator satisfies the $\sqrt{n}$-asymptotic linearity in Equation~\eqref{eq:theta-al}. Because $\widehat{\tau}_{\rm AIPW}$ now depends on $\widehat{\pi}_{A}(\mathbf{X})$ through the finite-dimensional parameter $\theta$, rather than through an unrestricted nuisance-function estimator, its influence function is $\psi(O)+B^\top\xi_\theta(O)$ with variance $V^{\rm par}$. 

We remark that Theorem~\ref{theorem:asymptotic-parametric} focuses on the setting in which $\pi_S(\mathbf{X})$ is estimated separately from $\pi_A(\mathbf{X})$ and its estimator does not depend on $\widehat\theta$. Nevertheless, the conclusion also applies when $\pi_A(\mathbf X)$ and $\pi_S(\mathbf X)$ are estimated using shared parameters. 
For example, suppose that $\widehat{\pi}_S(\mathbf{X}) = \pi_A(\mathbf{X};\widehat{\theta}) e(\mathbf{X};\widehat{\gamma})$, where $(\widehat\theta^\top,\widehat\gamma^\top)^\top$, is $\sqrt{n}$-asymptotically linear and the two models $\pi_A(\mathbf{X};\theta)$ and $e(\mathbf{X};\gamma)$ are sufficiently smooth. Then $\|\widehat{\pi}_S(\mathbf{X})-\pi_S(\mathbf{X})\|_2=O_p(n^{-1/2})$, so the consistency of $\widehat{\mu}_1(\mathbf X)$ is sufficient for the product-rate condition in Theorem~\ref{theorem:asymptotic-parametric}. Hence, estimating $\gamma$ does not generate an additional term in~\eqref{eq:parametric-al} and the asymptotic result established in Theorem~\ref{theorem:asymptotic-parametric} continues to hold under this construction.

\cite{kato2025puate} establish asymptotic normality by assuming that the treatment propensity required for ATE estimation is known. They also consider estimating this propensity from an additional dataset whose sample size increases separately from that of the study sample; however, the asymptotic distribution of the causal effect estimator does not account for variability arising from treatment propensity estimation. In contrast, under~\eqref{eq:theta-al}, Theorem~\ref{theorem:asymptotic-parametric} allows $\pi_A(\mathbf X;\theta)$ and the ATE to be estimated from the same dataset while incorporating uncertainty from PU learning into inference. The term $B^\top\xi_\theta(O)$ accounts for the sampling variability of $\widehat{\theta}$, and the variance in~\eqref{eq:Vparametric} also incorporates its covariance with $\psi(O)$.

\section{Simulation study}
\label{sec:simulation}

We empirically evaluate the double robustness property of the proposed estimator $\widehat{\tau}_{{\rm AIPW}}$. We also examine how different strategies for estimating $\pi_A(\mathbf{X})$ under varying labeling mechanisms affect the performance of $\widehat{\tau}_{\rm AIPW}$.

\subsection{Settings}

We generate data with a sample size of $n = 1,\!500$ and covariate dimension of $d=2$. Covariates $\mathbf{X}_i = (X_{i1}, X_{i2})^{\top}$ are drawn from a bivariate normal distribution
$\mathcal{N}_2 ((1,-1)^\top, [ 1,  0.2 ; 0.2, 1 ])$.
The treatment propensity follows
$\Pr(A_i = 1 \mid \mathbf{X}_i) = \text{logit}^{-1}(\beta_0 + X_{i1} + X_{i2})$,
where $\beta_0 \in \{-1, 0\}$, corresponding to marginal treatment prevalences of $\Pr(A=1) \approx 33\%$ and $\Pr(A=1) \approx 50\%$, respectively.
The labeling probability among treated units follows
$\Pr(S_i = 1 \mid A_i = 1, \mathbf{X}_i) = \text{logit}^{-1}(\gamma X_{i1} + \gamma X_{i2}),$
where $\gamma \in \{0, 0.2, 0.4, 0.6, 0.8\}$ controls the degree of departure from the SCAR 
mechanism. When $\gamma = 0$, the labeling mechanism corresponds to SCAR with $\Pr(S=1 \mid A=1, \mathbf{X}) = 0.5$; as $\gamma$ increases, the labeling becomes more strongly dependent on $\mathbf{X}$, corresponding to the SAR mechanism. The label is then generated as $S_i = A_i \cdot \text{Bernoulli}(\Pr(S_i = 1 \mid A_i = 1, \mathbf{X}_i))$.

Potential outcomes are generated as
$Y^{0}_i = X_{i1} - X_{i2} + \epsilon_i$ with $\epsilon_i \sim \mathcal{N}(0,1)$ and $Y^{1}_i = Y^{0}_i + 1/2 + X_{i1}/4 - X_{i2}/4$. The observed outcome is then given by $Y_i = A_i Y^{1}_i + (1-A_i)Y^{0}_i$. Under this data-generating process, the true ATE equals $\tau = 1.0$. All estimators considered in the simulation study use sample splitting: nuisance functions are fitted on a random half of the data, and the ATE is estimated using the other half. We assess performance using bias and 95\% confidence interval coverage across 1,000 replications.

\subsection{Results}

First, to examine the double robustness property, we construct $\widehat{\pi}_A(\mathbf X)$ to satisfy Condition~(R1) by perturbing the true treatment propensity with mean-zero noise of order $n^{-1}$.
We consider four different constructions of the proposed estimator $\widehat{\tau}_{{\rm AIPW}}$, varying which nuisance functions are correctly specified: (i) both $\widehat{\pi}_S(\mathbf{X})$ and $\widehat{\mu}_1(\mathbf{X})$ are correctly specified; (ii) $\widehat{\pi}_S(\mathbf{X})$ is misspecified and $\widehat{\mu}_1(\mathbf{X})$ is correctly specified; (iii) $\widehat{\pi}_S(\mathbf{X})$ is correctly specified and $\widehat{\mu}_1(\mathbf{X})$ is misspecified; and (iv) both $\widehat{\pi}_S(\mathbf{X})$ and $\widehat{\mu}_1(\mathbf{X})$ are misspecified.
Misspecification is implemented by replacing the nuisance estimates with random values: $\widehat{\pi}_S(\mathbf{X}_i) = \text{logit}^{-1}(Z_i)$ and $\widehat{\mu}_1(\mathbf{X}_i) = W_i$ where $Z_i \overset{i.i.d.}{\sim} \mathcal{N}(0,1)$ and $W_i \overset{i.i.d.}{\sim} \mathcal{N}(1,1)$. 
For comparison, we also include a na\"{\i}ve AIPW estimator that treats the labeling indicator $S$ as the true treatment assignment. To give it every advantage, we correctly specify all nuisance functions required by 
the na\"{\i}ve AIPW estimator.

\begin{figure}[!htbp]
    \centering
       \begin{subfigure}[t]{0.48\textwidth}
        \centering
    \includegraphics[width=\textwidth]{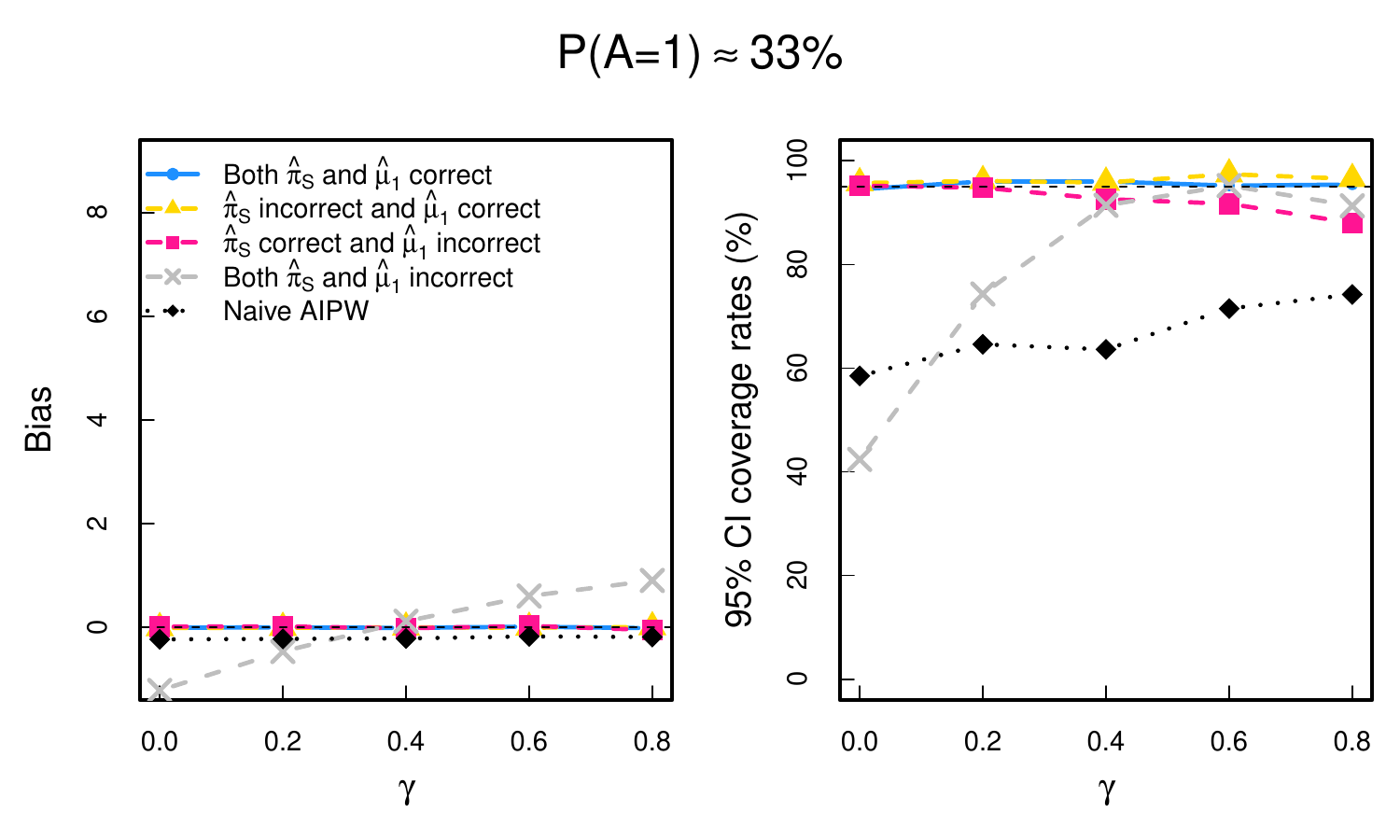}
    \vspace{-0.5cm}
    \caption{\label{fig:oracle_A}}
    \end{subfigure}
       \begin{subfigure}[t]{0.48\textwidth}
        \centering
    \includegraphics[width=\textwidth]{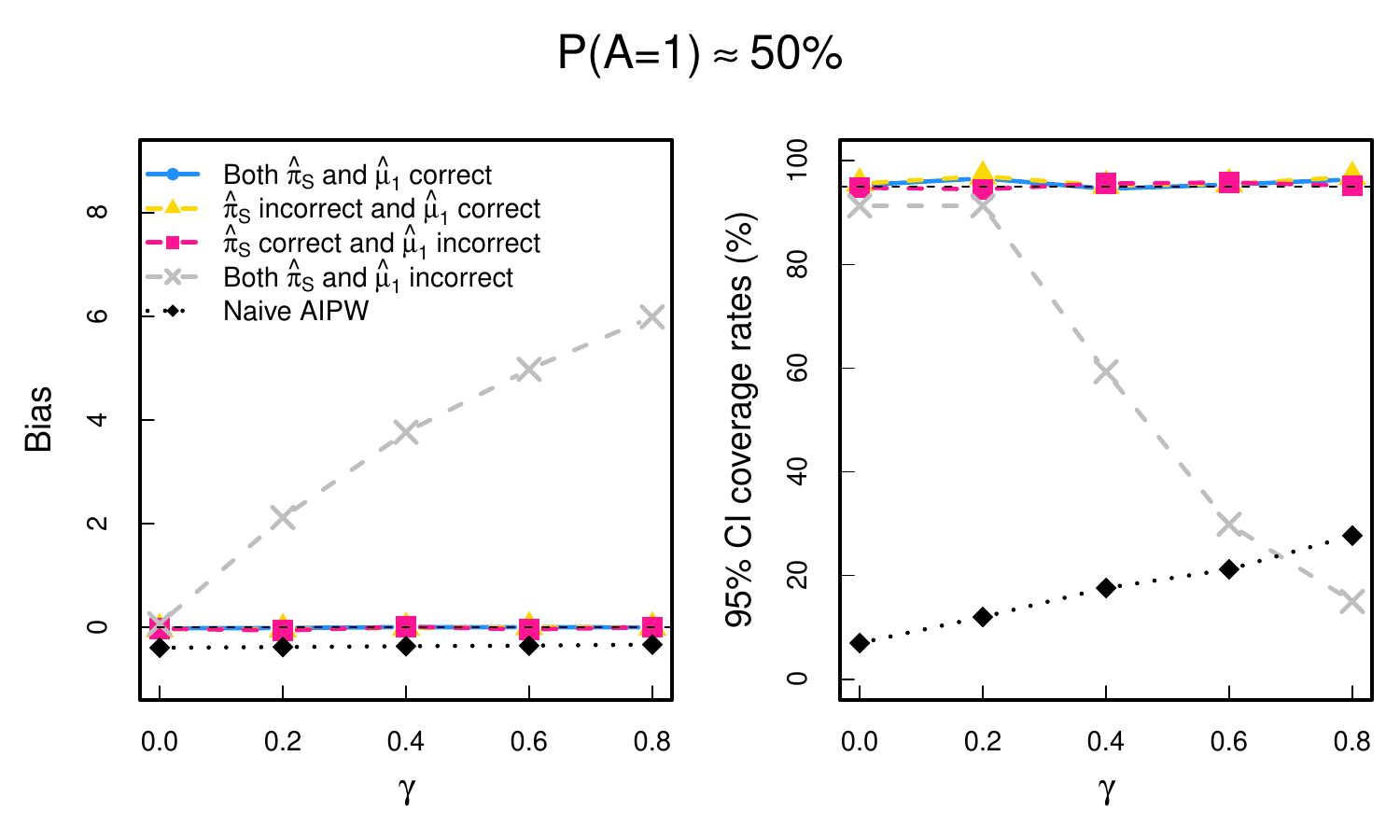}
    \vspace{-0.5cm}
     \caption{\label{fig:oracle_B}}
    \end{subfigure}
    \caption{\label{fig:oracle} Bias and 95\% confidence interval (CI) coverage rates of the proposed $\widehat{\tau}_{{\rm AIPW}}$ with $\widehat{\pi}_A(\mathbf X)$ constructed to satisfy Condition~(R1). Results are shown under different specifications of $\widehat{\pi}_S(\mathbf{X})$ and $\widehat{\mu}_1(\mathbf{X})$ as $\gamma$ increases (greater departure from SCAR) for (a) $\Pr(A=1) \approx 33\%$ and (b) $\Pr(A=1) \approx 50\%$. Estimators: \legenditem{dodgerblue}{solid}{$\bullet$}~with both $\widehat{\pi}_S(\mathbf{X})$ and $\widehat{\mu}_1(\mathbf{X})$ correct; \legenditem{gold}{dashed}{$\blacktriangle$}~with $\widehat{\pi}_S(\mathbf{X})$ incorrect and $\widehat{\mu}_1(\mathbf{X})$ correct; \legenditem{deeppink}{dashed}{$\blacksquare$}~with $\widehat{\pi}_S(\mathbf{X})$ correct and $\widehat{\mu}_1(\mathbf{X})$ incorrect;  \legenditem{gray}{dashed}{$\times$}~with both $\widehat{\pi}_S(\mathbf{X})$ and $\widehat{\mu}_1(\mathbf{X})$ incorrect; \legenditem{black}{dotted}{$\blacklozenge$}~na\"{\i}ve AIPW estimator treating $S$ as the treatment. The dashed horizontal lines indicate zero bias (left panels) and 95\% nominal coverage (right panels).}
\end{figure}

Figure~\ref{fig:oracle} displays the bias and 95\% confidence interval coverage rates as $\gamma$ varies for the two treatment prevalence settings.  In both panels of Figure~\ref{fig:oracle}, the three cases where at most one of $\widehat{\pi}_S(\mathbf{X})$ and $\widehat{\mu}_1(\mathbf{X})$ is misspecified all maintain near-zero bias across the full range of $\gamma$. The fully correct specification and the case in which only $\widehat{\pi}_S(\mathbf{X})$ is misspecified achieve approximately nominal 95\% coverage throughout. In contrast, the case in which both $\widehat{\pi}_S(\mathbf{X})$ and $\widehat{\mu}_1(\mathbf{X})$ are misspecified exhibits substantial bias, suggesting that the estimator requires at least one of $\widehat{\pi}_S(\mathbf{X})$ or $\widehat{\mu}_1(\mathbf{X})$ to be correctly specified.
The na\"{\i}ve AIPW estimator exhibits persistent negative bias across all settings, with coverage well below nominal. This is expected, as it does not adjust for the discrepancy between labeled treatment and the true treatment status.
Overall, these results demonstrate the importance of accounting for a PU-structured treatment when it arises in causal estimation and support the double robustness of $\widehat{\tau}_{{\rm AIPW}}$ when $\widehat{\pi}_{A}(\mathbf{X})$ is consistent.

Next, under the setting considered in Theorem~\ref{theorem:asymptotic-parametric} we examine the effect of different strategies for estimating $\pi_A(\mathbf{X})$ under varying labeling mechanisms on the performance of the proposed estimator. Specifically, we consider the estimator $\widehat{\tau}_{{\rm AIPW}}$ with  $\pi_A(\mathbf{X})$ estimated through PU learning approaches 
when $A$ is partially observed with a PU structure. We keep the observed-data-identifiable nuisance functions, $\widehat{\pi}_S(\mathbf{X})$ and $\widehat{\mu}_1(\mathbf{X})$, correctly specified. To estimate $\pi_A(\mathbf{X})$, we consider two strategies: (i) plugging in a known labeling rate $c = \Pr(S=1 \mid A=1)$ under the SCAR assumption, and (ii) implementing a PU learning algorithm developed under the SAR assumption. Under (i), we obtain $\widehat{\pi}_A(\mathbf{X})$ as $\widehat{\pi}_S(\mathbf{X})/c$, where $\widehat{\pi}_S(\mathbf{X})$ is correctly specified.
Under (ii), we use the SAR-EM algorithm developed by \cite{bekker2018selected} to obtain $\widehat{\pi}_{A}(\mathbf{X})$, in which the working models for $\pi_{A}(\mathbf{X})$ and $e(\mathbf{X})$ correctly specify the data-generating process of our simulation. 
For comparison, we include the na\"{\i}ve AIPW estimator considered above.

\begin{figure}[!ht]
    \centering
      \begin{subfigure}[t]{0.48\textwidth}
        \centering
    \includegraphics[width=\textwidth]{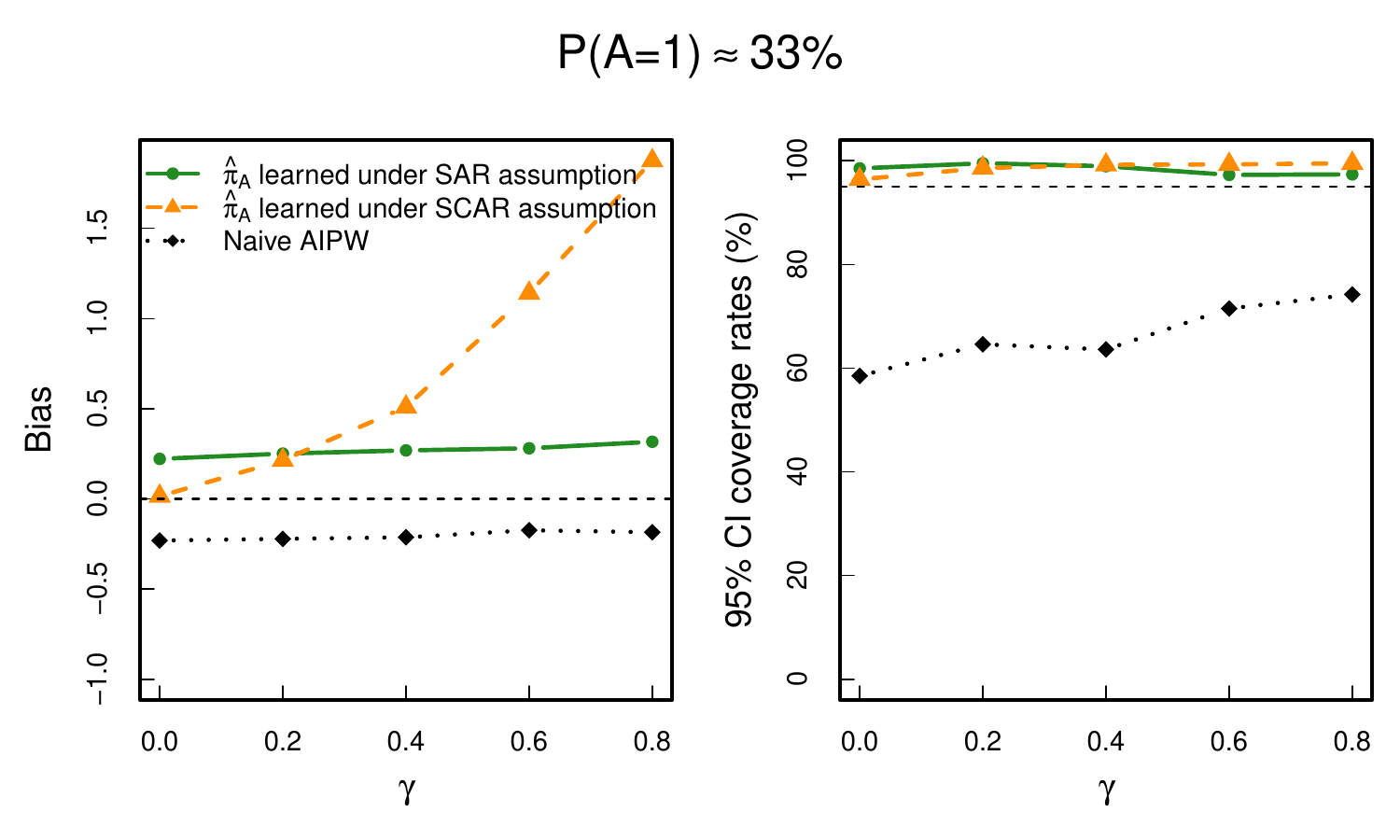}
     \vspace{-0.5cm}
    \caption{\label{fig:estimated_A}}
    \end{subfigure}
       \begin{subfigure}[t]{0.48\textwidth}
        \centering
    \includegraphics[width=\textwidth]{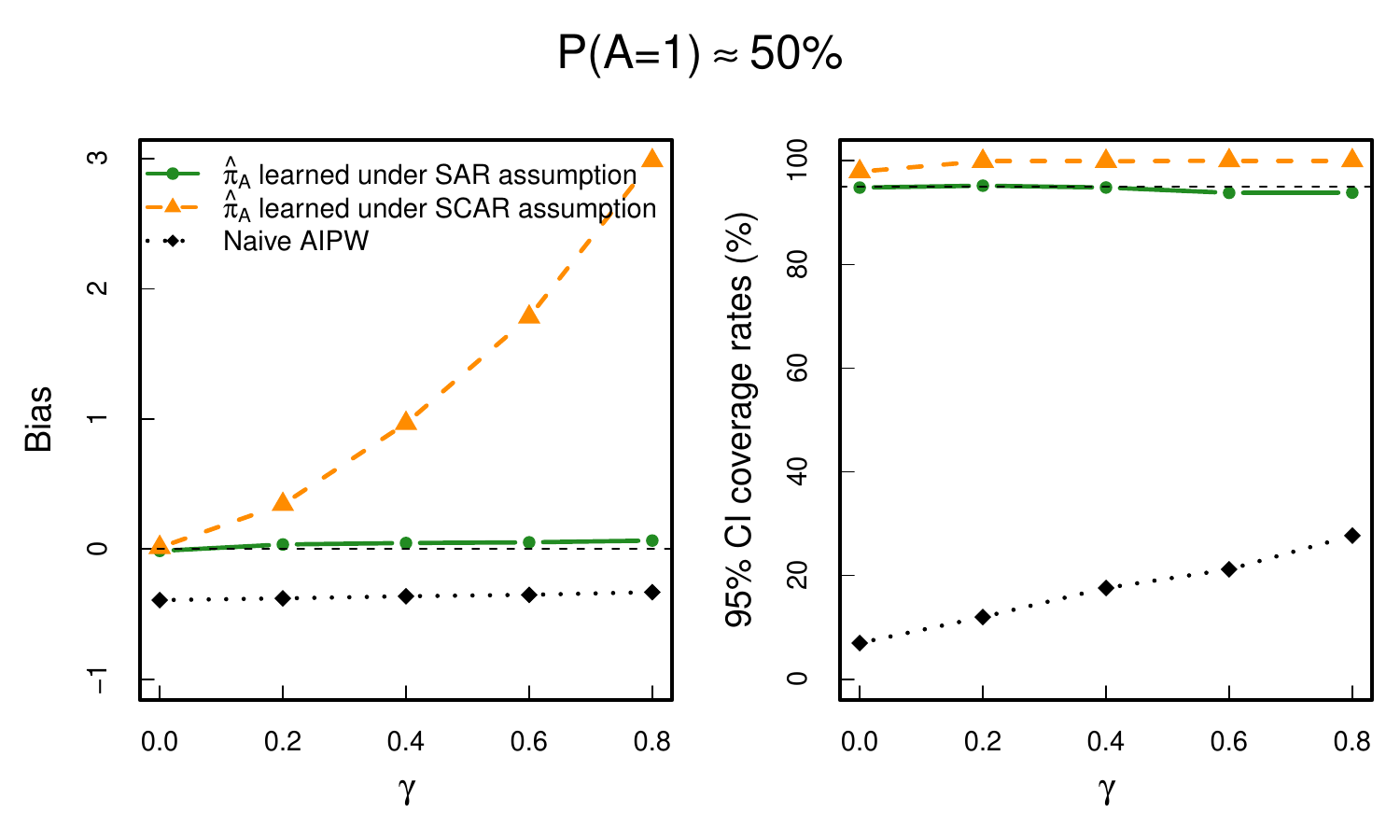}
   \vspace{-0.5cm}
     \caption{\label{fig:estimated_B}}
    \end{subfigure}
    \caption{\label{fig:estimated} Bias and 95\% confidence interval (CI) coverage rates of the proposed $\widehat{\tau}_{{\rm AIPW}}$ with $\widehat{\pi}_A(\mathbf{X})$ estimated through PU learning approaches under a PU-structured $A$. Results are shown under different estimation approaches as $\gamma$ increases (greater departure from SCAR) for (a) $\Pr(A=1) \approx 33\%$ and (b) $\Pr(A=1) \approx 50\%$. Estimators: \legenditem{forestgreen}{solid}{$\bullet$}~$\widehat{\pi}_A(\mathbf{X})$ learned under a 
    SAR-based approach; \legenditem{darkorange}{dashed}{$\blacktriangle$}~$\widehat{\pi}_A(\mathbf{X})$ learned under a 
    SCAR-based approach; \legenditem{black}{dotted}{$\blacklozenge$}~na\"{\i}ve AIPW estimator treating $S$ as the treatment. The observed-data nuisance functions ($\widehat{\pi}_S(\mathbf{X})$, $\widehat{\mu}_1(\mathbf{X})$) are correctly specified. The dashed horizontal lines indicate zero bias (left panels) and 95\% nominal coverage (right panels).}
\end{figure}
                                 
Figure~\ref{fig:estimated} displays the results. 
Under the 33\% treatment prevalence shown in Figure~\ref{fig:estimated_A}, the proposed estimator with SAR-EM-based $\widehat{\pi}_{A}(\mathbf{X})$ exhibits a moderate positive bias (0.22 to 0.32). Coverage nevertheless remains at or above the nominal level (97.3\% to 99.5\%); replications with large bias also tend to produce large standard errors. Under the 50\% treatment prevalence shown in Figure~\ref{fig:estimated_B}, the bias of the same estimator remains small across all values of $\gamma$ with coverage between 93.8\% and 95.2\%, supporting the results of Theorem~\ref{theorem:asymptotic-parametric}. The estimator using the SCAR-based $\widehat{\pi}_{A}(\mathbf{X})$ shows small bias when the SCAR assumption holds ($\gamma = 0$), and its bias grows steadily as $\gamma$ increases and the assumption is violated, reaching 1.87 and 2.98 at $\gamma = 0.8$ under the 33\% and 50\% prevalences, respectively. This is expected because, when $\gamma \neq 0$, the SCAR model $\pi_A(\mathbf{X};\theta)=\pi_S(\mathbf{X};\theta)/c$ is misspecified and $\widehat{\pi}_A(\mathbf{X})$ is no longer consistent. Despite the large bias, coverage stays above the nominal level, which is due to wide intervals rather than accurate estimation. Overall, these results demonstrate that the performance of the proposed estimator depends on employing estimation strategies for $\pi_{A}(\mathbf{X})$ that align with the underlying labeling mechanism.

\section{Data applications}
\label{sec:data}

Smoking during pregnancy has been shown to be causally related to adverse birth outcomes~\citep{cnattingius2004epidemiology,tarasi2022cigarette}. However, prenatal smoking is often measured through self-report surveys, which are subject to systematic underreporting. Biochemical validation studies indicate that 10--40\% of smokers report themselves as nonsmokers~\citep{dietz2011validation,shipton2009reliability}. These findings motivate a PU representation, assuming that positive self reports accurately identify smokers, while those reporting no smoking may remain unlabeled because they may include both smokers and nonsmokers.

We estimate the effect of maternal smoking during pregnancy on low birth weight using baseline data from the Future of Families \& Child Wellbeing Study, a large, longitudinal birth cohort study in the United States~\citep{waldfogel2010fragile}. We define $S=1$ for participants reporting smoking a nonzero number of cigarettes (or packs) during pregnancy and $S=0$ otherwise. The outcome is low birth weight ($<2,\!500$ grams), determined from medical records. Of the original cohort of $4,\!898$ participants, we retain $4,\!726$ (96.5\%) with complete data on the covariates, self-reported smoking, and low birth weight. Supplementary Table~\ref{tab:summary} shows baseline differences by self-reported smoking status; these covariates are included in the nuisance models.    

We consider the following estimators. First, we apply a na\"{\i}ve AIPW estimator that treats the self-reported treatment status as the true treatment.
To account for the potential PU structure in the observed treatment variable, we apply the proposed estimator $\widehat{\tau}_{{\rm AIPW}}$, 
with $\widehat{\pi}_{A}(\mathbf{X})$ estimated in two ways:
(i) under SCAR, $\widehat{\pi}_{A}(\mathbf{X}) = \widehat{\pi}_{S}(\mathbf{X})/c$ over a range of the labeling rates $c \in \{0.6, 0.7, 0.8, 0.9\}$; and (ii) using the SAR-EM algorithm of \citet{bekker2018selected} as in Section~\ref{sec:simulation}. 
The range of $c$ is motivated by prior studies showing that nicotine-validated smoking prevalence often exceeds self-reported prevalence by 15–25\%, implying that roughly 10–40\% of true smokers report themselves as nonsmokers~\citep{klebanoff2001serum,dietz2011validation,shipton2009reliability,tong2015accuracy}.
For the nuisance functions identifiable from the observed data (i.e., $\pi_{S}(\mathbf{X})$ and $\mu_1(\mathbf{X})$), we fit logistic regression models, each including the main effects of the covariates listed in Supplementary Table~\ref{tab:summary}.

Table~\ref{tab:result} shows point estimates and 95\% confidence intervals. 
The na\"{\i}ve AIPW estimator, which treats 80.6\% (3,808/4,726) of study participants as true control participants, yields an estimate of 0.12 higher probability of low birth weight when mothers smoked during pregnancy, with a statistically significant 95\% confidence interval.
Under the SCAR assumption, as $c$ increases, the estimates from our proposed $\widehat{\tau}_{{\rm AIPW}}$ tend to become closer to the na\"{\i}ve AIPW estimate. This occurs because a larger $c$ increasingly treats the unlabeled participants as true controls. When $c = 0.6$, we observe substantial variability, which may be due to extreme values of $\widehat{\pi}_{A}(\mathbf{X})$.
On the other hand, the point estimates and 95\% confidence intervals for $\widehat{\tau}_{{\rm AIPW}}$ with $\widehat{\pi}_{A}(\mathbf{X})$ estimated using the SAR-EM algorithm do not deviate much from the na\"{\i}ve AIPW estimate or from our SCAR-based estimates with a large $c$. This may suggest that the estimated treatment propensities from the SAR-EM algorithm largely coincide with those that do not account for the PU structure, i.e., $\widehat{\pi}_{S}(\mathbf{X})$. The Pearson sample correlation between the observed-data-based $\widehat{\pi}_{S}(\mathbf{X})$ and the SAR-EM-based $\widehat{\pi}_{A}(\mathbf{X})$ is 0.967.

\begin{table}[!ht]
\centering
\caption{\label{tab:result} Point estimates and 95\% confidence intervals for the ATE from the na\"{\i}ve AIPW estimator and the proposed estimator $\widehat{\tau}_{{\rm AIPW}}$, where the latter accounts for 
the PU structure by estimating $\widehat{\pi}_{A}(\mathbf{X})$ either under SCAR (with $c \in \{0.6, 0.7, 0.8, 0.9\}$) or using the SAR-EM algorithm.}
\begin{tabular}{ccc}
\toprule
Na\"{\i}ve AIPW & SCAR ($c=0.6$) & SCAR ($c=0.7$) \\
\midrule
$0.120\;(0.079,\,0.160)$
& $0.479\;(-0.428,\,1.387)$
& $0.144\;(0.098,\,0.191)$ \\
\bottomrule
\addlinespace[1em]
\toprule
SCAR ($c=0.8$) & SCAR ($c=0.9$) & SAR-EM \\
\midrule
$0.131\;(0.087,\,0.174)$
& $0.124\;(0.082,\,0.165)$
& $0.123\;(0.081,\,0.165)$ \\
\bottomrule
\end{tabular}
\end{table}

A potential limitation of this application is that, in addition to the treatment (smoking during pregnancy), several covariates are self-reported (e.g., alcohol consumption during pregnancy) and are therefore subject to misreporting and misclassification. For illustration, we assume no measurement error in the covariates or the outcome. Extending the proposed methods to accommodate 
measurement error in variables other than the treatment is an important direction for future work in maternal smoking studies, and, more generally, for causal inference with survey data.

\section{Conclusion}

This work proposes estimators of the treatment effect when treatment is incompletely ascertained with a particular structure, namely a positive-unlabeled structure commonly considered in the machine learning literature. 
Depending on the assumptions about the labeling mechanism (which corresponds to the missingness mechanism in our setting) and the extent of available prior information, the empirical performance of the proposed estimators may vary. An important caveat is that our empirical study is not intended to characterize the overall performance of existing PU algorithms. Rather, our theoretical and empirical results suggest that, when the estimated treatment propensity is consistent and the other nuisance functions are correctly specified based on the observed data, the resulting causal estimator is consistent and exhibits desirable asymptotic properties.

An open question concerns the potential incompatibility between the conditions required for accurate classification and those required for causal identification.
In PU learning, separability between positive and negative cases (e.g., treated and control units) given observed covariates is often desirable for reliably distinguishing them among unlabeled observations~\citep{liu2003building, mordelet2014bagging}. Such separability, however, typically implies limited overlap in the covariate distributions of the treatment groups, thereby violating or weakening the positivity assumption~\citep{zhu2021core}.
An important direction for future research is therefore to explore the integration of recent developments in causal inference that relax the strict positivity requirement~\citep{zhu2023addressing, mcclean2025propensity, matsouaka2024causal, diaz2023nonparametric}. Bridging these developments with machine learning approaches that favor or require separability may enable a more transparent and principled incorporation of prediction algorithm outputs into causal inference procedures with valid uncertainty quantification.

\section*{Supplementary Materials}

The supplementary material contains results for the two-sample setting,
partial identification bounds, proofs, a comparison with an existing estimator,
additional simulation results,
and baseline characteristics for the data application. Software implementing the proposed methods
is available at \url{https://github.com/younggeunchoi/causalPUtrt}.

\section*{Acknowledgements}

The authors thank the members of the University of Pennsylvania Center for Causal Inference and Brown University Causal Inference Working Group for helpful comments. This work was supported by the National Research Foundation of Korea (NRF) grant funded by the Korea government (MSIT) (No. RS-2026-25484084).
This research uses data from the Future of Families and Child Wellbeing Study. We thank the study participants and the study team for their contributions. The content is solely the responsibility of the authors and does not necessarily represent the official views of the study investigators or funding agencies.

\bibliographystyle{Chicago}
\bibliography{example}

\begin{thebibliography}{}

\bibitem[\protect\citeauthoryear{Bekker and Davis}{Bekker and
  Davis}{2018}]{bekker2018selected}
Bekker, J. and J.~Davis (2018).
\newblock Learning from positive and unlabeled data under the selected at
  random assumption.
\newblock In {\em Proceedings of the Second International Workshop on Learning
  with Imbalanced Domains: Theory and Applications}, Volume~94 of {\em
  Proceedings of Machine Learning Research}, pp.\  8--22. PMLR.

\bibitem[\protect\citeauthoryear{Bekker and Davis}{Bekker and
  Davis}{2020}]{bekker2020learning}
Bekker, J. and J.~Davis (2020).
\newblock Learning from positive and unlabeled data: A survey.
\newblock {\em Machine Learning\/}~{\em 109\/}(4), 719--760.

\bibitem[\protect\citeauthoryear{Bickel, Klaassen, Bickel, Ritov, Klaassen,
  Wellner, and Ritov}{Bickel et~al.}{1993}]{bickel1993efficient}
Bickel, P.~J., C.~A. Klaassen, P.~J. Bickel, Y.~Ritov, J.~Klaassen, J.~A.
  Wellner, and Y.~Ritov (1993).
\newblock {\em Efficient and adaptive estimation for semiparametric models},
  Volume~4.
\newblock Springer.

\bibitem[\protect\citeauthoryear{Calvi, Lewbel, and Tommasi}{Calvi
  et~al.}{2022}]{calvi2022late}
Calvi, R., A.~Lewbel, and D.~Tommasi (2022).
\newblock Late with missing or mismeasured treatment.
\newblock {\em Journal of Business \& Economic Statistics\/}~{\em 40\/}(4),
  1701--1717.

\bibitem[\protect\citeauthoryear{Chernozhukov, Chetverikov, Demirer, Duflo,
  Hansen, Newey, and Robins}{Chernozhukov
  et~al.}{2018}]{chernozhukov2018double}
Chernozhukov, V., D.~Chetverikov, M.~Demirer, E.~Duflo, C.~Hansen, W.~Newey,
  and J.~Robins (2018).
\newblock Double/debiased machine learning for treatment and structural
  parameters.

\bibitem[\protect\citeauthoryear{Cnattingius}{Cnattingius}{2004}]{cnattingius2004epidemiology}
Cnattingius, S. (2004).
\newblock The epidemiology of smoking during pregnancy: smoking prevalence,
  maternal characteristics, and pregnancy outcomes.
\newblock {\em Nicotine \& tobacco research\/}~{\em 6\/}(Suppl\_2), S125--S140.

\bibitem[\protect\citeauthoryear{D{\'\i}az, Williams, Hoffman, and
  Schenck}{D{\'\i}az et~al.}{2023}]{diaz2023nonparametric}
D{\'\i}az, I., N.~Williams, K.~L. Hoffman, and E.~J. Schenck (2023).
\newblock Nonparametric causal effects based on longitudinal modified treatment
  policies.
\newblock {\em Journal of the American Statistical Association\/}~{\em
  118\/}(542), 846--857.

\bibitem[\protect\citeauthoryear{Dietz, Homa, England, Burley, Tong, Dube, and
  Bernert}{Dietz et~al.}{2011}]{dietz2011validation}
Dietz, P.~M., D.~Homa, L.~J. England, K.~Burley, V.~T. Tong, S.~R. Dube, and
  J.~T. Bernert (2011).
\newblock Validation of self-reported maternal smoking during pregnancy using
  cotinine levels.
\newblock {\em Maternal and Child Health Journal\/}~{\em 15}, 155--162.

\bibitem[\protect\citeauthoryear{Elkan and Noto}{Elkan and
  Noto}{2008}]{elkan2008learning}
Elkan, C. and K.~Noto (2008).
\newblock Learning classifiers from only positive and unlabeled data.
\newblock In {\em Proceedings of the 14th ACM SIGKDD International Conference
  on Knowledge Discovery and Data Mining}, pp.\  213--220. ACM.

\bibitem[\protect\citeauthoryear{Furma{\'n}czyk, Mielniczuk, Rejchel, and
  Teisseyre}{Furma{\'n}czyk et~al.}{2023}]{furmanczyk2023double}
Furma{\'n}czyk, K., J.~Mielniczuk, W.~Rejchel, and P.~Teisseyre (2023).
\newblock Double logistic regression approach to biased positive-unlabeled
  data.
\newblock In {\em Proceedings of the European Conference on Artificial
  Intelligence (ECAI)}, pp.\  764--771.

\bibitem[\protect\citeauthoryear{Harton, Mitra, and Hubbard}{Harton
  et~al.}{2022}]{harton2022informative}
Harton, J., N.~Mitra, and R.~A. Hubbard (2022).
\newblock Informative presence bias in analyses of electronic health
  records-derived data: a cautionary note.
\newblock {\em Journal of the American Medical Informatics Association\/}~{\em
  29\/}(7), 1191--1199.

\bibitem[\protect\citeauthoryear{Hempenius, Groenwold, de~Boer, Klungel, and
  Gardarsdottir}{Hempenius et~al.}{2021}]{hempenius2021drug}
Hempenius, M., R.~H. Groenwold, A.~de~Boer, O.~H. Klungel, and H.~Gardarsdottir
  (2021).
\newblock Drug exposure misclassification in pharmacoepidemiology: sources and
  relative impact.
\newblock {\em Pharmacoepidemiology and Drug Safety\/}~{\em 30\/}(12),
  1703--1715.

\bibitem[\protect\citeauthoryear{Hubbard, Lett, Ho, and Chubak}{Hubbard
  et~al.}{2021}]{hubbard2021characterizing}
Hubbard, R.~A., E.~Lett, G.~Y. Ho, and J.~Chubak (2021).
\newblock Characterizing bias due to differential exposure ascertainment in
  electronic health record data.
\newblock {\em Health Services and Outcomes Research Methodology\/}~{\em
  21\/}(3), 309--323.

\bibitem[\protect\citeauthoryear{Imai and Yamamoto}{Imai and
  Yamamoto}{2010}]{imai2010causal}
Imai, K. and T.~Yamamoto (2010).
\newblock Causal inference with differential measurement error: Nonparametric
  identification and sensitivity analysis.
\newblock {\em American Journal of Political Science\/}~{\em 54\/}(2),
  543--560.

\bibitem[\protect\citeauthoryear{Kato, Kozai, and Inokuchi}{Kato
  et~al.}{2025}]{kato2025puate}
Kato, M., F.~Kozai, and R.~Inokuchi (2025).
\newblock {PUATE}: Efficient {ATE} estimation from treated (positive) and
  unlabeled units.
\newblock In {\em The Thirty-ninth Annual Conference on Neural Information
  Processing Systems}.

\bibitem[\protect\citeauthoryear{Kennedy}{Kennedy}{2020}]{kennedy2020efficient}
Kennedy, E.~H. (2020).
\newblock Efficient nonparametric causal inference with missing exposure
  information.
\newblock {\em The international journal of biostatistics\/}~{\em 16\/}(1),
  20190087.

\bibitem[\protect\citeauthoryear{Klebanoff, Levine, Morris, Hauth, Sibai, and
  Benowitz}{Klebanoff et~al.}{2001}]{klebanoff2001serum}
Klebanoff, M.~A., R.~J. Levine, C.~D. Morris, J.~C. Hauth, B.~M. Sibai, and
  N.~L. Benowitz (2001).
\newblock Serum cotinine concentration and self-reported smoking during
  pregnancy.
\newblock {\em American Journal of Epidemiology\/}~{\em 153\/}(8), 807--814.

\bibitem[\protect\citeauthoryear{Liu, Dai, Li, Lee, and Yu}{Liu
  et~al.}{2003}]{liu2003building}
Liu, B., Y.~Dai, X.~Li, W.~S. Lee, and P.~S. Yu (2003).
\newblock Building text classifiers using positive and unlabeled examples.
\newblock In {\em Proceedings of the Third IEEE International Conference on
  Data Mining (ICDM)}, pp.\  179--186.

\bibitem[\protect\citeauthoryear{Liu, Yeh, Zhang, Tian, and Li}{Liu
  et~al.}{2025}]{liu2025positive}
Liu, S., C.-K. Yeh, X.~Zhang, Q.~Tian, and P.~Li (2025).
\newblock Positive and unlabeled data: Model, estimation, inference, and
  classification.
\newblock {\em Journal of the American Statistical Association\/}, 1--12.

\bibitem[\protect\citeauthoryear{Matsouaka and Zhou}{Matsouaka and
  Zhou}{2024}]{matsouaka2024causal}
Matsouaka, R.~A. and Y.~Zhou (2024).
\newblock Causal inference in the absence of positivity: The role of overlap
  weights.
\newblock {\em Biometrical Journal\/}~{\em 66\/}(4), 2300156.

\bibitem[\protect\citeauthoryear{McClean and D{\'\i}az}{McClean and
  D{\'\i}az}{2025}]{mcclean2025propensity}
McClean, A. and I.~D{\'\i}az (2025).
\newblock Propensity score weighting across counterfactual worlds: longitudinal
  effects under positivity violations.
\newblock {\em arXiv preprint arXiv:2507.10774\/}.

\bibitem[\protect\citeauthoryear{Miao, Liu, Tchetgen, and Geng}{Miao
  et~al.}{2015}]{miao2015identification}
Miao, W., L.~Liu, E.~T. Tchetgen, and Z.~Geng (2015).
\newblock Identification, doubly robust estimation, and semiparametric
  efficiency theory of nonignorable missing data with a shadow variable.
\newblock {\em arXiv preprint arXiv:1509.02556\/}.

\bibitem[\protect\citeauthoryear{Miao and Tchetgen~Tchetgen}{Miao and
  Tchetgen~Tchetgen}{2016}]{miao2016varieties}
Miao, W. and E.~J. Tchetgen~Tchetgen (2016).
\newblock On varieties of doubly robust estimators under missingness not at
  random with a shadow variable.
\newblock {\em Biometrika\/}~{\em 103\/}(2), 475--482.

\bibitem[\protect\citeauthoryear{Mordelet and Vert}{Mordelet and
  Vert}{2014}]{mordelet2014bagging}
Mordelet, F. and J.-P. Vert (2014).
\newblock A bagging {SVM} to learn from positive and unlabeled examples.
\newblock {\em Pattern Recognition Letters\/}~{\em 37}, 201--209.

\bibitem[\protect\citeauthoryear{Rubin}{Rubin}{1974}]{rubin1974estimating}
Rubin, D.~B. (1974).
\newblock Estimating causal effects of treatments in randomized and
  nonrandomized studies.
\newblock {\em Journal of educational Psychology\/}~{\em 66\/}(5), 688.

\bibitem[\protect\citeauthoryear{Sang, Sun, Tian, Zeng, and Li}{Sang
  et~al.}{2025}]{sang2025model}
Sang, P., Y.~Sun, Q.~Tian, D.~Zeng, and P.~Li (2025).
\newblock Model positive and unlabeled data with a generalized additive density
  ratio model.
\newblock {\em arXiv preprint arXiv:2508.12446\/}.

\bibitem[\protect\citeauthoryear{Shi, Zhu, and Dubin}{Shi
  et~al.}{2025}]{shi2025causal}
Shi, Y., Y.~Zhu, and J.~A. Dubin (2025).
\newblock Causal inference on missing exposure via robust estimation.
\newblock {\em Statistics in Biosciences\/}, 1--31.

\bibitem[\protect\citeauthoryear{Shipton, Tappin, Vadiveloo, Crossley, Aitken,
  and Chalmers}{Shipton et~al.}{2009}]{shipton2009reliability}
Shipton, D., D.~M. Tappin, T.~Vadiveloo, J.~A. Crossley, D.~A. Aitken, and
  J.~Chalmers (2009).
\newblock Reliability of self reported smoking status by pregnant women for
  estimating smoking prevalence: a retrospective, cross sectional study.
\newblock {\em Bmj\/}~{\em 339}.

\bibitem[\protect\citeauthoryear{Tarasi, Cornuz, Clair, and Baud}{Tarasi
  et~al.}{2022}]{tarasi2022cigarette}
Tarasi, B., J.~Cornuz, C.~Clair, and D.~Baud (2022).
\newblock Cigarette smoking during pregnancy and adverse perinatal outcomes: a
  cross-sectional study over 10 years.
\newblock {\em BMC Public Health\/}~{\em 22\/}(1), 2403.

\bibitem[\protect\citeauthoryear{Tong, Althabe, Alem{\'a}n, Johnson, Dietz,
  Berrueta, Morello, Colomar, Buekens, Sosnoff, et~al.}{Tong
  et~al.}{2015}]{tong2015accuracy}
Tong, V.~T., F.~Althabe, A.~Alem{\'a}n, C.~C. Johnson, P.~M. Dietz,
  M.~Berrueta, P.~Morello, M.~Colomar, P.~Buekens, C.~S. Sosnoff, et~al.
  (2015).
\newblock Accuracy of self-reported smoking cessation during pregnancy.
\newblock {\em Acta obstetricia et gynecologica scandinavica\/}~{\em 94\/}(1),
  106--111.

\bibitem[\protect\citeauthoryear{Tourangeau and Yan}{Tourangeau and
  Yan}{2007}]{tourangeau2007sensitive}
Tourangeau, R. and T.~Yan (2007).
\newblock Sensitive questions in surveys.
\newblock {\em Psychological bulletin\/}~{\em 133\/}(5), 859.

\bibitem[\protect\citeauthoryear{Tsiatis}{Tsiatis}{2006}]{tsiatis2006semiparametric}
Tsiatis, A.~A. (2006).
\newblock {\em Semiparametric theory and missing data}.
\newblock Springer.

\bibitem[\protect\citeauthoryear{Tsoumas, Bormpoudakis, Sitokonstantinou,
  Askitopoulos, Kalogeras, Kontoes, and Athanasiadis}{Tsoumas
  et~al.}{2025}]{tsoumas2025positive}
Tsoumas, I., D.~Bormpoudakis, V.~Sitokonstantinou, A.~Askitopoulos,
  A.~Kalogeras, C.~Kontoes, and I.~Athanasiadis (2025).
\newblock Positive-unlabeled learning for control group construction in
  observational causal inference.
\newblock {\em arXiv preprint arXiv:2507.14528\/}.

\bibitem[\protect\citeauthoryear{Waldfogel, Craigie, and Brooks-Gunn}{Waldfogel
  et~al.}{2010}]{waldfogel2010fragile}
Waldfogel, J., T.-A. Craigie, and J.~Brooks-Gunn (2010).
\newblock Fragile families and child wellbeing.
\newblock {\em The Future of children/Center for the Future of Children, the
  David and Lucile Packard Foundation\/}~{\em 20\/}(2), 87.

\bibitem[\protect\citeauthoryear{Wang, Shao, and Kim}{Wang
  et~al.}{2014}]{wang2014instrumental}
Wang, S., J.~Shao, and J.~K. Kim (2014).
\newblock An instrumental variable approach for identification and estimation
  with nonignorable nonresponse.
\newblock {\em Statistica Sinica\/}, 1097--1116.

\bibitem[\protect\citeauthoryear{Ward, Hastie, Barry, Elith, and
  Leathwick}{Ward et~al.}{2009}]{ward2009presence}
Ward, G., T.~Hastie, S.~Barry, J.~Elith, and J.~R. Leathwick (2009).
\newblock Presence-only data and the em algorithm.
\newblock {\em Biometrics\/}~{\em 65\/}(2), 554--563.

\bibitem[\protect\citeauthoryear{Williamson, Forbes, and Wolfe}{Williamson
  et~al.}{2012}]{williamson2012doubly}
Williamson, E.~J., A.~Forbes, and R.~Wolfe (2012).
\newblock Doubly robust estimators of causal exposure effects with missing data
  in the outcome, exposure or a confounder.
\newblock {\em Statistics in medicine\/}~{\em 31\/}(30), 4382--4400.

\bibitem[\protect\citeauthoryear{Young, Conover, and Jonsson~Funk}{Young
  et~al.}{2018}]{young2018measurement}
Young, J.~C., M.~M. Conover, and M.~Jonsson~Funk (2018).
\newblock Measurement error and misclassification in electronic medical
  records: methods to mitigate bias.
\newblock {\em Current epidemiology reports\/}~{\em 5\/}(4), 343--356.

\bibitem[\protect\citeauthoryear{Zhao and Shao}{Zhao and
  Shao}{2015}]{zhao2015semiparametric}
Zhao, J. and J.~Shao (2015).
\newblock Semiparametric pseudo-likelihoods in generalized linear models with
  nonignorable missing data.
\newblock {\em Journal of the American Statistical Association\/}~{\em
  110\/}(512), 1577--1590.

\bibitem[\protect\citeauthoryear{Zheng and Van Der~Laan}{Zheng and Van
  Der~Laan}{2010}]{zheng2010asymptotic}
Zheng, W. and M.~J. Van Der~Laan (2010).
\newblock Asymptotic theory for cross-validated targeted maximum likelihood
  estimation.

\bibitem[\protect\citeauthoryear{Zhou and Tchetgen~Tchetgen}{Zhou and
  Tchetgen~Tchetgen}{2024}]{zhou2024causal}
Zhou, Y. and E.~Tchetgen~Tchetgen (2024).
\newblock Causal inference for a hidden treatment.
\newblock {\em arXiv preprint arXiv:2405.09080\/}.

\bibitem[\protect\citeauthoryear{Zhu, Mitra, and Roy}{Zhu
  et~al.}{2023}]{zhu2023addressing}
Zhu, A.~Y., N.~Mitra, and J.~Roy (2023).
\newblock Addressing positivity violations in causal effect estimation using
  gaussian process priors.
\newblock {\em Statistics in Medicine\/}~{\em 42\/}(1), 33--51.

\bibitem[\protect\citeauthoryear{Zhu, Hubbard, Chubak, Roy, and Mitra}{Zhu
  et~al.}{2021}]{zhu2021core}
Zhu, Y., R.~A. Hubbard, J.~Chubak, J.~Roy, and N.~Mitra (2021).
\newblock Core concepts in pharmacoepidemiology: Violations of the positivity
  assumption in the causal analysis of observational data: Consequences and
  statistical approaches.
\newblock {\em Pharmacoepidemiology and drug safety\/}~{\em 30\/}(11),
  1471--1485.

\end{thebibliography}


\clearpage

\begin{thebibliography}{}

\bibitem[Horowitz and Manski(1995)]{horowitz1995identification}
Horowitz, J. L. and Manski, C. F. (1995).
\newblock Identification and robustness with contaminated and corrupted data.
\newblock {\em Econometrica} 63(2):281--302.

\item[]
Kato, M., Kozai, F., and Inokuchi, R. (2025).
\newblock {PUATE}: Efficient {ATE} estimation from treated (positive) and
  unlabeled units.
\newblock In {\em The Thirty-ninth Annual Conference on Neural Information
  Processing Systems}.


\bibitem[Lee(2009)]{lee2009training}
Lee, D. S. (2009).
\newblock Training, wages, and sample selection: Estimating sharp bounds
  on treatment effects.
\newblock {\em The Review of Economic Studies} 76(3):1071--1102.

\item[]
Liu, S., Yeh, C.-K., Zhang, X., Tian, Q., and Li, P. (2025).
\newblock Positive and unlabeled data: Model, estimation, inference, and
  classification.
\newblock {\em Journal of the American Statistical Association} pages 1--12.

\item[]
Sang, P., Sun, Y., Tian, Q., Zeng, D., and Li, P. (2025).
\newblock Model positive and unlabeled data with a generalized additive density
  ratio model.
\newblock {\em arXiv preprint arXiv:2508.12446} .

\end{thebibliography}

\clearpage

\appendix
\setcounter{equation}{0}
\setcounter{figure}{0}
\setcounter{table}{0}
\setcounter{page}{1}
\setcounter{section}{0}
\setcounter{theorem}{0}
\setcounter{lemma}{0}
\setcounter{corollary}{0}
\setcounter{assumption}{0}
\renewcommand{\theequation}{S\arabic{equation}}
\renewcommand{\thefigure}{S\arabic{figure}}
\renewcommand{\thesection}{S\arabic{section}}
\renewcommand{\thetable}{S\arabic{table}}
\renewcommand{\thelemma}{S\arabic{lemma}}
\renewcommand{\thecorollary}{S\arabic{corollary}}
\renewcommand{\thetheorem}{S\arabic{theorem}}
\renewcommand{\theHlemma}{S\arabic{lemma}}
\renewcommand{\theHcorollary}{S\arabic{corollary}}
\renewcommand{\theHtheorem}{S\arabic{theorem}}
\renewcommand{\theHassumption}{S\arabic{assumption}}
\renewcommand{\theHequation}{S\arabic{equation}}
\renewcommand{\theHfigure}{S\arabic{figure}}
\renewcommand{\theHtable}{S\arabic{table}}
\renewcommand{\thepage}{S\arabic{page}}

\begin{center}
{\Large
\textbf{Supplementary Materials}
}
\end{center}

\section{Identification and estimation under a two-sample setting}
\label{sec:two-sample}

Under the two-sample setting, we focus on identification and estimation of the average treatment effect on the unlabeled population, $\tau^{{\rm UL}} := \mathbb{E}(Y^{1} - Y^{0} \mid S = 0)$. 

\subsection{Identification and estimation}

Instead of Assumption \ref{as:ignorability} (Treatment ignorability), we make the following assumption. 
{
\renewcommand{\theassumption}{3$'$}%

\begin{assumption}[Treatment ignorability on the unlabeled group]
\label{as:ignorability0}
$A \bigCI (Y^{1}, Y^{0}) \mid \mathbf{X}, S=0$.
\end{assumption}
}
\noindent In other words, the conventional treatment ignorability is assumed only in the unlabeled population.
Under Assumptions \ref{as:consistency}--\ref{as:SUTVA}, \ref{as:ignorability0} and \ref{as:positivity}--\ref{as:key}, similar to the one-sample setting, the following lemma identifies $\tau^{{\rm UL}}$ as a function of $\pi_{A}(\mathbf{X})$ and other nuisance functions that are identifiable from the observed data.

\begin{lemma} \label{lemma:lemma2} Under Assumptions \ref{as:consistency}--\ref{as:SUTVA}, \ref{as:ignorability0} and \ref{as:positivity}--\ref{as:key}, 
\begin{eqnarray} \label{eq:lemma2}
\tau^{{\rm UL}} &=&  \{\Pr(S=0)\}^{-1}\mathbb{E}\left(  \frac{1-\pi_{S}(\mathbf{X})}{1-\pi_{A}(\mathbf{X})} \left\{ \mathbb{E}(Y \mid S = 1, \mathbf{X}) - \mathbb{E}(Y \mid \mathbf{X}) \right\}   \right).
\end{eqnarray}
\end{lemma}
\noindent We further denote $\mu(\mathbf{X}) := \mathbb{E}(Y\mid\mathbf{X})$. Then an augmented IPW estimator for $\tau^{{\rm UL}}$ based on~\eqref{eq:lemma2} can be constructed as 
\begin{eqnarray} \label{eq:AIPW2}
\widehat{\tau}^{{\rm UL}}_{{\rm AIPW}} &=& \frac{1}{n_{0}} \sum\limits_{i=1}^{n} \left\{ \frac{1-\widehat{\pi}_{S}(\mathbf{X}_{i})}{1-\widehat{\pi}_{A}(\mathbf{X}_{i})}  \frac{S_{i} - \widehat{\pi}_{S}(\mathbf{X}_{i})}{\widehat{\pi}_{S}(\mathbf{X}_{i})}(Y_{i} - \widehat{\mu}_{1}(\mathbf{X}_{i})) \right. \nonumber\\
&& \qquad\left. + \frac{S_{i}-\widehat{\pi}_{S}(\mathbf{X}_{i})}{1-\widehat{\pi}_{A}(\mathbf{X}_{i})} (\widehat{\mu}(\mathbf{X}_{i}) - \widehat{\mu}_{1}(\mathbf{X}_{i}))   \right\},
\end{eqnarray}
with $n_{1} = \sum_{i=1}^{n} S_i$ and $n_{0} = \sum_{i=1}^{n} (1-S_i)$. 

The proof can be found in Section \ref{ssec:proof2}.
The difference between the identification in~\eqref{eq:lemma} and~\eqref{eq:lemma2} is that the factor reflecting the additional uncertainty is now $\{1-\pi_{A}(\mathbf{X})\}^{-1}\{1-\pi_{S}(\mathbf{X})\}$, rather than $\{1-\pi_{A}(\mathbf{X})\}^{-1}$. This distinction may adversely affect the asymptotic behavior of the estimator, as consistency of the entire ratio $\{1-\pi_{S}(\mathbf{X})\}/\{1-\pi_{A}(\mathbf{X})\}$ becomes essential; consequently, the observed-data-identifiable nuisance function $\pi_{S}(\mathbf{X})$ may need to be estimated consistently in order to obtain the desired asymptotic properties.

The following corollary presents an alternative form of identification. 

\begin{corollary} \label{cor:ratio} We can rewrite~\eqref{eq:lemma2} as
\begin{equation}\label{eq:ul_density}
\begin{aligned}
\tau^{{\rm UL}}
&=\{\Pr(S = 0)\}^{-1}
\mathbb{E}\Biggl[
\left\{ 1 + \frac{f(\mathbf{X} \mid S = 0, A = 1)}
{f(\mathbf{X} \mid S = 0, A = 0)} \frac{\pi_{0}}{1-\pi_{0}} \right\} \\
&\qquad\qquad\times
\left\{ \mathbb{E}(Y \mid S = 1, \mathbf{X}) -
\mathbb{E}(Y \mid \mathbf{X}) \right\}\Biggr],
\end{aligned}
\end{equation}
where $\pi_{0} = \Pr(A = 1 \mid S = 0)$.
\end{corollary} 

\noindent The above representation does not require specification of $\pi_{S}(\mathbf{X})$ or $\pi_{A}(\mathbf{X})$; instead, it requires the density \textit{ratio} between the treated and control groups within the unlabeled population, together with a prior $\pi_{0}$. Such density ratios are often outputs of PU algorithms based on the exponential tilting framework for the two-sample setting~\citep{liu2025positive, sang2025model}.

\noindent Using the representation in~\eqref{eq:ul_density}, with the density ratio $\Lambda(\mathbf{X}) = f(\mathbf{X} \mid S = 0, A = 1) / f(\mathbf{X} \mid S = 0, A = 0)$, we can construct an alternative AIPW estimator $\widehat{\tau}^{*{\rm UL}}_{{\rm AIPW}}$, which deliberately separates nuisance functions learned from PU algorithms ($\widehat{\Lambda}(\mathbf{X}_{i})$ and $\widehat{\pi}_{0}$) from those identifiable from the observed data ($\widehat{\mu}_{1}(\mathbf{X}_{i})$ and $\widehat{\pi}_{S}(\mathbf{X}_{i})$). Specifically,
\begin{equation}\label{eq:density_estimator}
\begin{aligned}
\widehat{\tau}^{*{\rm UL}}_{{\rm AIPW}}
&=\frac{1}{n_{0}}\sum_{i=1}^{n}\Biggl[
\left\{ 1 + \widehat{\Lambda}(\mathbf{X}_{i})
\frac{\widehat{\pi}_{0}}{1-\widehat{\pi}_{0}} \right\} \\
&\qquad\qquad\times\left\{
\widehat{\mu}_{1}(\mathbf{X}_{i}) +
\frac{S_{i}(Y_{i} - \widehat{\mu}_{1}(\mathbf{X}_{i}))}
{\widehat{\pi}_{S}(\mathbf{X}_{i})} - Y_{i}\right\}\Biggr].
\end{aligned}
\end{equation}
\noindent Although it is tempting to use the estimator in~\eqref{eq:density_estimator}, estimation of the density ratio and $\pi_{S}(\mathbf{X})$ may not be separable, as both depend on the labeling variable $S$. We discuss this issue in Section~\ref{ssec:kato-comparison}.
 
For brevity, we state and prove the consistency and asymptotic normality results for the estimator $\widehat{\tau}^{{\rm UL}}_{{\rm AIPW}}$ only.

\subsection{Asymptotic properties} 
\label{ssec:twosample_theory}

The augmented IPW estimator $\widehat{\tau}^{{\rm UL}}_{{\rm AIPW}}$ in~\eqref{eq:AIPW2} is based on the efficient influence function given below for the observed data $O = (Y,S, \mathbf{X})$ when $\pi_{A}(\mathbf{X})$ is known. 

\begin{lemma} \label{lemma:if2} 
Suppose that $\pi_{A}(\mathbf{X})$ is known. Based on observed data $O = (Y, S, \mathbf{X})$, the efficient influence function of $\tau^{{\rm UL}}$ is 
\begin{equation}\label{eq:if2}
\begin{aligned}
\psi^{{\rm UL}}(O)
&=p^{-1}_{0}\Biggl\{
\frac{1-\pi_{S}(\mathbf{X})}{1-\pi_{A}(\mathbf{X})}
\frac{S-\pi_{S}(\mathbf{X})}{\pi_{S}(\mathbf{X})}
(Y - \mu_{1}(\mathbf{X})) \\
&\qquad\qquad+
\frac{S - \pi_{S}(\mathbf{X})}{1-\pi_{A}(\mathbf{X})}
(\mu(\mathbf{X}) - \mu_{1}(\mathbf{X}))\Biggr\} \\
&\quad - \tau^{{\rm UL}}(1-S)/p_{0},
\end{aligned}
\end{equation}
where $p_{0} = \Pr(S = 0)$.
\end{lemma}
\noindent The second term in~\eqref{eq:if2} reflects the contribution of the factor $\{1-\pi_{A}(\mathbf{X})\}^{-1} \{ 1-\pi_{S}(\mathbf{X}) \}$, whose perturbation depends on the nuisance function $\pi_{S}(\mathbf{X})$. 

The following theorems provide the two-sample counterparts to Theorems~\ref{theorem:robust}--\ref{theorem:asymptotic-parametric}, covering double robustness and asymptotic normality. Unlike the one-sample estimator, the two-sample estimator additionally requires $\mu(\mathbf{X})=\mathbb{E}(Y\mid\mathbf{X})$.

\begin{theorem} \label{theorem:robust2}
The estimator $\widehat{\tau}^{{\rm UL}}_{{\rm AIPW}}$ is consistent for $\tau^{{\rm UL}}$ if $\widehat{\pi}_{A}(\mathbf{X})$ is consistent and either $\widehat{\pi}_{S}(\mathbf{X})$ is consistent or both $\widehat{\mu}(\mathbf{X})$ and $\widehat{\mu}_{1}(\mathbf{X})$ are consistent. 
\end{theorem}

\begin{theorem} \label{theorem:asymptotic2}
Suppose that Assumptions~\ref{as:consistency}--\ref{as:SUTVA}, \ref{as:ignorability0}, and \ref{as:positivity}--\ref{as:key} hold. Under the regularity conditions in Section~\ref{ssec:proof2}, assume that 
the following rate conditions hold:
\begin{itemize}
\item[$(\mathrm{R1}^{\prime})$] $\|\widehat\pi_A(\mathbf{X})-\pi_A(\mathbf{X})\|_2=o_p(n^{-1/2})$,
\item[$(\mathrm{R2}^{\prime})$] $\|\widehat\pi_S(\mathbf{X})-\pi_S(\mathbf{X})\|_2\,\|\widehat\mu_1(\mathbf{X})-\mu_1(\mathbf{X})\|_2=o_p(n^{-1/2})$ and $\|\widehat\pi_S(\mathbf{X})-\pi_S(\mathbf{X})\|_2\,\|\widehat\mu(\mathbf{X})-\mu(\mathbf{X})\|_2=o_p(n^{-1/2})$.
\end{itemize}
Then
\begin{equation*}
\sqrt n\bigl(\widehat\tau^{\rm UL}_{\rm AIPW}-\tau^{\rm UL}\bigr)
\overset{d}{\longrightarrow}N(0,V_{\rm UL}^{\rm eff}),
\end{equation*}
where $V_{\rm UL}^{\rm eff}:=\mathbb E\{\psi^{\rm UL}(O)^2\}$ is the semiparametric efficiency bound.
\end{theorem}

We next consider relaxing Condition $(\mathrm{R1}^{\prime})$ by posing a parametric model for the treatment propensity score. Use the same notation as in Section~\ref{subsec:augment} of the main manuscript, and define
\begin{equation}\label{eq:B-ul-def}
B_{\rm UL}
:=p_0^{-1}\mathbb{E}\left[
\{1-\pi_S(\mathbf{X})\}
\left.
\frac{\partial}{\partial\theta}
\{1-\pi_A(\mathbf X;\theta)\}^{-1}
\right|_{\theta=\theta_0}
\{\mu_1(\mathbf{X})-\mu(\mathbf{X})\}
\right].
\end{equation}

\begin{theorem} \label{theorem:asymptotic-parametric2}
Suppose that Assumptions~\ref{as:consistency}--\ref{as:SUTVA}, \ref{as:ignorability0}, and \ref{as:positivity}--\ref{as:key} hold. Under the regularity conditions in Section~\ref{ssec:proof2}, suppose 
that rate condition $(\mathrm{R2}^{\prime})$ in Theorem~\ref{theorem:asymptotic2} hold. If $\widehat{\theta}$, the estimator of the finite-dimension parameter in the treatment propensity score model, satisfies the $\sqrt{n}$ asymptotic linear expansion in Equation~\eqref{eq:theta-al}, then
\begin{equation*}
\sqrt{n}(\widehat\tau^{\rm UL}_{\rm AIPW}-\tau^{\rm UL})
=\frac{1}{\sqrt{n}}\sum_{i=1}^n
\{\psi^{\rm UL}(O_i)+B_{\rm UL}^\top\xi_\theta(O_i)\}
+o_p(1).
\end{equation*}
Therefore,
\begin{equation*}
\sqrt{n}(\widehat\tau^{\rm UL}_{\rm AIPW}-\tau^{\rm UL})
\overset{d}{\longrightarrow}N(0,V_{{\rm UL}}^{\rm par}),
\qquad
V_{{\rm UL}}^{\rm par}
:=\mathbb E\left[
\{\psi^{\rm UL}(O)+B_{\rm UL}^\top\xi_\theta(O)\}^2
\right].
\end{equation*}
\end{theorem}
The asymptotic variance of $V_{{\rm UL}}^{\rm par}$ includes the generally nonzero covariance between $\psi^{\rm UL}(O)$ and $B_{\rm UL}^\top\xi_\theta(O)$, with a structure similar to that of $V^{\rm par}$. Proofs of the above results are provided in Supplementary Section~\ref{ssec:proof2}.

\section{Partial identification for the average treatment effect without Assumption \ref{as:key}}
\label{sec:ATEbound}

We establish sharp bounds for the ATE under Assumptions~\ref{as:consistency}--\ref{as:PU} but without Assumption \ref{as:key}. By consistency and treatment ignorability, $\mathbb{E}(Y^a\mid\mathbf{X})=\mathbb{E}(Y\mid A=a,\mathbf{X})$. Then, by the law of total expectation, 
\begin{equation}\label{eq:no-a6-identity}
\quad
\mathbb{E}(Y^1-Y^0\mid\mathbf{X})
=\frac{\mu(\mathbf{X})-\mathbb{E}(Y\mid A=0,\mathbf{X})}{\pi_A(\mathbf{X})},
\quad
\end{equation}
given the treatment positivity. In~\eqref{eq:no-a6-identity}, given that $\mu(\mathbf{X})$ and $\pi_{A}(\mathbf{X})$ are identifiable, bounds on $\mathbb{E}(Y\mid A=0,\mathbf{X})$ provide bounds on the conditional treatment effect in~\eqref{eq:no-a6-identity}. Averaging these bounds over the distribution of $\mathbf{X}$ yields bounds on the ATE.
%
Before proceeding, we introduce additional notations for simplicity. Let
\begin{equation}\label{eq:no-a6-r}
r(\mathbf{X}):=\Pr(A=0\mid S=0,\mathbf{X})
=\frac{1-\pi_A(\mathbf{X})}{1-\pi_S(\mathbf{X})}\in(0,1].
\end{equation}
Denote by $F_0(y \mid \mathbf{X})$ the cumulative distribution function of $Y$ given $S=0$ and $\mathbf{X}$. Let $F_0^{-1}(u \mid \mathbf{X})$ be the quantile of $Y$ given $S=0$ and $\mathbf{X}$:
\[
F_0^{-1}(u\mid\mathbf{X}):=\inf\{y: F_0(y \mid \mathbf{X}) \ge u\},\qquad 0<u<1.
\]

\begin{lemma}\label{lemma:no-a6-bounds}
Under Assumptions~\ref{as:positivity}~and~\ref{as:PU}, for each $\mathbf{x} \in \Omega_{\mathbf{X}}$,
\begin{equation}\label{eq:no-a6-control}
\begin{gathered}
\frac{1}{r(\mathbf{x})}\int_0^{r(\mathbf{x})}F_0^{-1}(u\mid\mathbf{x})\,du \\
\le\ \mathbb{E}(Y\mid A=0,\mathbf{X}=\mathbf{x}) \\
\le\ \frac{1}{r(\mathbf{x})}\int_{1-r(\mathbf{x})}^1F_0^{-1}(u\mid\mathbf{x})\,du.
\end{gathered}
\end{equation}
Both bounds are sharp in a sense that there exists a probability distribution such that the equality is achieved. Therefore, under Assumptions~\ref{as:consistency}--\ref{as:PU}, the sharp bounds for the ATE are:
\begin{equation}\label{eq:no-a6-ate}
\begin{gathered}
\mathbb{E}\!\left[
\frac{\displaystyle\mu(\mathbf{X})-\frac{1}{r(\mathbf{X})}
\int_{1-r(\mathbf{X})}^1 F_0^{-1}(u\mid\mathbf{X})\,du}{\pi_A(\mathbf{X})}
\right]\\[2mm]
\le \mathbb{E}(Y^1-Y^0)\\[2mm]
\le
\mathbb{E}\!\left[
\frac{\displaystyle\mu(\mathbf{X})-\frac{1}{r(\mathbf{X})}
\int_0^{r(\mathbf{X})} F_0^{-1}(u\mid\mathbf{X})\,du}{\pi_A(\mathbf{X})}
\right].
\end{gathered}
\end{equation}    
\end{lemma}

The proof is provided in Supplementary Section~\ref{ssec:proof3}.
As a corollary, we can derive bounds that allow $\pi_A(\mathbf{X})$ to be unknown.
For a specified sensitivity parameter $\delta\in[0,1)$, assume that
\begin{equation}\label{eq:no-a6-delta}
r(\mathbf{X}) = \Pr(A=0\mid S=0,\mathbf{X})\ge 1-\delta
\qquad\text{almost surely.}
\end{equation}
For example, $\delta = 0.2$ allows at most 20\% of unlabeled population within each covariate stratum to be treated. This restriction implies $r(\mathbf{X})\in[1-\delta,1]$. Combining this range with  $\pi_A(\mathbf{X})=1-\{1-\pi_S(\mathbf{X})\}r(\mathbf{X})$ gives the following corollary.

\begin{corollary}
\label{lemma:no-a6-delta}
Suppose Assumptions~\ref{as:consistency}--\ref{as:PU} hold and
\eqref{eq:no-a6-delta} holds for a specified $\delta\in[0,1)$.
Define
\begin{equation}\label{eq:no-a6-delta-lower}
L_\delta(\mathbf{X})
=
\inf_{r\in[1-\delta,1]}
\frac{
\displaystyle
\mu(\mathbf{X})-\frac1r\int_{1-r}^1F_0^{-1}(u\mid\mathbf{X})\,du
}{
\displaystyle
1-\{1-\pi_S(\mathbf{X})\}r
}
\end{equation}
and
\begin{equation}\label{eq:no-a6-delta-upper}
U_\delta(\mathbf{X})
=
\sup_{r\in[1-\delta,1]}
\frac{
\displaystyle
\mu(\mathbf{X})-\frac1r\int_0^rF_0^{-1}(u\mid\mathbf{X})\,du
}{
\displaystyle
1-\{1-\pi_S(\mathbf{X})\}r
}.
\end{equation}
Then the sharp identified interval for
$\mathbb{E}(Y^1-Y^0\mid\mathbf{X})$ is
$[L_\delta(\mathbf{X}),U_\delta(\mathbf{X})]$.
The sharp bounds for the marginal ATE are
\begin{equation}\label{eq:no-a6-delta-ate}
\mathbb{E}\{L_\delta(\mathbf{X})\}
\le
\mathbb{E}(Y^1-Y^0)
\le
\mathbb{E}\{U_\delta(\mathbf{X})\}.
\end{equation}
\end{corollary}

For a specified $\delta$, the endpoints in the corollary depend only on
the observed-data identifiable $\pi_S(\mathbf{X})$, $\mu(\mathbf{X})$, $F_0^{-1}(\cdot\mid\mathbf{X})$, and the distribution
of $\mathbf{X}$. Therefore, these endpoints are identified from the observed data without requiring identification fo $\pi_{A}(\mathbf{X})$.

For illustration, consider a setting without covariates where $\Pr(S=1)=0.5$, $\mathbb{E}(Y)=0.7$, $Y\mid S=0$ follows ${\rm Unif}(0,1)$, and $\delta=0.2$. Corollary~\ref{lemma:no-a6-delta} yields the bounds $1/6\leq\tau\leq1/2$, which establish a positive ATE without imposing Assumption~\ref{as:key} or identifying $\pi_A$.

\noindent \textbf{Remark.} \citet[Corollary~4.1]{horowitz1995identification} derive sharp bounds
on a component mean in a mixture of two distributions, using trimmed
means of the mixture distribution.
\citet[Propositions~1a and~1b]{lee2009training} use this result to derive
bounds on the ATE for the always-selected population (individuals
whose outcomes are observed regardless of treatment status)
under monotone sample selection.
We adapt the derivation in \citet{lee2009training} to obtain bounds
on $\mathbb{E}(Y\mid A=0,\mathbf{X}=\mathbf{x})$ under the PU treatment assumption.

\section{Proof}
\label{sec:proof}

\subsection{Proof under a one-sample setting} \label{ssec:proof1}

\begin{proof}[Proof of Lemma~\ref{lemma:lemma1}]

\begin{align*}
\tau &:= \mathbb{E}(Y^{1} - Y^{0}) \\
&= \mathbb{E}(\mathbb{E}(Y^{1} \mid A =1, \mathbf{X}) -
\mathbb{E}(Y^{0} \mid A =0, \mathbf{X})) \\
&\qquad (\text{Assumption}~\ref{as:ignorability}) \\
&= \mathbb{E}(\mathbb{E}(Y^{1} \mid A =1, S = 1, \mathbf{X}) -
\mathbb{E}(Y^{0} \mid A =0, \mathbf{X})) \\
&\qquad (\text{Assumption}~\ref{as:key}) \\
&= \mathbb{E}(\mathbb{E}(Y \mid A =1, S = 1, \mathbf{X}) -
\mathbb{E}(Y \mid A =0, \mathbf{X})) \\
&\qquad (\text{Assumption}~\ref{as:consistency}) \\
&= \mathbb{E}(\mathbb{E}(Y \mid S = 1, \mathbf{X}) -
\mathbb{E}(Y \mid A =0, \mathbf{X})) \\
&\qquad (\text{Assumption}~\ref{as:PU}) \\
&\stackrel{(*)}{=} \mathbb{E}\Biggl[ \mathbb{E}(Y \mid S = 1, \mathbf{X}) -
\left\{ \mathbb{E}\left(\frac{Y}{1-\pi_{A}(\mathbf{X})}
\mid \mathbf{X} \right) \right. \\
&\qquad\qquad\left. - \mathbb{E}\left(
Y\frac{\pi_{A}(\mathbf{X})}{1-\pi_{A}(\mathbf{X})}
\mid S=1, \mathbf{X} \right) \right\}\Biggr] \\
&= \mathbb{E}\Biggl[\mathbb{E}(Y \mid S = 1, \mathbf{X}) +
\frac{\pi_{A}(\mathbf{X})}{1-\pi_{A}(\mathbf{X})}
\mathbb{E}(Y \mid S=1, \mathbf{X}) \\
&\qquad\qquad -\frac{1}{1-\pi_{A}(\mathbf{X})}
\mathbb{E}(Y \mid \mathbf{X})\Biggr] \\
&= \mathbb{E}\left[\frac{1}{1-\pi_{A}(\mathbf{X})}
\{\mathbb{E}(Y \mid S = 1, \mathbf{X}) -
\mathbb{E}(Y \mid \mathbf{X})\}\right].
\end{align*}
\noindent
In (*), we use 
$\mathbb{E}(Y \mid \mathbf{X})=\pi_A(\mathbf{X}) \mathbb{E}(Y \mid A=1, \mathbf{X})+\left\{1-\pi_A(\mathbf{X})\right\} \mathbb{E}(Y \mid A=0, \mathbf{X})$.

\end{proof}

\begin{proof}[Proof of Lemma~\ref{theorem:if}]

Let $h(\mathbf{X}) := \{ 1-\pi_{A}(\mathbf{X})\}^{-1}$ with $\mathbb{E}[h(\mathbf{X})^2] < \infty$, and recall the notation $\mu(\mathbf{X}) = \mathbb{E}(Y \mid \mathbf{X})$ and $\mu_1(\mathbf{X}) = \mathbb{E}(Y \mid S=1, \mathbf{X})$. Then the following functional denotes the estimand that depends on the data-generating distribution $P$ of the observed data $O=(Y, S, \mathbf{X})$:
\begin{eqnarray} \label{eq:parameter}
\tau(P) &:=& \mathbb{E}_{P}\left[ h(\mathbf{X}) \{\mu_{1}(\mathbf{X}) - \mu(\mathbf{X}) \} \right] \\ 
&=& \mathbb{E}_{P} \left[ h(\mathbf{X}) \left\{ \frac{\mathbb{E}(Y S \mid \mathbf{X})}{\pi_{S}(\mathbf{X})} - Y \right\} \right]. \nonumber
\end{eqnarray}
The first term in the last equation is a weighted version of the augmented inverse probability form, of which conditional mean appears in conventional missing-data context, while the second term is simply a (weighted) mean of the observed data.
 Define $\psi_{\theta_{1}}(O)$ for $\theta_{1}(P):=\mathbb{E}_{P}[h(\mathbf{X})\mu_{1}(\mathbf{X})]$ and $\psi_{\theta_{2}}(O)$ for $\theta_{2}(P):=\mathbb{E}_{P}[h(\mathbf{X})\mu(\mathbf{X})]$, so that $\tau(P)=\theta_{1}(P)-\theta_{2}(P)$. Applying the standard influence-function results for $\theta_1$ and $\theta_2$ gives:
\begin{eqnarray*}
\psi_{\theta_{1}}(O) &=& h(\mathbf{X}) \left[ \frac{S }{\pi_{S}(\mathbf{X})} \left\{ Y - \mu_{1}(\mathbf{X}) \right\} + \mu_{1}(\mathbf{X}) \right] - \theta_{1} \\ 
\psi_{\theta_{2}}(O) &=& h(\mathbf{X})Y - \theta_{2}.
\end{eqnarray*}
Therefore, by linearity of pathwise derivatives and efficient influence functions, the efficient influence function for $\tau$, $\psi(O)$, is $\psi_{\theta_{1}}(O) - \psi_{\theta_{2}}(O)$; that is,
\begin{eqnarray} \label{eq:supp_psi}
\psi(O) 
&=& \frac{1}{1-\pi_{A}(\mathbf{X})} \left[ \frac{S}{\pi_{S}(\mathbf{X})} \left\{ Y - \mu_{1}(\mathbf{X})\right\} + \mu_{1}(\mathbf{X}) - Y \right] - \tau. 
\end{eqnarray}

\end{proof}

\begin{proof}[Proof of Theorem~\ref{theorem:robust}]

Given that $\pi_{A}(\mathbf{X})$ is consistent, suppose that $\widehat{\pi}_{S}(\mathbf{X}) \overset{n \rightarrow \infty}{\longrightarrow} \pi_{S}(\mathbf{X})$ and $\widehat{\mu}_{1}(\mathbf{X}) \overset{n \rightarrow \infty}{\longrightarrow} \mu^{*}_{1}(\mathbf{X}) \neq \mu_{1}(\mathbf{X})$.

\begin{eqnarray*}
\widehat{\tau}_{{\rm AIPW}} &\rightarrow& \mathbb{E}\left[ \frac{1}{1-\pi_{A}(\mathbf{X})} \left\{ \mu^{*}_{1}(\mathbf{X}) \left( 1 - \frac{S}{\pi_{S}(\mathbf{X})} \right) + \frac{SY}{\pi_{S}(\mathbf{X})} - Y \right\} \right] \\ 
&=&\mathbb{E}\left[ \frac{1}{1-\pi_{A}(\mathbf{X})} \left\{ \mu^{*}_{1}(\mathbf{X}) \left( 1 - \frac{\mathbb{E}(S \mid \mathbf{X} ) }{\pi_{S}(\mathbf{X})} \right) + \frac{\mathbb{E}(SY \mid \mathbf{X}) }{\pi_{S}(\mathbf{X})} - Y \right\} \right] \\
&=& \mathbb{E}\left[ \frac{1}{1-\pi_{A}(\mathbf{X})} \left\{ \frac{\mathbb{E}(Y \mid S = 1, \mathbf{X}) \Pr(S=1 \mid \mathbf{X}) }{\pi_{S}(\mathbf{X})} - Y \right\} \right] \\
&=& \mathbb{E}\left[ \frac{1}{1-\pi_{A}(\mathbf{X})} \left\{ \mathbb{E}(Y \mid S = 1, \mathbf{X}) - Y \right\} \right]  \\ 
&=& \tau.
\end{eqnarray*}

Now suppose that $\widehat{\mu}_{1}(\mathbf{X}) \overset{n \rightarrow \infty}{\longrightarrow} \mu_{1}(\mathbf{X})$ and $\widehat{\pi}_{S}(\mathbf{X}) \overset{n \rightarrow \infty}{\longrightarrow} \pi^{*}_{S}(\mathbf{X}) \neq \pi_{S}(\mathbf{X})$.

\begin{align*}
\widehat{\tau}_{{\rm AIPW}} &\rightarrow
\mathbb{E}\left[ \frac{1}{1-\pi_{A}(\mathbf{X})}
\left\{ \mu_{1}(\mathbf{X}) +
\frac{S(Y - \mu_{1}(\mathbf{X}))}{\pi^{*}_{S}(\mathbf{X})}
- Y \right\} \right] \\
&= \mathbb{E}\Biggl[ \frac{1}{1-\pi_{A}(\mathbf{X})}
\Biggl\{ \mu_{1}(\mathbf{X}) - \mathbb{E}(Y \mid \mathbf{X}) \\
&\qquad\qquad+
\frac{\mathbb{E}(SY \mid \mathbf{X}) -
\mathbb{E}(S \mid \mathbf{X})\mu_{1}(\mathbf{X})}
{\pi^{*}_{S}(\mathbf{X})}\Biggr\}\Biggr] \\
&= \mathbb{E}\Biggl[ \frac{1}{1-\pi_{A}(\mathbf{X})}
\Biggl\{ \mu_{1}(\mathbf{X}) - \mathbb{E}(Y \mid \mathbf{X}) \\
&\qquad\qquad+
\frac{\mathbb{E}(S \mid \mathbf{X})}
{\pi^{*}_{S}(\mathbf{X})}
\{\mathbb{E}(Y \mid S =1, \mathbf{X})-\mu_{1}(\mathbf{X})\}
\Biggr\}\Biggr] \\
&= \mathbb{E}\left[ \frac{1}{1-\pi_{A}(\mathbf{X})}
\{\mu_{1}(\mathbf{X}) - \mathbb{E}(Y \mid \mathbf{X})\}
\right] \\
&= \tau.
\end{align*}

\end{proof}

\begin{proof}[Proof of Theorem~\ref{theorem:asymptotic}]
Let $\mu(\mathbf{X}) = \mathbb{E}(Y \mid \mathbf{X})$, and let $\eta(\mathbf{X}) := (\mu_{1}(\mathbf{X}), \pi_{A}(\mathbf{X}), \pi_{S}(\mathbf{X}))$ denote nuisance functions, where $\mu_{1}(\mathbf{X})=\mathbb{E}(Y \mid S=1,\mathbf{X})$, $\pi_A(\mathbf{X})=\Pr(A=1\mid \mathbf{X})$, and $\pi_S(\mathbf{X})=\Pr(S=1\mid \mathbf{X})$. For simplicity, we omit $(\mathbf{X})$ from the nuisance functions in this proof. Write $\eta_0$ for the true nuisance functions and $\widehat{\eta}:=(\widehat{\mu}_{1}, \widehat{\pi}_{A}, \widehat{\pi}_{S})$ for their estimators. Let $\psi(O;\eta)$ denote the efficient influence function in~\eqref{eq:supp_psi} with $\mathbb{E}\{\psi(O;\eta_0)\}=0$.
We write $\mathbb{P}_n f := n^{-1}\sum_{i=1}^n f(O_i)$ and $\mathbb{P}f:=\mathbb{E}\{f(O)\}$ for a deterministic function $f$. By definition of the efficient influence function-based estimator,
\begin{equation}\label{eq:onesample-linear}
\widehat{\tau}_{{\rm AIPW}} - \tau
= \mathbb{P}_n \psi(O;\widehat{\eta}).
\end{equation}
Assume i.i.d.\ sampling $O_1,\ldots,O_n \sim P$. In addition to rate conditions (R1) and (R2) stated in the theorem, suppose that the following conditions hold. 
\begin{enumerate}
\item[(C1)] $\mathbb{E}\{ \psi(O;\eta_0)^2 \} < \infty$.
\item[(C2)] $\mathbb{E}( \mu^2 ) < \infty$ and $\mathbb{E}( \mu^2_{1} ) < \infty$.
\item[(C3)] (Positivity) There exists $\epsilon>0$ such that $1-\pi_A >\epsilon$ and $\pi_S >\epsilon$ almost surely. In addition, either (i) the estimators are truncated so that $1-\widehat{\pi}_A >\epsilon$ and $\widehat{\pi}_S >\epsilon$ almost surely, or (ii) these inequalities hold with probability tending to one.
\item[(C4)] (Cross-fitting or empirical-process control) The estimator $\widehat{\tau}_{{\rm AIPW}}$ satisfies 
$(\mathbb{P}_n-\mathbb{P})\{\psi(O;\widehat{\eta})-\psi(O;\eta_0)\}=o_p(n^{-1/2})$
(e.g., by using cross-fitting).
\end{enumerate}

Decompose
\begin{align*}
\widehat{\tau}_{{\rm AIPW}} - \tau
&= \mathbb{P}_n \psi(O;\eta_0) \\
&\quad+ (\mathbb{P}_n-\mathbb{P})\{\psi(O;\widehat{\eta})-\psi(O;\eta_0)\}\\
&\quad+ \mathbb{P}\{\psi(O;\widehat{\eta})-\psi(O;\eta_0)\}.
\end{align*}
Since by condition (C4), $\sqrt{n}\,(\mathbb{P}_n-\mathbb{P})\{\psi(O;\widehat{\eta})-\psi(O;\eta_0)\}=o_p(1)$, then the preceding decomposition gives
\begin{equation}
\sqrt{n}\left( \widehat{\tau}_{{\rm AIPW}} - \tau \right)
= \sqrt{n}\, \mathbb{P}_n \psi(O;\eta_0)
+ \sqrt{n}\, \mathbb{P}\{\psi(O;\widehat{\eta})-\psi(O;\eta_0)\}
+o_p(1) .
\label{eq:onesample-rb-decomposition}
\end{equation}
We refer to the term $\mathbb{P}\{\psi(O;\widehat{\eta})-\psi(O;\eta_0)\}$ as the ``regularization bias'' (RB). 
For RB, conditioning on $\mathbf X$ and condition (C3) gives
\begin{eqnarray}
(\text{RB})
&=& \mathbb{E}\left[
\psi(O;\widehat{\mu}_{1},\widehat{\pi}_{A},\widehat{\pi}_{S})
-\psi(O;\mu_{1},\pi_{A},\pi_{S})
\right] \nonumber \\
&=& \mathbb{E}\left[
\frac{1}{1-\widehat{\pi}_{A}}
\left\{
\frac{(\mu_{1}-\widehat{\mu}_{1})\pi_{S}}
{\widehat{\pi}_{S}}
+\widehat{\mu}_{1}-\mu
\right\}
-\frac{1}{1-\pi_{A}}\{\mu_{1}-\mu\}
\right] \nonumber \\
&=& \mathbb{E}\left[
\frac{1}{1-\widehat{\pi}_{A}}
\left\{
\mu_{1}-\mu
+\frac{\widehat{\pi}_{S}-\pi_{S}}{\widehat{\pi}_{S}}
(\widehat{\mu}_{1}-\mu_{1})
\right\}
-\frac{1}{1-\pi_{A}}(\mu_{1}-\mu)
\right] \nonumber\\
&=& \mathbb{E}\left[
\frac{\widehat{\pi}_{A}-\pi_{A}}
{(1-\pi_{A})(1-\widehat{\pi}_{A})}
(\mu_{1}-\mu)
\right] + \mathbb{E}\left[
\frac{1}{1-\widehat{\pi}_{A}}
\frac{\widehat{\pi}_{S}-\pi_{S}}
{\widehat{\pi}_{S}}
(\widehat{\mu}_{1}-\mu_{1})
\right]. \label{eq:onesample-rb-identity}
\end{eqnarray}
By (C2)--(C3), the Cauchy--Schwarz inequality, and the boundedness of the inverse-propensity weights, there exist constants $C_1,C_2>0$ (not depending on $n$) such that
\begin{eqnarray*}
|\text{RB}|
&\leq&
C_1
\sqrt{\mathbb{E}\left[
(\widehat{\pi}_{A}-\pi_{A})^2
\right]} +
C_2
\sqrt{
\mathbb{E}\left[
(\widehat{\pi}_{S}-\pi_{S})^2
\right]
\mathbb{E}\left[
(\widehat{\mu}_{1}-\mu_{1})^2
\right]
}.
\end{eqnarray*}

By the rate assumptions (R1) and (R2), $\mathrm{RB}=o_p(n^{-1/2})$, hence $\sqrt{n}\,\mathrm{RB}=o_p(1)$.
Therefore,
\begin{eqnarray*}
\sqrt{n}\left(\widehat{\tau}_{{\rm AIPW}}-\tau\right)
=
\frac{1}{\sqrt{n}}\sum_{i=1}^n \psi(O_i;\eta_0) + o_p(1).
\end{eqnarray*}
By the central limit theorem and condition (C1),
\begin{eqnarray*}
\frac{1}{\sqrt{n}}\sum_{i=1}^n \psi(O_i;\eta_0)\ \overset{d}{\longrightarrow}\ N\left(0,\,V^{{\rm eff}}\right),
\qquad
V^{{\rm eff}}:=\mathbb{E}\left\{\psi(O;\eta_0)^2\right\}.
\end{eqnarray*}
\end{proof}

\begin{proof}[Proof of Theorem~\ref{theorem:asymptotic-parametric}]
Retain the notation and Conditions (C1)--(C4) from the proof of
Theorem~\ref{theorem:asymptotic}, and continue to suppress the argument
$\mathbf X$ from the nuisance functions. 
With a slight abuse of notation, we continue to use $\eta_0$ and $\widehat\eta$ to denote the true nuisance components and their estimators, respectively. Under the parametric model $\pi_A(\mathbf{X}; \theta)$, the true component $\pi_{A}$ is represented by $\pi_{A}(\cdot; \theta_{0})$, and its estimator $\widehat{\pi}_{A}$ is represented by $\pi_{A}(\cdot; \widehat{\theta})$. 

Define
\begin{equation*}
h_\theta(\mathbf{X})=\{1-\pi_A(\mathbf{X};\theta)\}^{-1},
\end{equation*}
and $\nabla_\theta h_{\theta}(\mathbf X)$ and $\nabla_\theta^2 h_\theta(\mathbf X)$ denote, respectively, the gradient and Hessian matrix of $h_{\theta}(\mathbf X)$ with respect to $\theta$.
Suppose that the following conditions hold.
\begin{enumerate}
\item[(C5)] $\mathbb E\|\xi_\theta(O)\|^2<\infty$.
\item[(C6)] The function $h_\theta$ is twice continuously differentiable in a
neighborhood $\mathcal N$ of $\theta_0$,
$\mathbb E\|\nabla_\theta h_{\theta_0}\|^2<\infty$, and
\begin{equation*}
\mathbb E\left[
|\mu_1-\mu|
\sup_{\theta\in\mathcal N}
\|\nabla_\theta^2h_\theta\|
\right]<\infty,
\end{equation*}
where $\|\cdot\|$ denotes the Euclidean norm when applied to a vector and the spectral (operator) norm when applied to a matrix.  
\end{enumerate}

The decomposition in~\eqref{eq:onesample-rb-decomposition} from the Proof of Theorem~\ref{theorem:asymptotic} continues to hold.
By the parametric specification, (RB) in~\eqref{eq:onesample-rb-identity} becomes
\begin{equation}
(\mathrm{RB})
= \mathbb E\left[
\{h_{\widehat\theta}-h_{\theta_0}\}(\mu_1-\mu)
\right] 
+\mathbb E\left[
h_{\widehat\theta}
\frac{\widehat\pi_S-\pi_S}{\widehat\pi_S}
(\widehat\mu_1-\mu_1)
\right].\label{eq:onesample-parametric-rb}
\end{equation}
For the first term, a second-order Taylor expansion gives
\begin{equation*}
h_{\widehat\theta}-h_{\theta_0}
=\nabla_\theta h_{\theta_0}^\top
(\widehat\theta-\theta_0)
+\frac12(\widehat\theta-\theta_0)^\top
\nabla_\theta^2h_{\widetilde\theta}
(\widehat\theta-\theta_0),
\end{equation*}
where $\widetilde\theta$ lies on the line segment joining $\theta_0$ and
$\widehat\theta$. Therefore,
\begin{align*}
\mathbb E\left[
\{h_{\widehat\theta}-h_{\theta_0}\}(\mu_1-\mu)
\right]
&=\mathbb E\left[
\nabla_\theta h_{\theta_0}(\mu_1-\mu)
\right]^\top(\widehat\theta-\theta_0)+R_n\\
&=B^\top(\widehat\theta-\theta_0)+R_n,
\end{align*}
where $R_n$ collects the quadratic Taylor remainder. The second equality follows from the definition of $B$. Moreover,
\begin{align*}
|R_n|
&\leq\frac12\|\widehat\theta-\theta_0\|^2
\mathbb E\left[
|\mu_1-\mu|
\sup_{\theta\in\mathcal N}
\|\nabla_\theta^2h_\theta\|
\right] \\ 
& = O_{p}(n^{-1}).
\end{align*}
The final bound follows from the $\sqrt{n}$ asymptotic linearity of $\widehat{\theta}$ in~\eqref{eq:theta-al} and Condition (C6). Therefore, $|R_n| = o_{p}(n^{-1/2})$.

By Condition (C3) and the
Cauchy--Schwarz inequality, the second term
in~\eqref{eq:onesample-parametric-rb} satisfies
\begin{equation*}
O_p\left(
\|\widehat\pi_S-\pi_S\|_2
\|\widehat\mu_1-\mu_1\|_2
\right)=o_p(n^{-1/2}).
\end{equation*}
Consequently,
\begin{equation}\label{eq:parametric-rb-expansion}
(\mathrm{RB})
=B^\top(\widehat\theta-\theta_0)+o_p(n^{-1/2}).
\end{equation}

Now, substituting~\eqref{eq:parametric-rb-expansion}
into~\eqref{eq:onesample-rb-decomposition}, and then
applying the $\sqrt{n}$ asymptotic linear expansion of $\widehat{\theta}$ gives
\begin{equation*}
\sqrt n(\widehat\tau_{{\rm AIPW}}-\tau)
=\frac{1}{\sqrt n}\sum_{i=1}^n
\{\psi(O_i)+B^\top\xi_\theta(O_i)\}+o_p(1).
\end{equation*}
Conditions (C1), (C2), (C5), and (C6)
ensure that the influence function, $\psi(O)+B^\top\xi_\theta(O)$, has finite variance; that is, $V^{\rm par} < \infty$. Finally, the central
limit theorem and Slutsky's theorem yield the asymptotic normality stated in the theorem with the asymptotic variance of $V^{\rm par} =V^{\rm eff} + 2B^\top\mathbb E\{\xi_\theta(O)\psi(O)\} + B^\top\Sigma_\theta B$.
\end{proof}

\subsection{Proof under a two-sample setting} \label{ssec:proof2}

\begin{proof}[Proof of Lemma~\ref{lemma:lemma2}]

\begin{align*}
\tau^{{\rm UL}} &:= \mathbb{E}(Y^{1} - Y^{0} \mid S = 0) \\
&= \mathbb{E}(\mathbb{E}(Y^{1} \mid \mathbf{X}, S = 0)
   - \mathbb{E}(Y^{0} \mid \mathbf{X}, S = 0) \mid S = 0) \\
&= \mathbb{E}\bigl(\mathbb{E}(Y^{1} \mid A =1, S = 0, \mathbf{X}) \\
&\qquad - \mathbb{E}(Y^{0} \mid A =0, S = 0, \mathbf{X}) \mid S = 0\bigr)
   \\
&\qquad (\text{Assumption~\ref{as:ignorability0}}) \\
&= \mathbb{E}\bigl(\mathbb{E}(Y \mid A =1, S = 0, \mathbf{X}) \\
&\qquad - \mathbb{E}(Y \mid A =0, S = 0, \mathbf{X}) \mid S = 0\bigr)
   \\
&\qquad (\text{Assumption}~\ref{as:consistency}) \\
&= \mathbb{E}\bigl(\mathbb{E}(Y \mid A =1, S = 1, \mathbf{X}) \\
&\qquad - \mathbb{E}(Y \mid A =0, S = 0, \mathbf{X}) \mid S = 0\bigr)
   \\
&\qquad (\text{Assumption}~\ref{as:key}) \\
&= \mathbb{E}(\mathbb{E}(Y \mid S = 1, \mathbf{X})
   - \mathbb{E}(Y \mid A =0, \mathbf{X}) \mid S = 0) \\
&\qquad (\text{Assumption}~\ref{as:PU}) \\
&\stackrel{(*)}{=} \mathbb{E}\Biggl(\mathbb{E}(Y \mid S = 1, \mathbf{X})
   - \Biggl\{\mathbb{E}\left(\frac{Y}{1-\pi_{A}(\mathbf{X})} \mid \mathbf{X}\right) \\
&\qquad - \mathbb{E}\left(Y\frac{\pi_{A}(\mathbf{X})}{1-\pi_{A}(\mathbf{X})}
   \mid S=1, \mathbf{X}\right)\Biggr\}\mid S = 0\Biggr) \\
&= \mathbb{E}\left(\frac{1}{1-\pi_{A}(\mathbf{X})}
   \left\{\mathbb{E}(Y \mid S = 1, \mathbf{X})-\mathbb{E}(Y \mid \mathbf{X})\right\}
   \mid S = 0\right) \\
&= \int \left\{\frac{1}{1-\pi_{A}(\mathbf{X})}
   \left\{\mathbb{E}(Y \mid S = 1, \mathbf{X})-\mathbb{E}(Y \mid \mathbf{X})\right\}\right\}
   \\
&\qquad \times dF(\mathbf{X} \mid S = 0) \\
&= \int \left\{\frac{1}{1-\pi_{A}(\mathbf{X})}
   \left\{\mathbb{E}(Y \mid S = 1, \mathbf{X})-\mathbb{E}(Y \mid \mathbf{X})\right\}\right\}
   \\
&\qquad \times \frac{\Pr(S=0 \mid \mathbf{X}) dF(\mathbf{X})}{\Pr(S=0)} \\
&= \frac{1}{\Pr(S=0)}\int\frac{1-\pi_{S}(\mathbf{X})}{1-\pi_{A}(\mathbf{X})}
   \left\{\mathbb{E}(Y \mid S = 1, \mathbf{X})-\mathbb{E}(Y \mid \mathbf{X})\right\}
   dF(\mathbf{X}) \\
&= \{\Pr(S=0)\}^{-1}\mathbb{E}\left(\frac{1-\pi_{S}(\mathbf{X})}{1-\pi_{A}(\mathbf{X})}
   \left\{\mathbb{E}(Y \mid S = 1, \mathbf{X})-\mathbb{E}(Y \mid \mathbf{X})\right\}\right).
\end{align*}
\noindent
In (*), we use 
$\mathbb{E}(Y \mid \mathbf{X})=\pi_A(\mathbf{X}) \mathbb{E}(Y \mid A=1, \mathbf{X})+\left\{1-\pi_A(\mathbf{X})\right\} \mathbb{E}(Y \mid A=0, \mathbf{X})$.
\end{proof}

\begin{proof}[Proof of Corollary~\ref{cor:ratio}]
The result follows directly from
\begin{eqnarray*}
\frac{1 - \pi_{S}(\mathbf{X})}{1-\pi_{A}(\mathbf{X})} &=&  \frac{\Pr(S = 0, A =1 \mid \mathbf{X}) + \Pr(S=0, A = 0 \mid \mathbf{X})}{ \Pr(S=0, A = 0 \mid \mathbf{X})} \\ &=& 1 + \frac{f(\mathbf{X} \mid S = 0, A = 1) \Pr(A = 1 \mid S = 0) \Pr(S = 0)}{f(\mathbf{X} \mid S = 0, A = 0) \Pr(A = 0 \mid S = 0) \Pr(S = 0)} \\ 
&=& 1 + \frac{f(\mathbf{X} \mid S = 0, A = 1)}{f(\mathbf{X} \mid S = 0, A = 0)}\frac{\pi_0}{1-\pi_0}.
\end{eqnarray*}
\end{proof}

\begin{proof}[Proof of Lemma~\ref{lemma:if2}]
Let
\[
g(\mathbf X):=\frac{1-\pi_S(\mathbf X)}{1-\pi_A(\mathbf X)},\qquad
p_0:=\mathbb E(1-S),
\]
and assume $\mathbb E\{g(\mathbf X)^2\}<\infty$. Define $\widetilde\theta_1(P):=\mathbb E_P(1-S)=p_0$  and 
$\widetilde\theta_2(P):=\mathbb E_P \left[g(\mathbf X)\{\mu_1(\mathbf X)-\mu(\mathbf X)\}\right]$, 
so that $\tau^{{\rm UL}}(P)=\widetilde\theta_2(P)/{\widetilde\theta_1(P)}$.

Since $\widetilde\theta_1(P)=\mathbb E_P(1-S)$ is a marginal mean,
\[
\psi_{\widetilde\theta_1}(O)=(1-S)-\widetilde{\theta}_{1}.
\]

Given $g(\mathbf{X})$, using the results of Proof of Lemma~\ref{theorem:if}, a mean-zero influence function for $\widetilde{\theta}_{2}(P)$ is 
\begin{eqnarray*}
g(\mathbf X)\left\{\frac{S}{\pi_S(\mathbf X)}\bigl(Y-\mu_1(\mathbf X)\bigr)+\mu_1(\mathbf X)-Y\right\}
-\widetilde\theta_2. 
\end{eqnarray*}
Moreover, because $g(\mathbf X)$ depends on $\pi_S(\mathbf X)$, there is an additional correction term
arising from the pathwise derivative through $\pi_S(\mathbf X)$, yielding
\[
-\frac{S-\pi_S(\mathbf X)}{1-\pi_A(\mathbf X)}\{\mu_1(\mathbf X)-\mu(\mathbf X)\}.
\]
Combining these pieces gives the efficient influence function for $\widetilde\theta_2$:
\begin{equation}\label{eq:twosample-phi2}
\begin{aligned}
\psi_{\widetilde\theta_2}(O)
&=
g(\mathbf X)\left\{\frac{S}{\pi_S(\mathbf X)}\bigl(Y-\mu_1(\mathbf X)\bigr)+\mu_1(\mathbf X)-Y\right\}
\\
&\quad -\widetilde\theta_2
-\frac{S-\pi_S(\mathbf X)}{1-\pi_A(\mathbf X)}\{\mu_1(\mathbf X)-\mu(\mathbf X)\}.
\end{aligned}
\end{equation}

For $\tau^{\mathrm{UL}}=\widetilde\theta_2/\widetilde\theta_1$, the delta method gives
\begin{eqnarray*}
\psi_{\tau^{\mathrm{UL}}}(O)
&=&
\frac{1}{\widetilde\theta_1}\psi_{\widetilde\theta_2}(O)
-
\frac{\widetilde\theta_2}{\widetilde\theta_1^2}\psi_{\widetilde\theta_1}(O) \\ 
&=&
\frac{1}{\widetilde\theta_1}\psi_{\widetilde\theta_2}(O)
-\frac{\tau^{\mathrm{UL}}}{\widetilde\theta_1}\bigl\{(1-S)-\widetilde\theta_1\bigr\}.
\end{eqnarray*}
Now we substitute $\psi_{\widetilde\theta_2}(O)$ with \eqref{eq:twosample-phi2}. Note that using $\tau^{\mathrm{UL}}=\widetilde\theta_2/\widetilde\theta_1$, the terms involving $-\widetilde\theta_2/\widetilde\theta_1$ and
$\tau^{\mathrm{UL}}$ cancel. Then, the expression simplifies to
\begin{eqnarray*}
&& \psi_{\tau^{\mathrm{UL}}}(O)
= \\
&& \frac{1}{p_0}\left[
g(\mathbf X)\left\{\frac{S}{\pi_S(\mathbf X)}\bigl(Y-\mu_1(\mathbf X)\bigr)+\mu_1(\mathbf X)-Y\right\}\right. \\
&& \qquad\left. -\frac{S-\pi_S(\mathbf X)}{1-\pi_A(\mathbf X)}\{\mu_1(\mathbf X)-\mu(\mathbf X)\}
-\tau^{\mathrm{UL}}(1-S)
\right].    
\end{eqnarray*}

\end{proof}

\begin{proof}[Proof of Theorem~\ref{theorem:robust2}]

Given that $\widehat{\pi}_{A}(\mathbf{X})$ is consistent, suppose that $\widehat{\pi}_{S} (\mathbf{X}) \overset{n \rightarrow \infty}{\longrightarrow} \pi^{*}_{S}(\mathbf{X})$, $\widehat{\mu}_{1}(\mathbf{X}) \overset{n \rightarrow \infty}{\longrightarrow} \mu^{*}_{1}(\mathbf{X})$ and $\widehat{\mu}(\mathbf{X}) \overset{n \rightarrow \infty}{\longrightarrow} \mu^{*}(\mathbf{X})$. Then $\widehat{\tau}^{{\rm UL}}_{{\rm AIPW}}$ converges to 
\begin{eqnarray*}
\tau^{{\rm UL}*} &:=&  p^{-1}_{0}\mathbb{E}\left[ \frac{1-\pi^{*}_{S}(\mathbf{X})}{1-\pi_{A}(\mathbf{X})} \left\{ \frac{\pi_{S}(\mathbf{X})}{\pi^{*}_{S}(\mathbf{X})} \left( \mu_{1}(\mathbf{X}) - \mu^{*}_{1}(\mathbf{X}) \right) + \mu^{*}_{1}(\mathbf{X}) - \mu(\mathbf{X})  \right\} \right. \\ &&+ \left. \frac{\pi_{S}(\mathbf{X}) - \pi^{*}_{S}(\mathbf{X})}{1-\pi_{A}(\mathbf{X})} \left( \mu^{*}(\mathbf{X}) - \mu^{*}_{1}(\mathbf{X}) \right) \right].
\end{eqnarray*}
Suppose that $\pi^{*}_{S}(\mathbf{X}) = \pi_{S}(\mathbf{X})$, i.e., $\widehat{\pi}_{S}(\mathbf{X})$ is consistent. Then
\begin{eqnarray*}
\tau^{{\rm UL}*} &=& p^{-1}_{0} \mathbb{E}\left[  \frac{1-\pi_{S}(\mathbf{X})}{1-\pi_{A}(\mathbf{X})} \left\{ \frac{\pi_{S}(\mathbf{X})}{\pi_{S}(\mathbf{X})} \left( \mu_{1}(\mathbf{X}) - \mu^{*}_{1}(\mathbf{X}) \right) + \mu^{*}_{1}(\mathbf{X}) - \mu(\mathbf{X})  \right\} \right] \\ 
&=& p^{-1}_{0} \mathbb{E}\left[ \frac{1-\pi_{S}(\mathbf{X})}{1-\pi_{A}(\mathbf{X})} \left( \mu_{1}(\mathbf{X}) - \mu(\mathbf{X}) \right) \right] \\ 
&=& \tau^{{\rm UL}}. 
\end{eqnarray*}

Now suppose that $\mu^{*}_{1}(\mathbf{X}) = \mu_{1}(\mathbf{X})$ and $\mu^{*}(\mathbf{X}) = \mu(\mathbf{X})$. Then
\begin{align*}
\tau^{{\rm UL}*} &= p^{-1}_{0} \mathbb{E}\biggl[
\frac{1-\pi^{*}_{S}(\mathbf{X})}{1-\pi_{A}(\mathbf{X})}
\left(\mu_{1}(\mathbf{X}) - \mu(\mathbf{X})\right) \\
&\qquad + \frac{\pi_{S}(\mathbf{X}) - \pi^{*}_{S}(\mathbf{X})}{1-\pi_{A}(\mathbf{X})}
\left(\mu(\mathbf{X}) - \mu_{1}(\mathbf{X})\right)\biggr] \\
&= p^{-1}_{0}\mathbb{E} \left[ \frac{1-\pi_{S}(\mathbf{X})}{1-\pi_{A}(\mathbf{X})}
\left( \mu_{1}(\mathbf{X}) - \mu(\mathbf{X}) \right) \right] \\
&= \tau^{{\rm UL}}.
\end{align*}

\end{proof}

\begin{proof}[Proof of Theorem~\ref{theorem:asymptotic2}]
With a slight abuse of notation, let
$\eta(\mathbf X):=(\mu(\mathbf X),\mu_1(\mathbf X),\pi_A(\mathbf X),\pi_S(\mathbf X))$
denote the nuisance functions. For simplicity, we omit $(\mathbf X)$ from the
nuisance functions. Write $\eta_0$ for their true values,
$\widehat\eta:=(\widehat\mu,\widehat\mu_1,\widehat\pi_A,\widehat\pi_S)$ for
their estimators, and $\psi^{\rm UL}(O;\eta)$ for~\eqref{eq:if2} evaluated at
$\eta$, with $p_0$ and $\tau^{\rm UL}$ held fixed at their true values. Retain
$\mathbb P_n$ and $\mathbb P$ from the one-sample proof. Because
$\widehat\tau^{\rm UL}_{\rm AIPW}$ is normalized by
$\mathbb P_n(1-S)=n_0/n$, we have
\begin{equation}\label{eq:ul-ratio-identity}
\widehat\tau^{\rm UL}_{\rm AIPW}-\tau^{\rm UL}
=\frac{p_0}{\mathbb P_n(1-S)}
\mathbb P_n\psi^{\rm UL}(O;\widehat\eta).
\end{equation}

Assume i.i.d.\ sampling $O_1,\ldots,O_n\sim P$ and the following conditions,
along with the rate conditions in the theorem statement:
\begin{enumerate}
\item[(C1)] $\mathbb E\{\psi^{\rm UL}(O;\eta_0)^2\}<\infty$.
\item[(C2)] $\mathbb E(\mu^2)<\infty$ and
$\mathbb E(\mu_1^2)<\infty$.
\item[(C3)] $p_0>0$ and, for some $\epsilon>0$,
$1-\pi_A>\epsilon$ and $\pi_S>\epsilon$ almost surely. In addition, either
(i) the estimators are truncated so that $1-\widehat\pi_A>\epsilon$ and
$\widehat\pi_S>\epsilon$ almost surely, or (ii) these inequalities hold with
probability tending to one.
\item[(C4)] (Cross-fitting or empirical-process control)
\begin{equation*}
(\mathbb P_n-\mathbb P)
\{\psi^{\rm UL}(O;\widehat\eta)
-\psi^{\rm UL}(O;\eta_0)\}
=o_p(n^{-1/2}).
\end{equation*}
\end{enumerate}

Decompose
\begin{align*}
\mathbb P_n\psi^{\rm UL}(O;\widehat\eta)
&=\mathbb P_n\psi^{\rm UL}(O;\eta_0) \\
&\quad +(\mathbb P_n-\mathbb P)
\{\psi^{\rm UL}(O;\widehat\eta)-\psi^{\rm UL}(O;\eta_0)\} \\
&\quad +\mathbb P\{\psi^{\rm UL}(O;\widehat\eta)
-\psi^{\rm UL}(O;\eta_0)\}.
\end{align*}
By (C4),~\eqref{eq:ul-ratio-identity} and the preceding
decomposition give
\begin{equation}
\begin{aligned}
\sqrt n(\widehat\tau^{\rm UL}_{\rm AIPW}-\tau^{\rm UL})
={}&\frac{p_0}{\mathbb P_n(1-S)}
\biggl[
\sqrt n\,\mathbb P_n\psi^{\rm UL}(O;\eta_0)\\
&\quad
+\sqrt n\,\mathbb P\{\psi^{\rm UL}(O;\widehat\eta)
-\psi^{\rm UL}(O;\eta_0)\}
\biggr]+o_p(1).
\end{aligned}
\label{eq:twosample-rb-decomposition}
\end{equation}
As in the one-sample setting, we refer to
$\mathbb P\{\psi^{\rm UL}(O;\widehat\eta)
-\psi^{\rm UL}(O;\eta_0)\}$ as the ``regularization bias'' (RB).
Proceeding as in the derivation of~\eqref{eq:onesample-rb-identity}, 
\begin{equation}
\begin{aligned}
(\mathrm{RB})
={}&p_0^{-1}\mathbb E\biggl[
\frac{1-\widehat\pi_S}{1-\widehat\pi_A}
\left\{
\frac{\pi_S}{\widehat\pi_S}
(\mu_1-\widehat\mu_1)
+\widehat\mu_1-\mu
\right\} \\
&\quad +\frac{\pi_S-\widehat\pi_S}{1-\widehat\pi_A}
(\widehat\mu-\widehat\mu_1)
-\frac{1-\pi_S}{1-\pi_A}(\mu_1-\mu)
\biggr] \\
={}&p_0^{-1}\mathbb E\left[
\frac{(1-\pi_S)(\widehat\pi_A-\pi_A)}
{(1-\pi_A)(1-\widehat\pi_A)}
(\mu_1-\mu)
\right] \\
&\quad +p_0^{-1}\mathbb E\left[
\frac{\widehat\pi_S-\pi_S}{1-\widehat\pi_A}
\left\{
\frac{\widehat\mu_1-\mu_1}{\widehat\pi_S}
-(\widehat\mu-\mu)
\right\}
\right].
\end{aligned}
\label{eq:twosample-rb-identity}
\end{equation}
By (C2)--(C3), the Cauchy--Schwarz inequality, and
the boundedness of the inverse-propensity weights, there exist constants
$C_1,C_2,C_3>0$ such that
\begin{equation*}
|\mathrm{RB}|
\leq C_1\|\widehat\pi_A-\pi_A\|_2
+C_2\|\widehat\pi_S-\pi_S\|_2
\|\widehat\mu_1-\mu_1\|_2
+C_3\|\widehat\pi_S-\pi_S\|_2
\|\widehat\mu-\mu\|_2.
\end{equation*}
The rate conditions in Theorem~\ref{theorem:asymptotic2} therefore imply
$(\mathrm{RB})=o_p(n^{-1/2})$. Since
$\mathbb P_n(1-S)\to_p p_0$, substituting this result
into~\eqref{eq:twosample-rb-decomposition} yields
\begin{equation*}
\sqrt n\bigl(\widehat\tau^{\rm UL}_{\rm AIPW}-\tau^{\rm UL}\bigr)
=\frac{1}{\sqrt n}\sum_{i=1}^n\psi^{\rm UL}(O_i;\eta_0)+o_p(1).
\end{equation*}
By the central limit theorem and (C1),
\begin{equation*}
\frac{1}{\sqrt n}\sum_{i=1}^n\psi^{\rm UL}(O_i;\eta_0)
\overset{d}{\longrightarrow}N(0,V_{\rm UL}^{\rm eff}),
\qquad
V_{\rm UL}^{\rm eff}:=\mathbb E\{\psi^{\rm UL}(O;\eta_0)^2\}.
\end{equation*}
\end{proof}

\begin{proof}[Proof of Theorem~\ref{theorem:asymptotic-parametric2}]
Retain the notation and Conditions (C1)--(C5) from the proof of
Theorem~\ref{theorem:asymptotic-parametric}, and continue to suppress the argument
$\mathbf X$ from the nuisance functions. 
With a slight abuse of notation, we continue to use $\eta_0$ and $\widehat\eta$ to denote the true nuisance components and their estimators, respectively. Recall $h_\theta:=\{1-\pi_A(\theta)\}^{-1}$. In stead of (C6), now assume ($\mathrm{C6}^{\prime}$)
\begin{enumerate}
\item[($\mathrm{C6}^{\prime}$)] The function $h_\theta$ is twice continuously
differentiable in a neighborhood $\mathcal N$ of $\theta_0$,
$\mathbb E\|\nabla_\theta h_{\theta_0}\|^2<\infty$, and
\begin{equation*}
\mathbb E\left[
\{1-\pi_S\}|\mu_1-\mu|
\sup_{\theta\in\mathcal N}
\|\nabla_\theta^2h_\theta\|
\right]<\infty.
\end{equation*}
\end{enumerate}

The decomposition
in~\eqref{eq:twosample-rb-decomposition} continues to hold. By the parametric specification, (RB) in~\eqref{eq:twosample-rb-identity} becomes
\begin{equation}
\begin{aligned}
(\mathrm{RB})
&= p_0^{-1}\mathbb E\left[
(1-\pi_S)\{h_{\widehat\theta}-h_{\theta_0}\}(\mu_1-\mu)
\right] \\
&\quad+p_0^{-1}\mathbb E\left[
(\widehat\pi_S-\pi_S)h_{\widehat\theta}
\left\{
\frac{\widehat\mu_1-\mu_1}{\widehat\pi_S}
-(\widehat\mu-\mu)
\right\}
\right].
\end{aligned}
\label{eq:twosample-parametric-rb}
\end{equation}
By (C3), the Cauchy--Schwarz inequality, and the product-rate
condition in Theorem~\ref{theorem:asymptotic-parametric2}, the second term
in~\eqref{eq:twosample-parametric-rb} is $o_p(n^{-1/2})$. 

For the first term, a second-order Taylor expansion gives
\begin{equation*}
h_{\widehat\theta}-h_{\theta_0}
=\nabla_\theta h_{\theta_0}^\top(\widehat\theta-\theta_0)\\
+\frac12(\widehat\theta-\theta_0)^\top
\nabla_\theta^2h_{\widetilde\theta}
(\widehat\theta-\theta_0),
\end{equation*}
where $\widetilde\theta$ lies on the line segment joining $\theta_0$ and
$\widehat\theta$. Therefore,
\begin{align*}
&p_0^{-1}\mathbb E\left[
(1-\pi_S)\{h_{\widehat\theta}-h_{\theta_0}\}(\mu_1-\mu)
\right]\\
&\quad=p_0^{-1}\mathbb E\left[
(1-\pi_S)\nabla_\theta h_{\theta_0}(\mu_1-\mu)
\right]^\top(\widehat\theta-\theta_0)+R_{n}\\
&\quad=B_{\rm UL}^\top(\widehat\theta-\theta_0)+R_{n},
\end{align*}
where $R_{n}$ collects the quadratic Taylor remainder. The second equality follows from the definition of $B_{\rm UL}$. Moveover,
\begin{align*}
|R_{n}|
&\leq\frac{1}{2p_0}\|\widehat\theta-\theta_0\|^2
\mathbb E\left[
(1-\pi_S)|\mu_1-\mu|
\sup_{\theta\in\mathcal N}
\|\nabla_\theta^2h_\theta\|
\right]\\
&=O_p(n^{-1}).
\end{align*}
The final bound follows from the $\sqrt{n}$ asymptotic linearity of $\widehat{\theta}$ in~\eqref{eq:theta-al} and Condition ($\mathrm{C6}^{\prime}$). Consequently,
\begin{equation}\label{eq:twosample-parametric-rb-expansion}
(\mathrm{RB})
=B_{\rm UL}^\top(\widehat\theta-\theta_0)+o_p(n^{-1/2}).
\end{equation}

Substituting~\eqref{eq:twosample-parametric-rb-expansion}
into~\eqref{eq:twosample-rb-decomposition}, and then applying the $\sqrt{n}$ asymptotic linearity expansion of $\widehat{\theta}$ gives
\begin{equation*}
\sqrt n(\widehat\tau^{\rm UL}_{\rm AIPW}-\tau^{\rm UL})
=\frac{1}{\sqrt n}\sum_{i=1}^n
\{\psi^{\rm UL}(O_i)+B_{\rm UL}^\top\xi_\theta(O_i)\}+o_p(1).
\end{equation*}
Conditions (C1), (C2), (C5), and
($\mathrm{C6}^{\prime}$) ensure that the influence function, $\psi^{\rm UL}(O)+B_{\rm UL}^\top\xi_\theta(O)$, has finite
variance. The central limit theorem and Slutsky's theorem yield the asymptotic normality stated in the theorem, with  asymptotic variance of $V_{\rm UL}^{\rm par}$. 
\end{proof}

\subsection{Proofs for Section \ref{sec:ATEbound}} 
\label{ssec:proof3}
\begin{proof}[Proof of Lemma~\ref{lemma:no-a6-bounds}]
For simplicity, we assume that the conditional distribution of $Y$ given $S=0$ and $\mathbf{X}$ is continuous and that the corresponding expectations are finite. Extension to the discrete case is straightforward. We fix $\mathbf{X} = \mathbf{x}$ throughout the proof and suppress this conditioning in the notation. For example, we write
\[
r=\Pr(A=0\mid S=0)=\frac{1-\pi_A}{1-\pi_S}.
\]
If $r=1$, all $S=0$ individuals are $A=0$ and $\int_0^{1}F_0^{-1}(u)du=\mathbb{E}(Y|S=0)=\mathbb{E}(Y|A=0)$, so \eqref{eq:no-a6-control} is satisfied.
We consider $0<r<1$ below.

Let $c=F_0^{-1}(1-r)$. By the continuity of the conditional distribution of $Y$ given $S=0$ and $\mathbf{X}$, $\Pr(Y>c\mid S=0)=r$.
Then,
\begin{equation}\label{eq:r1}
\begin{aligned}
&\mathbb{E}\{I(A=0)-I(Y>c)\mid S=0\}\\
&\quad=\Pr(A=0\mid S=0)-\Pr(Y>c\mid S=0) = 0.
\end{aligned}
\end{equation}
In addition, from the PU treatment assumption, $\mathbb{E}(Y\mid A=0,S=0)=\mathbb{E}(Y\mid A=0)$. Therefore,
%
\begin{align}
\mathbb{E}\{Y I(A=0)\mid S=0\}
&=\Pr(A=0\mid S=0)\mathbb{E}(Y\mid A=0,S=0) \nonumber \\
&=r\mathbb{E}(Y\mid A=0). \label{eq:r2}
\end{align}
Now, write $Y=(Y-c)+c$. Combining \eqref{eq:r1} with \eqref{eq:r2} yields
\begin{align*}
& r\mathbb{E}(Y\mid A=0)-\mathbb{E}\{YI(Y>c)\mid S=0\}\\
&\quad=\mathbb{E}\left[Y \{I(A=0)-I(Y>c)\}\mid S=0\right]\\
&\quad=\mathbb{E}\left[(Y-c) \{I(A=0)-I(Y>c)\}\mid S=0\right] 
\\
&\qquad+ c\,\mathbb{E}\{I(A=0)-I(Y>c)\mid S=0\}\\
&\quad=\mathbb{E}\{(Y-c)(I(A=0)-I(Y>c))\mid S=0\}.
\end{align*}
Note that the integrand in the final expectation is nonpositive, since
\[
(Y-c)(I(A=0)-I(Y>c))
=
\begin{cases}
-(Y-c)I(A=1)\le0, & Y>c,\\[1mm]
(Y-c)I(A=0)\le0, & Y<c,\\[1mm]
0, & Y=c.
\end{cases}
\]
Therefore, 
\[
r\mathbb{E}(Y\mid A=0)
\le \mathbb{E}\{YI(Y>c)\mid S=0\}.
\]
Dividing by $r=\Pr(Y>c\mid S=0)$, we obtain
\[
\mathbb{E}(Y\mid A=0)
\le \frac{\mathbb{E}\{YI(Y>c)\mid S=0\}}{\Pr(Y>c\mid S=0)}
= \mathbb{E}(Y\mid S=0,Y>c).
\]

Now, we derive $\mathbb{E}\{YI(Y>c)\mid S=0\} = \int_{1-r}^1F_0^{-1}(u)\,du$ by the following quantile transformation.
By the construction of $c$, we have $F_0(c)=1-r$. In addition,
since $F_0$ is continuous, a random variable
$U:=F_0(Y)$ follows  $\operatorname{Unif}(0,1)$ distribution given $S=0$, and
$Y=F_0^{-1}(U)$ almost surely given $S=0$.
Then, under $\Pr(\,\cdot\mid S=0)$,
\[
I(Y>c)
= I(U > F_0(c) ) = I(U > 1-r)
\qquad\text{almost surely}.
\]
Therefore, 
\begin{align*}
\mathbb{E}\{YI(Y>c)\mid S=0\}
&=
\mathbb{E}\{F_0^{-1}(U) I(U > 1-r) \mid S=0\}\\
&=
\int_0^1 F_0^{-1}(u) I(u > 1-r)
 \,du =\int_{1-r}^1F_0^{-1}(u)\,du,
\end{align*}
which establishes the desired the upper bound in \eqref{eq:no-a6-control}:
\[
\mathbb{E}(Y\mid A=0)\ \le\
\frac{1}{r}\int_{1-r}^1 F_0^{-1}(u)\,du.
\]

For the lower bound, applying the same argument to $-Y$ gives
\[
\frac1r\int_0^rF_0^{-1}(u)\,du
=\mathbb{E}\{Y\mid S=0,Y<F_0^{-1}(r)\}
\le\mathbb{E}(Y\mid A=0).
\]

As a last step, we show the sharpness by constructing a probability model that attain each bound.
Given the observed distribution of $(S,Y)$,
let $\Pr^*$ be a distribution obtained by assigning treatment according to
\[
A=0\quad\Longleftrightarrow\quad
S=0\ \text{and}\ Y>F_0^{-1}(1-r).
\]
This construction preserves the observed distribution and the PU treatment property, and satisfies
$
\Pr^*(A=0)=(1-\pi_S)r=1-\pi_A.
$
Then, since
$I(A=0)=I(S=0)I(Y>c)$ holds $\Pr^*$-almost surely,
\begin{align*}
\mathbb E^*(Y\mid A=0)
&=
\frac{\mathbb E^*\!\left[YI(A=0)\right]}
{\Pr^*(A=0)}
\\
&=
\frac{\mathbb E^*\!\left[YI(S=0)I(Y>c)\right]}
{(1-\pi_S)r}
\\
&=
\frac{\mathbb E\!\left[YI(S=0)I(Y>c)\right]}
{(1-\pi_S)r}
\\
&=
\frac{(1-\pi_S)\,
\mathbb E\!\left[YI(Y>c)\mid S=0\right]}
{(1-\pi_S)r}.
\end{align*}
Therefore, the upper bound is attained. Similarly,
the lower bound is attained by assigning $A=0$ if and only if
$S=0$ and $Y<F_0^{-1}(r)$.
\end{proof}

\section{Comparison to existing estimator for ATE} \label{sec:kato}

\subsection{Estimator}
\label{ssec:kato-estimator}

Using our own notation and some refinement, the ATE estimator proposed by~\cite{kato2025puate} for the one-sample setting can be written as 
\begin{eqnarray} \label{eq:kato}
\widehat{\tau}^{K}  
&=& \frac{1}{n}\sum_{i=1}^{n}
\Bigg[
\frac{S_i\{Y_i - \widehat{\mu}_1(\mathbf{X}_i)\}}{\widehat{\pi}_S(\mathbf{X}_i)\,\widehat{\Pr}(A=0\mid S=0, \mathbf{X}_i)} \Bigg. \\
&& \Bigg. - \frac{(1-S_i)\{Y_i - \widehat{\mu}_0(\mathbf{X}_i)\}}
     {\widehat{\Pr}(A=0\mid S=0, \mathbf{X}_i)\,[1-\widehat{\pi}_S(\mathbf{X}_i)]}
+
\frac{\widehat{\mu}_1(\mathbf{X}_i) - \widehat{\mu}_0(\mathbf{X}_i)}
     {\widehat{\Pr}(A=0\mid S=0, \mathbf{X}_i)}
\Bigg], \nonumber
\end{eqnarray}
where $\mu_{0}(\mathbf{X}_{i}) = \mathbb{E}(Y \mid  S = 0, \mathbf{X}_{i})$. 
Here, $\mu_{0}(\mathbf{X})$ is an additional nuisance function required for $\widehat{\tau}^{K}$
but not in our proposed estimator in~\eqref{eq:ATE_AIPW}. 
This is mainly because in~\cite{kato2025puate}, under the assumption that $Y^{1}, Y^{0} \bigCI S \mid \mathbf{X}$ in addition to the treatment ignorability, the following representations are used for identification. 
\begin{eqnarray*}
&&  \mathbb{E}(Y \mid S = 0, \mathbf{X}) \\ 
&=& \mathbb{E}(Y \mid S=0, A =1, \mathbf{X}) \Pr(A =1 \mid  S = 0, \mathbf{X}) \\
&& \qquad + \mathbb{E}(Y \mid S = 0, A = 0, \mathbf{X}) \Pr(A = 0 \mid S = 0, \mathbf{X}) \\
&=& \mathbb{E}(Y^{1} \mid S=1, A = 1, \mathbf{X}) \Pr(A =1 \mid  S = 0, \mathbf{X}) \\
&& \qquad + \mathbb{E}(Y^{0} \mid \mathbf{X}) \Pr(A = 0 \mid S = 0, \mathbf{X}).  
\end{eqnarray*}
The above representation leads to the following conditional expectation of $Y^{0}$, which relies on decomposition of $\mathbb{E}(Y \mid S = 0, \mathbf{X})$.
\begin{equation*}
\mathbb{E}(Y^{0} \mid \mathbf{X})
=\frac{\mathbb{E}(Y \mid S=0, \mathbf{X})
-\mu_{1}(\mathbf{X})\Pr(A=1\mid S=0, \mathbf{X})}
{\Pr(A=0\mid S=0, \mathbf{X})}.
\end{equation*}
On the other hand, the identification of $\tau$ in Lemma~\ref{lemma:lemma1} leverages both $\mathbb{E}(Y \mid \mathbf{X})$ and $\mathbb{E}(Y \mid S = 1, \mathbf{X})$ to identify $\mathbb{E}(Y^{0} \mid \mathbf{X})$ and therefore does not require the additional nuisance function $\mathbb{E}(Y \mid S = 0, \mathbf{X})$.

\subsection{Comparison}
\label{ssec:kato-comparison}

There are several potential disadvantages of the estimator $\widehat{\tau}^{K}$ relative to our proposed estimator $\widehat{\tau}_{{\rm AIPW}}$. 
First, $\widehat{\tau}^{K}$ relies on the estimation of the nuisance function $\Pr(A = 0 \mid S = 0, \mathbf{X})$, whereas $\widehat{\tau}_{{\rm AIPW}}$ relies on the estimation of $\pi_{A}(\mathbf{X}) = \Pr(A = 1 \mid \mathbf{X})$. Neither is identifiable from the observed data alone.  
Unlike $\pi_{A}(\mathbf{X})$, the quantity $\Pr(A = 0 \mid S = 0, \mathbf{X})$ depends not only on  $\pi_{A}(\mathbf{X})$, but also on the nuisance function $\pi_{S}(\mathbf{X})$ learned from the observed data, through 
\begin{eqnarray} \label{eq:connect}
\Pr(A = 0 \mid S = 0, \mathbf{X}) &=& \frac{1-\pi_{A}(\mathbf{X})}{1 - \pi_{S}(\mathbf{X})}.
\end{eqnarray}

This lack of separability between the nuisance function involving $A$, i.e., $\pi_{A}(\mathbf{X})$, and the observed-data-identifiable function, i.e., $\pi_{S}(\mathbf{X})$, affects robustness. This is because misspecification of $\pi_{S}(\mathbf{X})$ can propagate to the estimate of $\Pr(A = 0 \mid S = 0, \mathbf{X})$ in $\widehat{\tau}^{K}$. In contrast, in $\widehat{\tau}_{{\rm AIPW}}$, the estimation of $\pi_{S}(\mathbf{X})$ and the outcome regression $\mu_{1}(\mathbf{X})$ neither affects nor is affected by the estimation of $\pi_{A}(\mathbf{X})$.
Consequently, the double robustness property between $\pi_{S}(\mathbf{X})$ and the outcome regressions $\mu_{1}(\mathbf{X})$ and $\mu_{0}(\mathbf{X})$, as claimed in \cite{kato2025puate}, may fail to hold: misspecification of $\pi_{S}(\mathbf{X})$ likely induces misspecification of $\Pr(A = 0 \mid S = 0, \mathbf{X})$. \cite{kato2025puate} avoids this issue by proposing to estimate $\Pr(A = 0 \mid S = 0, \mathbf{X})$ from a separate dataset from that used to estimate the other nuisance functions.
By contrast, misspecification of $\pi_{S}(\mathbf{X})$ or the outcome regression $\mu_{1}(\mathbf{X})$ does not necessarily affect the specification of $\pi_{A}(\mathbf{X})$ in $\widehat{\tau}_{{\rm AIPW}}$. Therefore, provided that $\widehat{\pi}_{A}(\mathbf{X})$ is consistent, at most one of $\widehat{\pi}_{S}(\mathbf{X})$ and $\widehat{\mu}_{1}(\mathbf{X})$ may be misspecified (see Theorem~\ref{theorem:robust}).

Second, the estimator $\widehat{\tau}^{K}$ requires an additional nuisance function, $\mu_{0}(\mathbf{X}) := \mathbb{E}(Y \mid S = 0, \mathbf{X})$. One might view specification of the conditional expectation for the unlabeled population ($S = 0$) as a modest extension once that for the labeled population ($S = 1$), namely $\mathbb{E}(Y \mid S = 1, \mathbf{X})$, has been specified. However, outcome behavior may differ substantially between the two populations, even after conditioning on $\mathbf{X}$, particularly in the two-sample setting where they are drawn from different data sources.

\subsection{Simulation}
\label{ssec:kato-simulation}

We illustrate the improved robustness of our proposed estimator, $\widehat{\tau}_{{\rm AIPW}}$, relative to $\widehat{\tau}^{K}$ by separating the treatment propensity from the other nuisance functions identifiable from the observed data. 

We generate $n=1,\!000$ units under a one-sample setting, with the same baseline distribution of $\mathbf{X}_{i} \in \mathbb{R}^{2}$ as in Section~\ref{sec:simulation}. Treatment $A_{i}$ is generated from a Bernoulli distribution with $\Pr(A=1 \mid \mathbf{X}_i) = \text{logit}^{-1} (\beta_{0} + 0.5X_{i1} - 0.5 X_{i2})$, where $\beta_{0}= -1$. The labeling variable satisfies $S_{i} = 0$ when $A_{i} = 0$; when $A_{i}= 1$, $S_{i}$ is generated from a Bernoulli distribution with $\Pr(S =1 \mid A = 1, \mathbf{X}_{i}) =\text{logit}^{-1} (\gamma_{0} + 0.5X_{i1} - 0.5 X_{i2})$, where $\gamma_{0} = -2$. The potential outcomes are generated as in Section~\ref{sec:simulation}.
While assuming that $\widehat{\pi}_{A}(\mathbf{X})$, $\widehat{\mu}_{1}(\mathbf{X})$, and $\widehat{\mu}_{0}(\mathbf{X})$ are consistent, we allow misspecification in $\widehat{\pi}_{S}(\mathbf{X}) = \pi_{A}(\mathbf{X}) \cdot \text{logit}^{-1}(\gamma_{0} + 0.5 X_{i1} - 0.5X_{i2} + \delta_{i}) + \epsilon_{i}$, where $\epsilon_{i} \overset{i.i.d.}{\sim} N(0,1/n)$ and $\delta_{i} \overset{i.i.d.}{\sim} \text{Uniform}(-k, k)$ with $k = \{0,1,2,3,4\}$. When $k=0$, $\widehat{\pi}_{S}(\mathbf{X})$ is consistent; when $k \neq 0$, the deviation between the true $\pi_{S}(\mathbf{X})$ and the estimate $\widehat{\pi}_{S}(\mathbf{X})$ increases.
For $\widehat{\tau}^{K}$, we estimate $\Pr(A = 0 \mid S = 0, \mathbf{X})$ using the correctly specified $\widehat{\pi}_{A}(\mathbf{X})$ and the potentially misspecified $\widehat{\pi}_{S}(\mathbf{X})$, based on the relationship in~\eqref{eq:connect}.

\begin{figure}[!ht]
    \centering
    \includegraphics[width=0.6\textwidth]{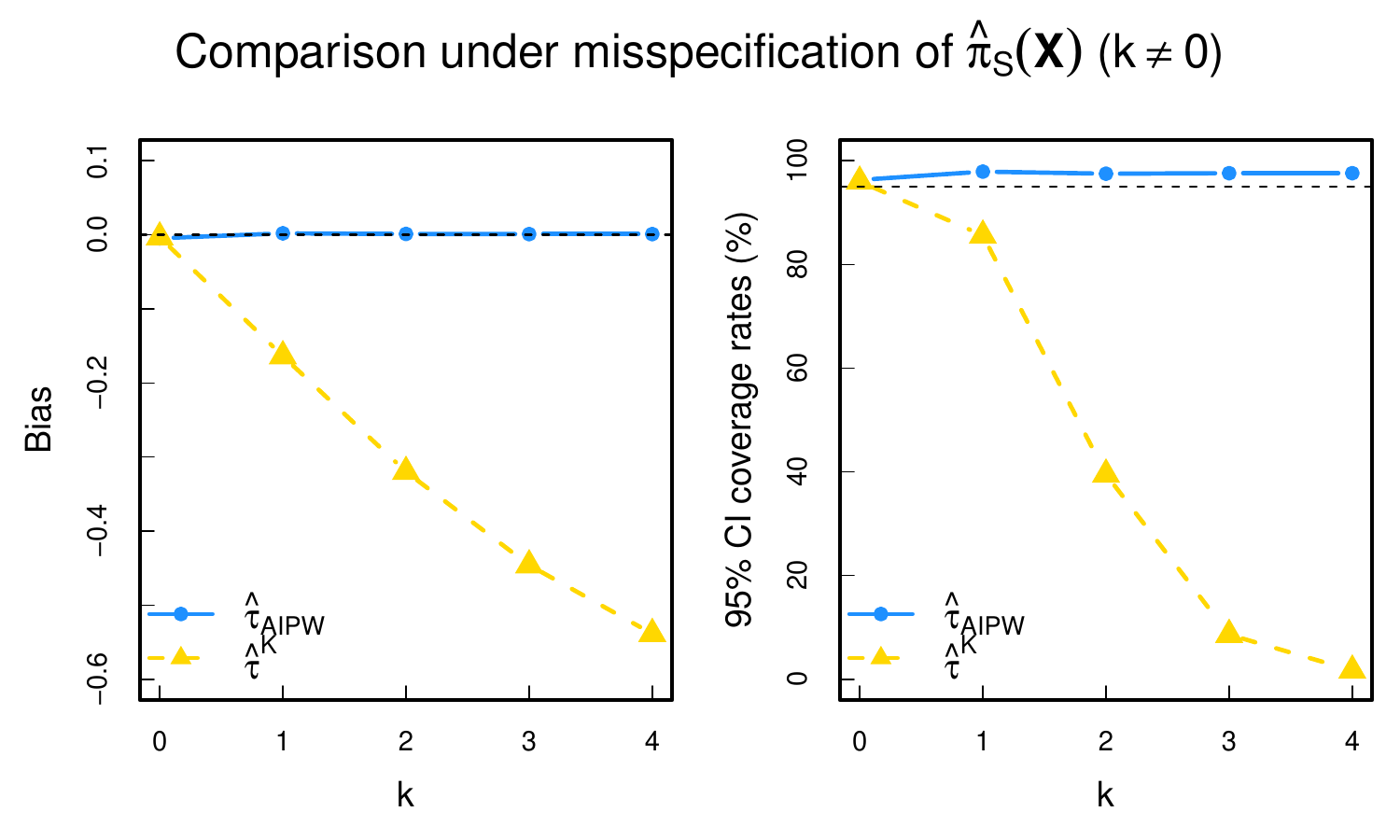}  \vspace{-0.5cm}
    \caption{\label{fig:kato1} Bias and 95\% confidence interval (CI) coverage rates of $\widehat{\tau}_{{\rm AIPW}}$ and $\widehat{\tau}^{K}$ under misspecification of $\widehat{\pi}_{S}(\mathbf{X})$ ($k \neq 0$), with increasing deviation from the true $\pi_{S}(\mathbf{X})$ as $k$ increases.}    
\end{figure}

Figure~\ref{fig:kato1} illustrates the performance of the two estimators as the deviation of the estimated $\widehat{\pi}_{S}(\mathbf{X})$ from the true $\pi_{S}(\mathbf{X})$ increases with $k$. When $k = 0$, that is, under correctly specified $\widehat{\pi}_{S}(\mathbf{X})$, both estimators exhibit minimal bias and achieve nominal coverage rates. By contrast, under misspecified $\widehat{\pi}_{S}(\mathbf{X})$ (i.e., $k \neq 0$), $\widehat{\tau}^{K}$ shows systematic bias and undercoverage, with this underperformance becoming more pronounced as $k$ increases. 
In contrast, as supported by Theorem~\ref{theorem:robust}, our proposed estimator $\widehat{\tau}_{{\rm AIPW}}$ remains consistent even when $\widehat{\pi}_{S}(\mathbf{X})$ is misspecified. These results demonstrate the increased robustness of our proposed estimator, which arises from the separation between nuisance functions identifiable from the observed data and the PU-learned treatment propensity.

\section{Additional simulations}

\subsection{Two-sample setting}

We evaluate the finite-sample performance of $\widehat{\tau}_{\rm AIPW}^{\rm UL}$ under a two-sample setting. As in Section~\ref{sec:simulation}, we first demonstrate its double robustness property with $\widehat{\pi}_A(\mathbf{X})$ constructed to satisfy Condition~$(\mathrm{R1}^{\prime})$. We then examine how different PU learning strategies for estimating $\pi_A(\mathbf{X})$ under a PU-structured treatment affect the performance of $\widehat{\tau}_{\rm AIPW}^{\rm UL}$.

We separately generate an unlabeled sample with $S_{i} = 0$ of size $n_{0}$ and a labeled sample with $S_{i} = 1$ of size $n_{1}$.
Without loss of generality, we index units such that $S_{i} = 0$ for $i=1,2, \ldots, n_{0}$ and $S_{i} = 1$ for $i = n_{0}+1, \ldots, n_{0} + n_{1}$ with total sample size $n = n_{0} + n_{1}$. 
We fix $n_{0} = 1,\!000$ and vary $n_{1} \in \{100, 500\}$. The treatment is generated as follows: If $S_{i} = 1$, then $A_{i} = 1$; if $S_{i} = 0$, then $A_{i}$ is generated from a Bernoulli distribution with $\Pr(A = 1 \mid S = 0) = 0.3$. The covariate $\mathbf{X}_{i}$ is generated by $\mathbf{X}_{i}\mid S_{i} = 1 \overset{i.i.d.}{\sim} \mathcal{N}(\boldsymbol{m}_{1}, {\bf \Sigma})$ with $\boldsymbol{m}_{1} = (m,
  -m)^{\top}$ and ${\bf \Sigma} = [ 1,  0.2; 0.2 , 1]$, where $m \in \{0, 0.2, 0.4, 0.6, 0.8\}$.  For the unlabeled population, the covariate is generated conditional on the treatment status: $\mathbf{X}_{i} \mid A_{i} = 1, S_{i} = 0 \overset{i.i.d.}{\sim} \mathcal{N}( (0,0)^{\top}, {\bf \Sigma})$ and $\mathbf{X}_{i} \mid A_{i} = 0, S_{i} = 0 \overset{i.i.d.}{\sim} \mathcal{N}(  (0.5, -0.5)^{\top} , {\bf \Sigma})$.  When $m=0$, the covariate distributions of the labeled treated and unlabeled treated populations are the same, corresponding to the SCAR mechanism. When $m \neq 0$, the distributions differ, corresponding to the SAR mechanism.  The potential outcomes are generated as in Section 
\ref{sec:simulation}.

\subsection{Two-sample setting results}

\begin{figure}[!ht]
    \centering
     \begin{subfigure}[t]{0.48\textwidth}
        \centering
     \includegraphics[width=\textwidth]{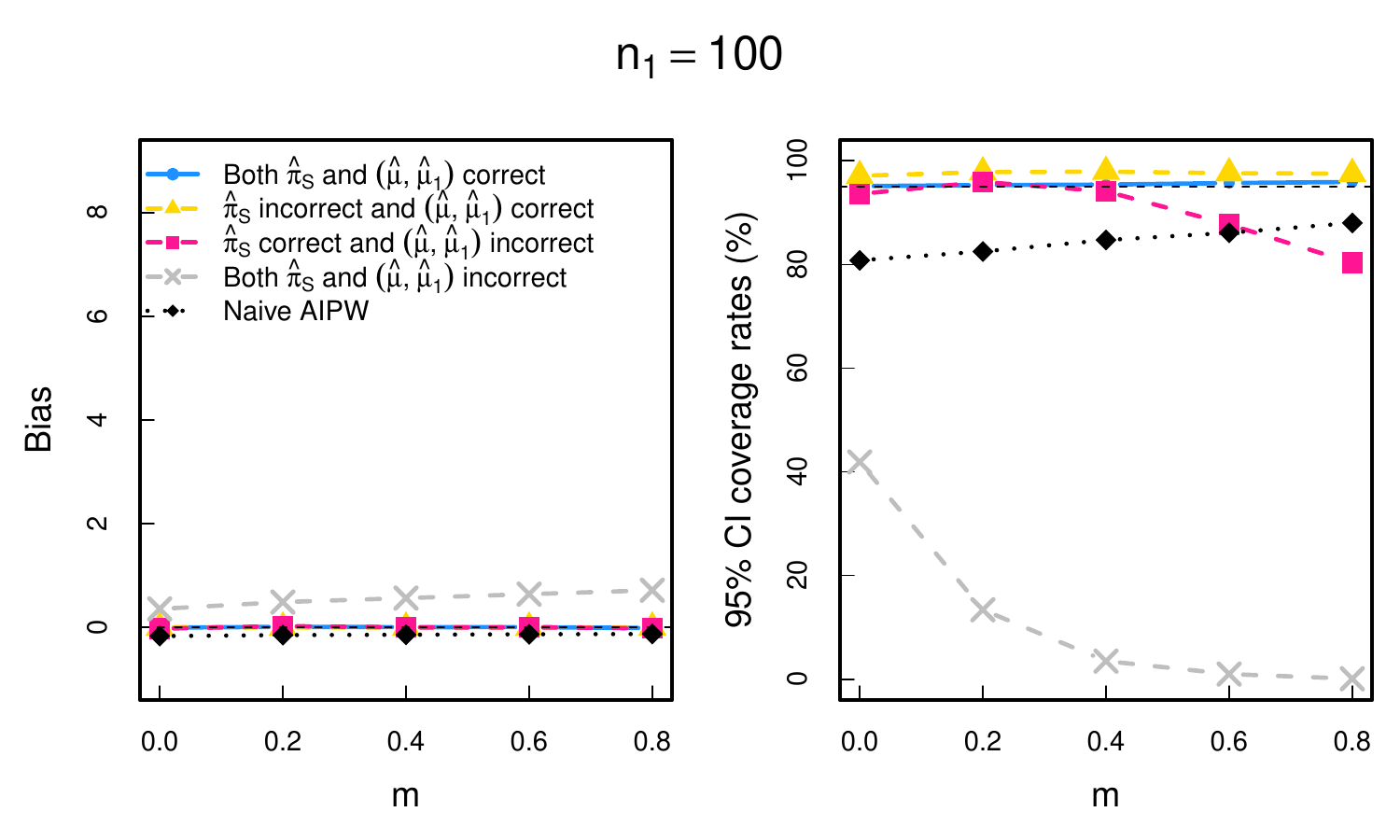}  
        \vspace{-0.5cm}
        \caption{\label{fig:twosample_A}}
     \end{subfigure}
        \begin{subfigure}[t]{0.48\textwidth}
        \centering
    \includegraphics[width=\textwidth]{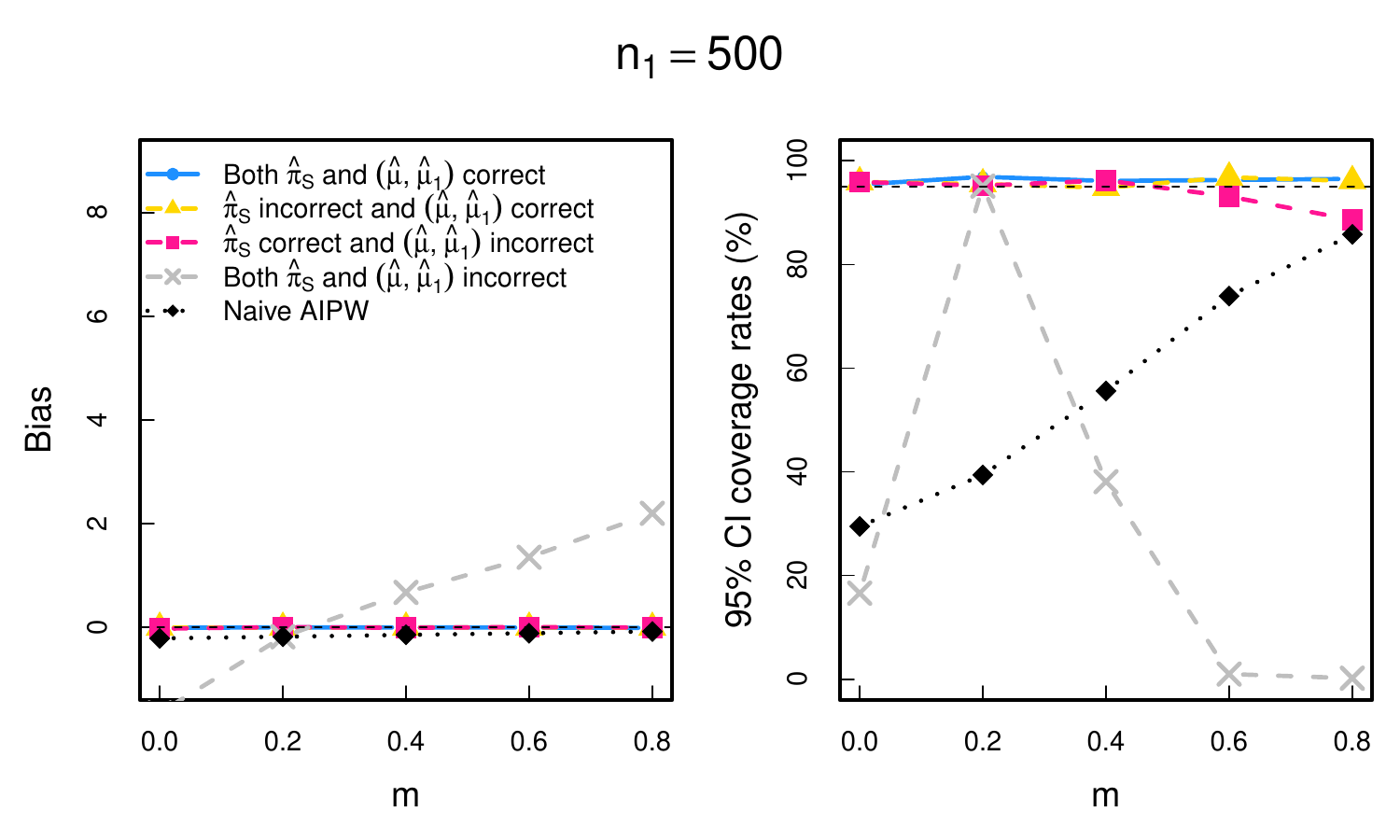}
         \vspace{-0.5cm}
      \caption{\label{fig:twosample_B}}   
    \end{subfigure}
    \caption{\label{fig:twosample} Bias and 95\% confidence interval (CI) coverage rates of the estimator $\widehat{\tau}^{{\rm UL}}_{{\rm AIPW}}$ with $\widehat{\pi}_A(\mathbf X)$ constructed to satisfy Condition~$(\mathrm{R1}^{\prime})$. Results are shown under different specifications of $\widehat{\pi}_S(\mathbf{X})$ and $(\widehat{\mu}(\mathbf{X}), \widehat{\mu}_1(\mathbf{X}))$ as $m$ increases for (a) $n_1 = 100$ and (b) $n_1 = 500$. Estimators: \legenditem{dodgerblue}{solid}{$\bullet$}~with both $\widehat{\pi}_S(\mathbf{X})$ and $(\widehat{\mu}(\mathbf{X}), \widehat{\mu}_1(\mathbf{X}))$ correct; \legenditem{gold}{dashed}{$\blacktriangle$}~with $\widehat{\pi}_S(\mathbf{X})$ incorrect and $(\widehat{\mu}(\mathbf{X}), \widehat{\mu}_1(\mathbf{X}))$ correct; \legenditem{deeppink}{dashed}{$\blacksquare$}~with $\widehat{\pi}_S(\mathbf{X})$ correct and $(\widehat{\mu}(\mathbf{X}), \widehat{\mu}_1(\mathbf{X}))$ incorrect; \legenditem{gray}{dashed}{$\times$}~with both $\widehat{\pi}_S(\mathbf{X})$ and $(\widehat{\mu}(\mathbf{X}), \widehat{\mu}_1(\mathbf{X}))$ incorrect; \legenditem{black}{dotted}{$\blacklozenge$}~na\"{\i}ve AIPW estimator treating $S$ as the treatment. The dashed horizontal lines indicate zero bias (left panels) and 95\% nominal coverage (right panels).}    
\end{figure}

Figure~\ref{fig:twosample} illustrates the robustness of the proposed estimator under misspecification of $\widehat{\pi}_{S}(\mathbf{X})$ and/or $\{ \widehat{\mu}(\mathbf{X}), \widehat{\mu}_{1}(\mathbf{X}) \}$ with $\widehat{\pi}_A(\mathbf X)$ constructed to satisfy Condition~$(\mathrm{R1}^{\prime})$, across different degrees of distributional differences between the labeled and unlabeled populations ($m$). The results are shown for $n_{1} = 100$ (Figure~\ref{fig:twosample_A}) and $n_{1} = 500$ (Figure~\ref{fig:twosample_B}). In the three cases in which at most one of $\widehat{\pi}_{S}(\mathbf{X})$ and $\{ \widehat{\mu}(\mathbf{X}), \widehat{\mu}_{1}(\mathbf{X}) \}$ is misspecified, the estimator exhibits minimal bias and achieves nominal coverage across values of $m$ and $n_{1}$. As in Section~\ref{sec:simulation}, when only $\{\widehat{\mu}(\mathbf{X}), \widehat{\mu}_1(\mathbf{X})\}$ are misspecified, coverage declines for larger $m$ due to near-zero values of $\widehat{\pi}_S(\mathbf{X})$. When both sets of nuisance functions are misspecified, bias increases with $m$ even when a consistent estimator of $\pi_{A}(\mathbf{X})$ is used. These findings support the theoretical results presented in Section~\ref{ssec:twosample_theory}.

\begin{figure}[!ht]
    \centering
      \begin{subfigure}[t]{0.48\textwidth}
        \centering
     \includegraphics[width=\textwidth]{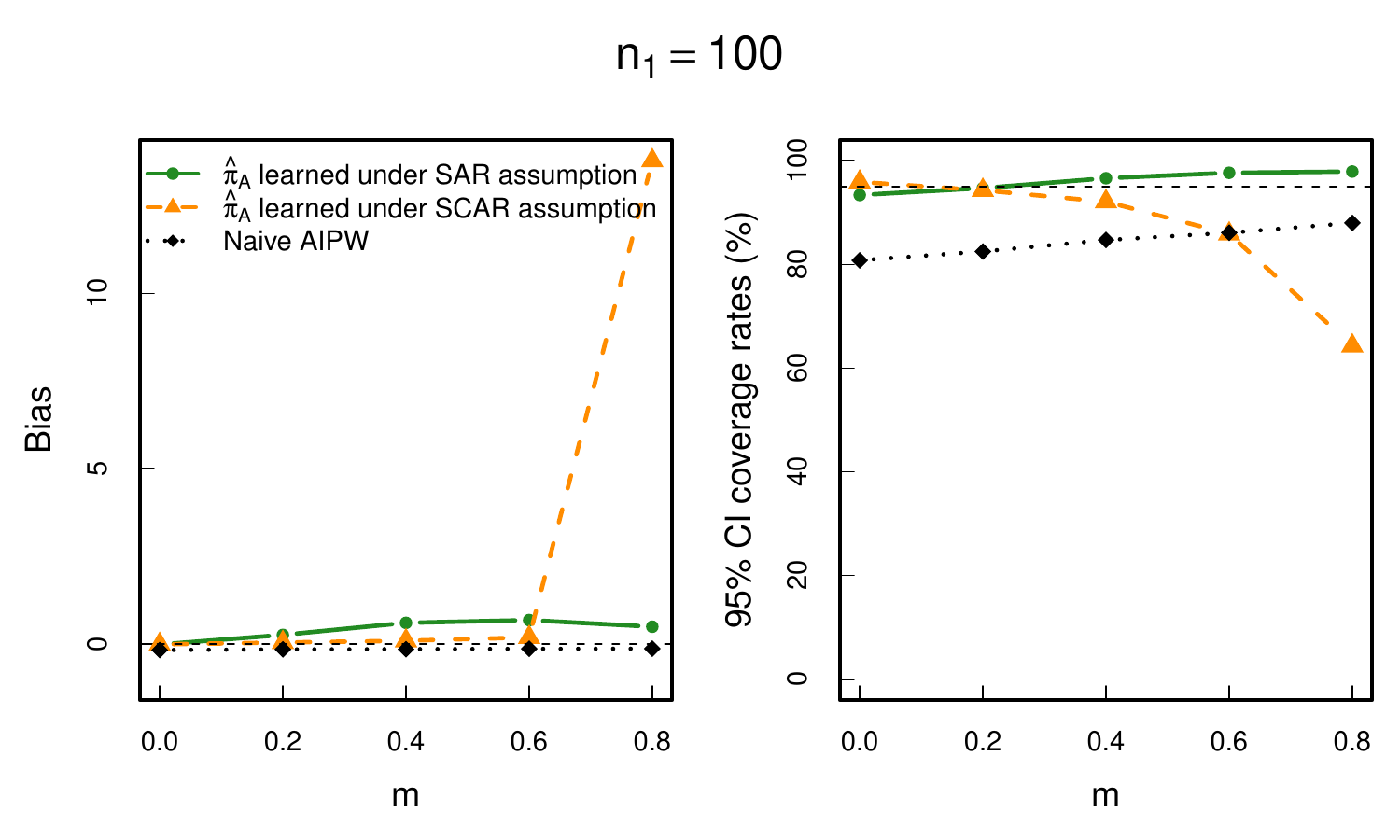}
     \vspace{-0.5cm}
      \caption{\label{fig:twosample_piAunknown_A}}
     \end{subfigure}
      \begin{subfigure}[t]{0.48\textwidth}
        \centering 
    \includegraphics[width=\textwidth]{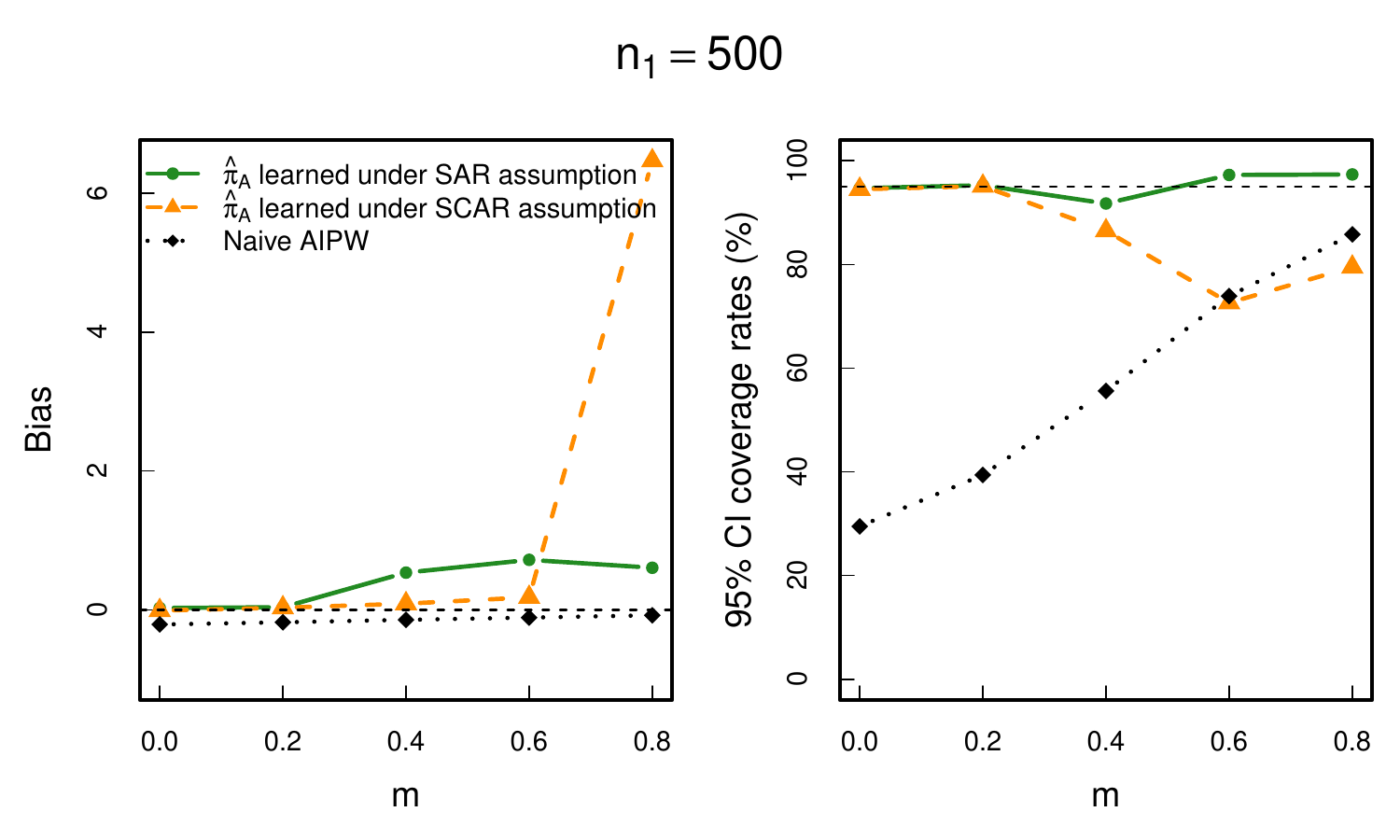}  
     \vspace{-0.5cm}
     \caption{\label{fig:twosample_piAunknown_B}}
     \end{subfigure}
    \caption{\label{fig:twosample_piAunknown} Bias and 95\% confidence interval (CI) coverage rates of the estimator $\widehat{\tau}^{{\rm UL}}_{{\rm AIPW}}$ under estimated $\widehat{\pi}_A(\mathbf{X})$ through PU learning approaches. Results are shown under different estimation approaches as $m$ increases for (a) $n_1 = 100$ and (b) $n_1 = 500$. Estimators: \legenditem{forestgreen}{solid}{$\bullet$}~$\widehat{\pi}_A(\mathbf{X})$ learned under a SAR-based approach; \legenditem{darkorange}{dashed}{$\blacktriangle$}~$\widehat{\pi}_A(\mathbf{X})$ learned under a SCAR-based approach; \legenditem{black}{dotted}{$\blacklozenge$}~na\"{\i}ve AIPW estimator treating $S$ as the treatment. The observed-data-identifiable nuisance functions ($\widehat{\pi}_S(\mathbf{X})$, $\widehat{\mu}(\mathbf{X})$, $\widehat{\mu}_1(\mathbf{X})$) are correctly specified. The dashed horizontal lines indicate zero bias (left panels) and 95\% nominal coverage (right panels).}    
\end{figure}

To illustrate Theorem~\ref{theorem:asymptotic-parametric2}, we next examine the performance of $\widehat{\tau}^{{\rm UL}}_{{\rm AIPW}}$ when $\pi_{A}(\mathbf{X})$ is estimated through PU learning approaches under a PU-structured $A$. We use the same two PU learning strategies as in Section~\ref{sec:simulation}, while the observed-data-identifiable nuisance functions, $\widehat{\pi}_S(\mathbf{X})$, $\widehat{\mu}(\mathbf{X})$, and $\widehat{\mu}_1(\mathbf{X})$, are correctly specified. 
Figure~\ref{fig:twosample_piAunknown} displays the results.
The estimator with SAR-EM-based $\widehat{\pi}_{A}(\mathbf{X})$ shows small bias when the labeled and unlabeled covariate distributions are similar ($m \le 0.2$), and its bias grows as $m$ increases (up to about 0.7). Coverage based on the variance estimator of Theorem~\ref{theorem:asymptotic-parametric2} remains between 91.8\% and 97.9\% across all settings. 
The estimator with SCAR-based $\widehat{\pi}_{A}(\mathbf{X})$ performs well when $m = 0$, where the labeled and unlabeled covariate distributions coincide and the SCAR assumption holds. However, as $m$ increases and the SCAR assumption is violated, the bias increases rapidly. These findings are consistent with those in Section~\ref{sec:simulation}.

\section{Additional details of the data application}

Table~\ref{tab:summary} presents the baseline characteristics of the study sample
by self-reported smoking status.

\begin{table}[!ht]
\centering
\caption{\label{tab:summary} Baseline characteristics of the study sample ($n=4,\!726$), stratified by self-reported smoking during pregnancy (labeling indicator $S$)}
\begin{tabular}{lccc}
\toprule
& \multicolumn{2}{c}{Self-reported smoked during pregnancy} &  \\
\cmidrule(lr){2-3}
Characteristic 
& No ($n=3,\!808$) 
& Yes ($n=918$) 
& $p$-value 
 \\
\midrule
Low birth weight (\%) 
& 302 (7.9) 
& 179 (19.5) 
& $<$0.001 
 \\

Mother's age (mean (SD)) 
& 25.22 (5.99) 
& 25.32 (6.21) 
& 0.677 
 \\

Baby's gender: girl (\%) 
& 1,781 (46.8) 
& 474 (51.6) 
& 0.008 
 \\

Drank during pregnancy (\%) 
& 266 (7.0) 
& 237 (25.8) 
& $<$0.001 
 \\

Mother's race (\%) 
& & & $<$0.001  \\

\quad White 
& 704 (18.5) 
& 296 (32.2) 
&  \\

\quad Black 
& 1,762 (46.3) 
& 482 (52.5) 
&  \\

\quad Hispanic 
& 1,175 (30.9) 
& 119 (13.0) 
&  \\

\quad Other 
& 167 (4.4) 
& 21 (2.3) 
&  \\

\bottomrule
\end{tabular}
\end{table}

\end{document}